\documentclass[opre,nonblindrev]{informs3}

\RequirePackage{tgtermes}
\RequirePackage{newtxtext}
\RequirePackage{newtxmath}
\RequirePackage{bm}
\RequirePackage{endnotes}
\usepackage[margin=1in]{geometry}
\OneAndAHalfSpacedXI
\usepackage{enumerate}
\usepackage{hyperref}
\hypersetup{
    colorlinks=true,
    linkcolor=black,
    filecolor=black,
    urlcolor=black,
    citecolor=blue,
}

\usepackage{caption}
\usepackage[labelfont=sf]{subcaption}
\newsavebox{\panelart}
\newcommand{\figurepanel}[3]{%
  \sbox{\panelart}{#3}%
  \begin{subfigure}[b]{\wd\panelart}
    \centering
    \usebox{\panelart}%
    \caption{#1}\label{#2}%
  \end{subfigure}%
}

\usepackage{booktabs}
\usepackage{tabularx}
\usepackage{array}
\usepackage{natbib}
 \bibpunct[, ]{(}{)}{,}{a}{}{,}%
 \def\bibfont{\small}%

\newcommand{\E}{\mathbb{E}}

\newcommand{\dd}{\,\mathrm{d}}
\newcommand{\diff}{\mathrm{d}}
\newcommand{\LIN}{\mathrm{LIN}}
\newcommand{\OPT}{\mathrm{OPT}}
\newcommand{\UNIF}{\mathrm{UNIF}}

\newcommand{\Rev}{\operatorname{Rev}}

\newcommand{\PaperTitle}{Finite Menus and Uniform Random Pricing: Optimal Design under Distributional Ambiguity}

\EquationsNumberedThrough    % Default: (1), (2), ...
\TheoremsNumberedThrough     % Preferred (Theorem 1, Lemma 1, Theorem 2)
\ECRepeatTheorems  %  

\MANUSCRIPTNO{}
\begin{document}
%%%%%%%%%%%%%%%%

%\setcounter{page}{1}
%\DOI{10.1287/xxxx.0000.0000}%

%\RUNAUTHOR{Smith and Johnson}

\RUNTITLE{Finite Menus and Uniform Random Pricing}

\TITLE{\PaperTitle}

\ARTICLEAUTHORS{%
\AUTHOR{Xinyi Yin\thanks{The authors used generative AI tools (ChatGPT and Claude Code) to assist with editing, derivations, proof validation, and
numerical verification. Authors retain sole responsibility for the paper's content.}}
\AFF{School of Mathematics, Nanjing University, \EMAIL{yinxinyi@smail.nju.edu.cn}}
\AUTHOR{Lijian Lu}
\AFF{HKUST Business School, Hong Kong University of Science and Technology, \EMAIL{lijianlu@ust.hk}}
\AUTHOR{Jin Qi}
\AFF{Industrial Engineering \& Decision Analytics, Hong Kong University of Science and Technology, \EMAIL{jinqi@ust.hk}}
\AUTHOR{Houcai Shen}
\AFF{School of Management \& Engineering, Nanjing University, \EMAIL{hcshen@nju.edu.cn}}
} % end of the block

\ABSTRACT{%
A seller facing distributional ambiguity can approve a short list of prices and choose how often to quote each one, or authorize a range and draw uniformly within it. How many prices does the seller need to match the worst-case expected revenue of the best uniform draw? We characterize the unique optimal interval under two forms of demand information. For a continuous reference distribution with full support and strictly unimodal posted-price revenue, one monotone equation determines the interval at every interior Wasserstein radius. With a known mean strictly between the support bounds, the solution is explicit. In both settings, optimal uniform random pricing strictly outperforms every two-price menu. For each menu size of three or more, the ranking reverses exactly once as the radius increases around a uniform reference or as the known mean increases. The menu wins above the critical radius and below the critical mean. We derive sharp asymptotics for the number of prices needed to match the guarantee. Supporting results identify when retained moment information makes uniformity optimal and how valuation atoms destabilize menus fitted from estimated means. Using Ghana water filter bids, we compare conditional guarantees and expected out-of-sample payments, including under a shared revenue floor on a common currency grid. These results clarify format choice given retained information, the authorized pricing protocol, and required revenue protection.
}
%\FUNDING{This research was supported by [grant number, funding agency].}

%Supplemental Material:
%Data Ethics & Reproducibility Note:

%\KEYWORDS{Stochastic programming, Decision support, Uncertainty, Disaster response, Optimization}


%\SUBJECTCLASS{%
%marketing: pricing under demand uncertainty;
%games/group decisions: mechanism design;
%programming: robust optimization.}

%\AREAOFREVIEW{Markets, Platforms \& Revenue Management}

%\HISTORY{Received: Month DD, YYYY; Accepted: Month DD, YYYY; Published Online: Month DD, YYYY}

\maketitle
%%%%%%%%%%%%%%%%%%%%%%%%%%%%%%%%%%%%%%%%%%%%%%%%%%%%%%%%%%%%%%%%%%%%%%

% Text of your paper here

\section{Introduction}
\label{sec:introduction}

A manager running a sales pilot for a household product must decide which prices to offer and how frequently to use them. Consider a program seeking revenue under one of two approved formats: a short list with freely chosen prices and probabilities, or a uniform draw over an interval whose endpoints the seller chooses. When willingness to pay is uncertain, which format offers stronger revenue protection, and how many prices are needed to attain a given guarantee?

The uniform format is motivated by purchasing studies that use equally likely prices on finite grids. \citet{wertenbroch2002measuring} draw prices from an urn, and \citet{burchardi2021testing} implement eleven equally likely prices in rural Uganda through an inspectable onsite scratchcard procedure. The Ghana water filter study uses seventeen equally likely prices at unequal increments \citep{berry2020eliciting}. Under the uniform format, the manager can adjust the price range while retaining equal chances. Continuous uniform pricing idealizes a fine currency grid, whose implementation we evaluate separately. We first compare the expected revenues of several pricing rules.

\begin{example}\label{exap-guarantee}
A retailer's regular price is \$6 and its minimum promotional price is \$4. Of the eight customers in the pilot, four value the product at \$5 and four at \$6. Each buys at any price up to their valuation. Charging \$6 yields \$24. Offering \$4 or \$6 with equal probability yields \$28 in expectation. A uniform draw from \$4 to \$6 raises expected revenue to \$29. Offering \$4, \$5, or \$6 with equal probability raises it to \$32. The three randomized rules share the same price range and expected posted price of \$5.
\end{example}

The four customers willing to pay \$6 contribute \$20 in expectation under each randomized rule. For the other four, switching from the two-price rule to a uniform draw raises the average price conditional on purchase from \$4 to \$4.5 without changing the purchase probability of one-half. The three-price rule keeps that average at \$4.5 and raises the purchase probability to two-thirds.

\begin{example}\label{exap-matching}
Suppose four customers now value the product at \$5.9 and the other four still value it at \$6. A continuous uniform draw from \$4 to \$6 yields expected revenue of \$38.81. Now let the retailer draw with equal probability from a grid of evenly spaced prices from \$4 to \$6, including both endpoints. The smallest grid with expected revenue of at least \$38.81 has 21 prices and yields about \$38.86. Allowing an average shortfall of \$1 per customer (\$8 in total) reduces the minimum from 21 to 3.
\end{example}

Both examples hold the range fixed to isolate the effect of placing probability at different prices. With complete knowledge of these customers, the retailer could instead post \$5 in Example~\ref{exap-guarantee} and \$5.90 in Example~\ref{exap-matching}, collecting \$40 and \$47.20, respectively. More generally, a single price maximizes expected revenue for a known valuation distribution \citep{myerson1981optimal,riley1983optimal}. Under distributional ambiguity, randomization can improve worst-case revenue, and unrestricted robust screening can require a nonuniform continuum of prices \citep{carrasco2018optimal,chen2024screening}. 
A bound on the number of prices and a requirement that the price density be uniform impose restrictions on this flexibility. We optimize both formats under a common ambiguity set, compare their guarantees with the optimal robust screening revenue, and translate revenue differences into the number of prices required.

\subsection{Main Contributions}
\label{sec:contribution}
Our main analytical contribution is a global characterization of the unique revenue-maximizing interval under two forms of ambiguity. First, suppose the seller knows a reference distribution and bounds its type-1 Wasserstein distance from demand. When the reference is continuous with full support and posted-price revenue is strictly unimodal, i.e., it rises strictly to a single peak and then falls strictly, a monotone scalar equation determines the optimal interval at every positive radius below the reference mean. The argument requires no density. The unique worst-case distribution moves a range of valuations to one point inside the optimal interval. Second, with only mean and support information, we obtain the interval in closed form for every mean strictly between the support bounds. The worst-case distribution puts mass at the geometric mean of the endpoints and at the upper support bound. In each model, both endpoint prices earn the interval's guarantee under its worst-case distribution. Neither endpoint alone can secure that amount against every admissible distribution.

Our second contribution is to establish how menu size and distributional information determine which pricing format guarantees more revenue. The best uniform draw strictly outperforms every two-price lottery in both settings, even when the seller optimizes both prices and their probabilities. The difficulty is that the worst-case distribution can depend on the pricing rule. Under Wasserstein ambiguity, we evaluate both rules at the same shadow price of moving valuations. An interval joining the two optimal prices reproduces the menu's transport envelope. Widening that interval symmetrically raises the envelope for some valuations without lowering it anywhere. This comparison yields the strict gain. With two separated peaks in posted-price revenue, a list can instead benefit from omitting the prices between them. 

For each fixed list size of at least three, the two guarantees cross exactly once under a uniform Wasserstein reference and once under mean and support information. The optimal menu guarantees more above a critical radius in the first setting and below a critical mean in the second. We invert these comparisons to find the smallest menu size that attains the interval guarantee. As the radius approaches zero or the mean approaches the upper support bound, exact matching requires arbitrarily many prices. In both limits the monetary gap vanishes even for one price. We give exact ways to compute the minimum menu size for a positive tolerance in these two models and a sufficient rounding bound for a general ambiguity set.

Two supporting analyses examine how retained information and estimation change which format is optimal. With only a capped second moment, uniform pricing attains the unrestricted guarantee. Keeping the capped mean as well can exclude every uniform interval from the unrestricted optimum. The stability analysis shows that a finite menu refitted from a consistent mean estimator can nevertheless incur a nonvanishing revenue error when the valuation distribution has an atom at a limiting menu price. For a fixed menu size and independent, identically distributed observations, we derive the limiting revenue error and restore consistency by adjusting the estimated mean downward.

Finally, we conduct counterfactual analysis using Ghana water filter bids as purchase thresholds. With prices in steps of GHS~0.20 and a Wasserstein radius equal to one fifth of the training mean, the best uniform block has a higher average guarantee than the best three-price menu. When the seller instead maximizes training payments subject to the best single-price guarantee, the three-price menu earns more on held-out bids. Raising that floor by half makes two prices infeasible in all five folds while three still suffice. On a common currency grid, we further compare policies that maximize training revenue within each format subject to a shared revenue floor.

\subsection{Related Literature}
\label{sec:literature}
We study how restrictions on the price distribution affect the seller's revenue guarantee for a given ambiguity set. Table~\ref{tab:contribution_comparison} compares our results with those of the most closely related studies.

\noindent\textbf{Finite menus and the choice of benchmark.} Our finite-menu characterization overlaps with the independent, concurrent work of \citet{chen2026menu}. Using conditional minimax duality and geometric compression of the reference tail, Chen obtains equally weighted, geometrically spaced prices within each active block (Theorems~2--3 and Corollary~1). Chen also derives the leading loss relative to unrestricted screening and a finite reduction for empirical references. We derive the block structure at a fixed transport multiplier. This formulation lets us establish the strict two-price comparison before optimizing over the multiplier.

With a known mean and support, we use the finite-menu solution of \citet[Proposition~11]{wang2025power}. The analysis of \citet{vaneck2026meanvariance} covers mean--variance finite menus. Their mean absolute deviation results also imply the leading loss coefficient used here. At fixed information, such approximations measure the loss from limiting the number of prices relative to unrestricted screening. A program that can already run a uniform draw faces a different decision. Its target is attainable with finitely many prices at any interior parameter value in our two crossing models. As information changes, both that target and the value of each extra price change. The crossing thresholds and joint limits in Section~\ref{subsec:menu_size_requirements} identify how many approvals the program needs. Table~\ref{tab:contribution_comparison} summarizes the distinctions.

\noindent\textbf{Robust screening and retained information.} Robust screening with moment information has been studied for finite types \citep{pinar2017robust} and continuous types \citep{carrasco2018optimal}. With a reference distribution, prior work considers Prokhorov distance \citep{bergemann2011robust} and Wasserstein distance \citep{li2019revenue,chen2024screening}. \citet{li2019revenue} characterize logarithmic allocation rules with potentially multiple active intervals. \citet{chen2024screening} establish a duality with minimax pricing that also covers empirical distributions. These results provide the unrestricted benchmark. We quantify the cost of requiring equal probabilities for intervals of equal monetary length when the seller can optimize both endpoints.

Other studies examine mean--variance information \citep{chen2022distribution,van2026distributionally}, semivariance \citep{chq2026robust,chen2026robust}, or noisy and censored purchase probabilities at selected prices \citep{ge2025optimal}. In a uniform pricing pilot with a zero lower bound, the purchase rate and average payment identify the capped mean and capped second moment, respectively. Building on \citet{carrasco2018optimal} and \citet{chen2024screening}, we identify which generalized moments support a uniform optimum and when the extra information in the purchase rate changes the preferred price distribution.

\noindent\textbf{Performance criteria and incentives.}
Research on multiple goods examines separation, bundling, and randomized pricing \citep{carroll2017robustness,che2025robustly,guan2026randomized,Wang2025multi}. Related auction models limit price levels under known demand \citep{alaei2022descending} or study uncertainty facing sellers and bidders \citep{anunrojwong2025robustness,anunrojwong2026robust,nguyen2018robust}. Performance criteria include minimax regret \citep{bergemann2008pricing,bergemann2011robust,koccyiugit2022robust}, competitive ratios \citep{wang2024minimax}, and multiple robustness objectives \citep{anunrojwong2024best}. A competitive ratio normalizes revenue separately under each demand law before taking a worst case. Our ratios compare two guarantees, each optimized under the same information. The grid application also studies a revenue floor, related to the satisficing criterion of \citet{ma2026optimization}.

\noindent\textbf{Information and revenue stability.} Equal-revenue distributions also arise in buyer-optimal learning \citep{RoeslerSzentes2017}, where information is chosen before the seller prices. \citet{BergemannMorris2005} study robustness to richer type spaces and higher-order beliefs. Here, the seller commits before Nature selects an admissible valuation distribution, whereas we vary the ambiguity set while holding the incentive constraints fixed. Prior work studies revenue sensitivity to distributional errors \citep{li2019revenue,brustle2020multi,hart2026root}. We derive local revenue loss formulas for a fixed menu under Wasserstein perturbations. We then hold the true valuation distribution fixed and refit the menu using the sample mean. A slight overestimate of the mean can push a price above a valuation atom. Under independent and identically distributed sampling, we derive the limiting distribution of the revenue error and show how a vanishing downward adjustment to the sample mean restores almost sure revenue consistency for each fixed menu size.

\noindent\textbf{Organization.} Section~\ref{sec:model} specifies the operating rules.
Section~\ref{sec:pricing_formats} compares revenue guarantees and derives menu size requirements.
Section~\ref{sec:information_performance} examines retained moment information, population revenue rankings, and revenue stability.
Section~\ref{sec:numerical} presents the simulations and the Ghana application. Characterizations for general reference distributions, all proofs, and implementation details appear in the Electronic Companion.

\section{Model and Operating Interpretation}\label{sec:model}
\noindent\textbf{Notation.}
For a function $f$, let $f(a^-)$ and $f(a^+)$ denote its one-sided limits when they exist. Write $\delta_a$ for a point mass at $a$, $x_+=\max\{x,0\}$, $x\wedge y=\min\{x,y\}$, and $\mathbf{1}_A$ for an indicator. The symbol $\xrightarrow{\mathrm{a.s.}}$ denotes almost sure convergence. Probability and expectation under $\mathbb{F}$ are denoted by $\Pr_{\mathbb{F}}$ and $\mathbb{E}_{\mathbb{F}}$.

\noindent\textbf{Feasible mechanisms and objective.}
A monopolist sells one indivisible product to a risk-neutral buyer with quasilinear utility and outside option zero. The buyer privately observes a valuation $\tilde{v}\in[0,1]$, with the known upper bound normalized to one.\endnote{
For monetary support $[0,\bar{v}]$, where $\bar{v}>0$, dividing the mean and the type-1 Wasserstein radius by $\bar{v}$ gives the normalized parameters $\mu$ and $\rho$, respectively. Prices, expected revenues, and additive tolerances convert back to monetary units by multiplication by $\bar{v}$. Thus, a normalized tolerance $\varepsilon$ corresponds to $\bar{v}\varepsilon$ per potential buyer.}
Let $\mathcal{P}$ denote all probability distributions on $[0,1]$. By the revelation principle \citep{myerson1981optimal}, we consider direct mechanisms $M=(q,t)$, where a report $v$ determines an allocation probability $q(v)\in[0,1]$ and expected payment $t(v)\in\mathbb{R}$. Individual rationality (IR) and incentive compatibility (IC) require
\begin{align}
vq(v)-t(v)&\geq0,
&&\forall v\in[0,1], \tag{IR}\\
vq(v)-t(v)&\geq vq(v')-t(v'),
&&\forall v,v'\in[0,1]. \tag{IC}
\end{align}
Incentive compatibility is equivalent to $q$ being nondecreasing and satisfying the payment identity
$
t(v)=vq(v)-\int_0^v q(s)\dd s+t(0)
$
\citep{borgers2015introduction}. Since IR implies $t(0)\leq0$, replacing $t$ by $t-t(0)$ preserves both constraints and weakly increases revenue. We therefore normalize $t(0)=0$ and take $q$ to be right continuous without loss of revenue \citep{wang2024minimax}. The resulting feasible class is
\begin{equation*}
\mathcal{M}
=
\left\{(q,t)\ \middle|\ 
\begin{aligned}
&q:[0,1]\to[0,1]\text{ is nondecreasing and right continuous},\\
&t(v)=vq(v)-\int_0^v q(s)\dd s,\quad v\in[0,1]
\end{aligned}
\right\}.
\end{equation*}

Every mechanism in $\mathcal{M}$ has a randomized posted price representation with equivalent revenue.  Extend $q$ by the convention $q(0^-)=0$. The payment identity becomes $t(v)=\int_{[0,v]}p\dd q(p)$. Completing the Stieltjes measure $\diff q$, whose total mass is $q(1)$, with mass $1-q(1)$ at price zero defines a probability distribution $\mathbb{Q}\in\mathcal{P}$. Drawing $\tilde{p}\sim\mathbb{Q}$ and selling whenever $\tilde{p}\leq v$, including equality, gives
\begin{equation}
t(v)
=
\int_{[0,v]}p\dd\mathbb{Q}(p)
=
\mathbb{E}_{\tilde{p}\sim\mathbb{Q}}
\!\left[\tilde{p}\,\mathbf{1}_{\{\tilde{p}\leq v\}}\right],
\qquad v\in[0,1].
\label{eq:random_price_payment}
\end{equation}
Conversely, any $\mathbb{Q}\in\mathcal{P}$ induces a feasible mechanism with allocation $q(v)=\mathbb{Q}([0,v])$ and payment \eqref{eq:random_price_payment}. Revenue optimization over $\mathcal{M}$ is therefore equivalent to optimization over randomized posted prices. This equivalence preserves payments at every valuation, while allocations can change when residual mass is placed at zero.

Let $\mathcal{F}\subseteq\mathcal{P}$ be a nonempty ambiguity set. The seller commits to a mechanism before Nature selects $\mathbb{F}\in\mathcal{F}$. Nature observes the committed rule but not the realized price. Subsequently, $\tilde{v}\sim\mathbb{F}$ and $\tilde{p}\sim\mathbb{Q}$ are drawn independently. Write $\mathbb{F}(p)=\Pr_{\mathbb{F}}(\tilde{v}\leq p)$ and
$\bar{\mathbb{F}}(p)=\Pr_{\mathbb{F}}(\tilde{v}\geq p)=1-\mathbb{F}(p^-)$,
so the purchase probability includes any atom at the posted price. Expected revenue is
\[
\Rev(M,\mathbb{F})
=\mathbb{E}_{\mathbb{F}}[t(\tilde{v})]
=\int_{[0,1]}p\bar{\mathbb{F}}(p)\dd\mathbb{Q}(p),
\] 
and the unrestricted robust screening benchmark is
\begin{equation}
R_{\OPT}(\mathcal{F})
=
\sup_{M\in\mathcal{M}}
\inf_{\mathbb{F}\in\mathcal{F}}
\Rev(M,\mathbb{F}).
\label{eq:robust_screening}
\end{equation}
The objective is expected gross revenue per potential buyer. In the motivating program, procurement commitments are fixed, and the pricing decision determines collections.

\noindent\textbf{Admissible price rules.}
A \emph{finite menu} with at most $n\geq1$ prices is a distribution
\[
\mathbb{Q}=\sum_{i=1}^n x_i\delta_{p_i},
\qquad
0\leq p_1\leq\cdots\leq p_n\leq1,
\qquad
x_i\geq0,
\qquad
\sum_{i=1}^n x_i=1.
\]
Both prices and probabilities are decision variables. The induced allocation and payment are
\[
q(v)=\sum_{i:p_i\leq v}x_i,
\qquad
t(v)=\sum_{i:p_i\leq v}p_ix_i.
\]
Denote this class by $\mathcal{M}_n$, following \citet{wang2025power}. Menu size counts distinct prices with positive probability, including zero when applicable. The class $\mathcal{M}_1$ consists of deterministic posted price mechanisms.

\emph{Uniform random pricing} draws a randomized price $\tilde{p}\sim\operatorname{Unif}[L,H]$, where $0\leq L\leq H\leq1$ and $\operatorname{Unif}[p,p]=\delta_p$. For $L<H$, the induced mechanism $M_{L,H}=(q_{L,H},t_{L,H})$ has
\[
q_{L,H}(v)=
\begin{cases}
0, & 0\leq v<L,\\
\frac{v-L}{H-L}, & L\leq v<H,\\
1, & H\leq v\leq1,
\end{cases}
\qquad
t_{L,H}(v)=
\begin{cases}
0, & 0\leq v<L,\\
\frac{v^2-L^2}{2(H-L)}, & L\leq v<H,\\
\frac{H+L}{2}, & H\leq v\leq1.
\end{cases}
\]
The allocation rises linearly from zero to one between the endpoints, motivating the term \emph{linear allocation rule ($\LIN$)}. At $L=H=p$, the mechanism $M_{p,p}$ posts the deterministic price $p$. Define $\mathcal{M}_{\LIN}
=
\{M_{L,H}\mid 0\leq L\leq H\leq1\}$.
This class contains $\mathcal{M}_1$, whereas $\mathcal{M}_n$ and $\mathcal{M}_{\LIN}$ are nonnested for every finite $n\geq2$. Restricting the outer supremum in \eqref{eq:robust_screening} to these classes gives $R_n(\mathcal{F})$ and $R_{\LIN}(\mathcal{F})$, respectively. Suppressing $\mathcal{F}$ when clear, $R_1\leq R_n\leq R_{\OPT}$ and $R_1\leq R_{\LIN}\leq R_{\OPT}$. The gaps $R_{\OPT}-R_n$ and $R_{\OPT}-R_{\LIN}$ measure the corresponding costs in guaranteed revenue.

\noindent\textbf{Decision rights and operating interpretation.}
The admissible class specifies which pricing instructions the program permits. Under a cap on distinct quotations, the seller chooses price levels and their frequencies. Under a uniform protocol, it authorizes a monetary range and chooses its endpoints. In either case, the buyer faces one price drawn from the committed rule. A finite menu is therefore a lottery over quotations, rather than a list from which the buyer selects the lowest price. The same price rule can be implemented by eliciting a maximum acceptable price before an independent draw and selling at the drawn price when it does not exceed the report.

The uniform restriction represents a decision to retain an equal-chance instruction or an inspectable randomization device. We take that decision as given and quantify its effect on guaranteed revenue. Compact parameterizations and simple sampling are also available for log-uniform pricing and the geometric finite-menu optima derived below. The comparison therefore concerns the revenue consequences of the permitted probability shape.

Monetary increments require discrete implementation. In Section~\ref{sec:numerical}, the uniform grid rule assigns equal probability to consecutive points of a specified currency grid, while finite menus choose prices and weights on the same grid. The grid rule is itself a finite lottery and is evaluated separately from continuous LIN. Ghana's original procedure used seventeen equally likely but unequally spaced prices \citep{berry2020eliciting}. Our counterfactual treats reported bids as fixed acceptance thresholds and compares expected gross payments.

%\noindent\textbf{Information.}
%Every format comparison holds the seller's information fixed. Section~\ref{sec:wasserstein} retains a reference distribution and a Wasserstein radius.  Section~\ref{sec:mean} retains a support bound and a population mean. Section~\ref{sec:information} studies one or two retained moment summaries motivated by observed random prices and purchase decisions. These population restrictions are treated as known. Estimation enters explicitly in Section~\ref{subsec:population_estimated_mean}, which assumes directly observed independent and identically distributed valuations and fits mechanisms to their sample mean. The Ghana illustration instead uses reported bids and compound-level splits to fit means or empirical reference distributions.

\section{Optimal Pricing Formats and Revenue Guarantees}
\label{sec:pricing_formats}
We characterize the optimal finite menu and uniform price interval under Wasserstein and mean ambiguity sets. For each ambiguity set, we first compare the two formats'  revenue guarantees for a given menu size. We then determine the minimum menu size needed to match the LIN guarantee within a specified tolerance.

\subsection{Optimal Pricing under the Wasserstein Ambiguity Set}
\label{sec:wasserstein}
We first examine pricing formats under a type-1 Wasserstein ambiguity set centered at a reference valuation distribution $\mathbb{G}\in\mathcal{P}$. For $\mathbb{F}\in\mathcal{P}$, the type-1 Wasserstein distance is $d(\mathbb{F},\mathbb{G})=\inf_{\pi\in\Pi(\mathbb{F},\mathbb{G})}\mathbb{E}_\pi[|\tilde{x}-\tilde{y}|]$, where $\Pi(\mathbb{F},\mathbb{G})$ contains all couplings with marginals $\mathbb{F}$ and $\mathbb{G}$ on $[0,1]^2$. For $\rho\geq0$, define $$\mathcal{F}(\mathbb{G},\rho)=\{\mathbb{F}\in\mathcal{P}\mid d(\mathbb{F},\mathbb{G})\leq\rho\}.$$ 
The finite-menu and LIN guarantees are
\begin{equation}
R_n(\mathbb{G}, \rho)
=\sup_{M\in\mathcal{M}_n}\inf_{\mathbb{F}\in\mathcal{F}(\mathbb{G},\rho)}\Rev(M,\mathbb{F}),\quad
R_{\LIN}(\mathbb{G}, \rho)
=\sup_{0\leq L\leq H\leq1}\inf_{\mathbb{F}\in\mathcal{F}(\mathbb{G},\rho)}\Rev(M_{L,H},\mathbb{F}).\label{eq:wass_restricted_problems}
\end{equation}
We use $R_{\OPT}(\mathbb{G},\rho)$ for the unrestricted benchmark and $r_{\mathbb{G}}(p)=p \bar{\mathbb{G}}(p)$ for the revenue from posting price $p$ under the reference distribution.

For the explicit calculations, we specialize the baseline to the uniform reference $\mathbb{U}=\operatorname{Unif}[0,1]$, writing $\mathcal{F}_\rho=\mathcal{F}(\mathbb{U},\rho)$ and suppressing $\mathbb{U}$ in revenue notation. 
%{Remark \ref{rem:wass_general_reference} at the end of this section summarizes the global characterizations for general reference distributions with continuous cumulative distribution functions (CDFs) and full support.} 
At $\rho=0$, price $1/2$ earns $1/4$ in all three classes. For $\rho\geq1/2$, we have $\delta_0\in\mathcal{F}_\rho$, so every guarantee is zero. We therefore focus on $0<\rho<1/2$ only.

Fix $M\in\mathcal{M}$ with payment $t$. For $\lambda\geq0$, define the \emph{transport envelope} $h_{M,\lambda}(x)=\inf_{0\leq v\leq x}\{t(v)+\lambda(x-v)\}$. For every $\rho>0$, Wasserstein duality \citep{mohajerin2018data,gao2023distributionally} yields
\begin{equation}
\inf_{\mathbb{F}\in\mathcal{F}_\rho}\Rev(M,\mathbb{F})
=
\max_{\lambda\geq0}\left\{\int_0^1h_{M,\lambda}(x)\dd x-\lambda\rho\right\}.
\label{eq:wass_fixed_menu_dual}
\end{equation}
We show that Equation~\eqref{eq:wass_fixed_menu_dual} holds even for discontinuous $t$ and the maximum is attained on $[0,1/\rho]$ in detail in Section~\ref{ec:fixed_mechanism_evaluation}. The transport envelope captures Nature's trade-off between reducing the buyer's payment and incurring the transport penalty $\lambda(x-v)$ when shifting a valuation from $x$ to $v$. At a payment jump, the infimum can be approached by valuations just below a quotation.

\subsubsection{Optimal Finite Menus.}
\label{subsec:wass_finite}
Taking the supremum over $\mathcal{M}_n$ in \eqref{eq:wass_fixed_menu_dual} and interchanging the two suprema yields
$R_n(\rho)
=\sup_{\lambda\geq0}\left\{\sup_{M\in\mathcal{M}_n}
\int_0^1 h_{M,\lambda}(x)\dd x-\lambda\rho\right\}$.  
For $\rho\in(0,1/2)$, a posted price guarantees positive revenue, whereas the dual objective is zero at $\lambda=0$. We therefore restrict attention to $\lambda>0$. A finite menu's transport envelope is continuous and piecewise linear, with slopes zero or $\lambda$. An \emph{active block} is a maximal positive-length interval on which the envelope rises at slope $\lambda$.

\begin{lemma}[Optimal Envelope at a Fixed Multiplier]
\label{lem:wass_uniform_finite_envelope}
For every $n \geq 1$ and $\lambda > 0$, let $r = 1 + 1/(n\lambda)$. Then
\[\max_{M \in \mathcal{M}_n} \int_0^1 h_{M,\lambda}(x)\dd x
= \frac{\lambda}{2} \cdot
\frac{r^n - 1}
     {r^n + 1}.
\]
The unique maximizing price distribution assigns probability $1/n$ to each price $r^{i-1}/(1 + r^n), i = 1, \ldots, n$. 
Its envelope has the single active block $[1/(1 + r^n), r^n /(1 + r^n)]$.
\end{lemma}

Equation~\eqref{eq:wass_fixed_menu_dual} replaces the minimization over valuation distributions with a maximization over $\lambda$. Lemma~\ref{lem:wass_uniform_finite_envelope} then globally solves the nonconvex joint choice of prices and probabilities at each fixed multiplier. Substituting $\lambda=1/[n(r-1)]$ leaves a scalar optimization over $r>1$, yielding the following solution to \eqref{eq:wass_restricted_problems}.

\begin{theorem}[Optimal Finite Menus]
\label{thm:wass_uniform_finite}
For every $n \geq 1$ and $\rho \in (0, 1/2)$, there is a unique $r = r_n(\rho) > 1$ satisfying
\begin{equation}
\label{eq:wass_finite_root}
\rho = \frac{r^n - 1}{2(1 + r^n)} - \frac{n(r - 1)r^{n-1}}{(1 + r^n)^2}.\end{equation}
The unique optimal price distribution in $\mathcal{M}_n$ assigns equal probability $1/n$ to each price $p_i^* = r^{i-1}/(1 + r^n)$ for $i = 1, \ldots, n$, and guarantees
\begin{equation*}
R_n(\rho) = \frac{r^{n-1}}{(1 + r^n)^2}.
\end{equation*}
Moreover, $R_n(\rho)$ is continuous and strictly decreasing in $\rho$, and strictly increasing in $n$. 
\end{theorem}

\begin{figure}[htbp]
\vspace{-0.1in}
\FIGURE
{\figurepanel{~Equal Revenue Endpoints}{fig:wass_equal_revenue}
{\includegraphics[height=0.35\linewidth]{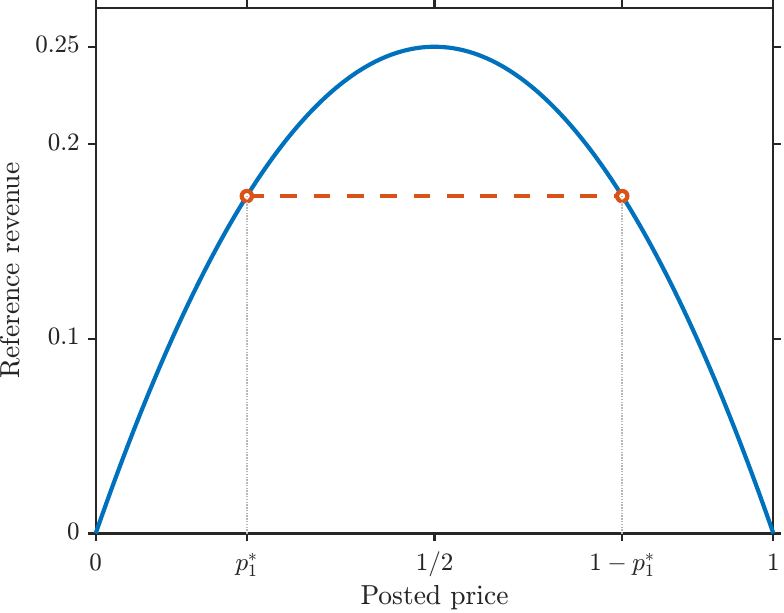}}%
\hfill
\figurepanel{~Single Active Block}{fig:wass_active_block}
{\includegraphics[height=0.35\linewidth]{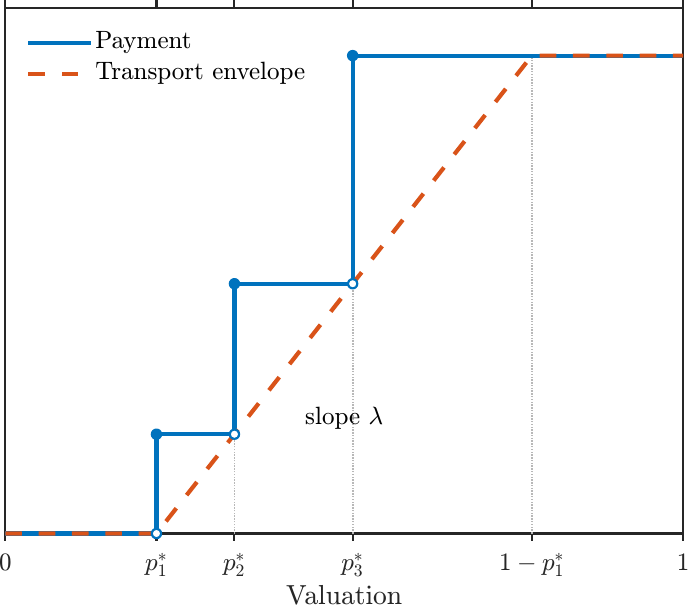}}}
{Structure of Optimal Finite Menus under a Uniform Reference Distribution\label{fig:wass_transport_envelope}}
{Panel~\subref{fig:wass_active_block} uses $n=3$, $\rho=0.1$, and $\lambda=1/[3(r-1)]$. Open circles mark the left limits of the payment function at the posted prices. Filled circles mark its values at those prices. The dashed transport envelope rises at slope $\lambda$ on $[p_1^*,1-p_1^*]$. Its integral minus $\lambda\rho$ equals worst-case revenue by \eqref{eq:wass_fixed_menu_dual}.}
\vspace{-0.2in}
\end{figure}

\citet[Proposition~3 and Corollary~1]{chen2026menu} establishes geometric spacing, equal probabilities within a block, and equal reference revenues at its endpoints. We use the envelope at a fixed multiplier to compare a menu with a uniform draw facing the same penalty for moving valuations. Figure~\ref{fig:wass_transport_envelope} illustrates the menu's location and spacing. Let $a$ and $b$ denote the active block's endpoints. Panel~\subref{fig:wass_equal_revenue} shows their equal reference revenues. Since $r_{\mathbb{U}}(p)=p(1-p)$, this equality gives $a+b=1$. Combining it with $b/a=r^n$ yields $a=p_1^*=1/(1+r^n)$ and $b=1-p_1^*$. The highest quotation is $p_n^*=b/r$, and the envelope continues rising beyond it until $b$. Panel~\subref{fig:wass_active_block} links geometric spacing to payment jumps. In the optimal block, the jump $p_i^*/n$ supports a rising segment of length
$p_i^*/(n\lambda)=(r-1)p_i^*$,
so equal selection probabilities generate equal proportional spacing and larger absolute gaps at higher prices. For fixed block endpoints, the product of the $n$ segment endpoint ratios is fixed. By the arithmetic--geometric mean inequality, equal ratios minimize the total probability needed to span the block. The binding probability budget then gives equal weights.

Operationally, the seller solves one scalar equation, constructs a geometric price list, and selects each price with probability $1/n$. The right-hand side of \eqref{eq:wass_finite_root} increases strictly from zero to $1/2$ as $r$ increases from one to infinity, permitting monotone root finding. Greater ambiguity raises $r$ and lowers the smallest quotation, while the selection probabilities remain unchanged. For $n=1$, the solution reduces to $p_1^*=(1-\sqrt{2\rho})/2$ with revenue $R_1(\rho)=(1-\sqrt{2\rho})^2/4$, recovering \citet[Example~3]{chen2024screening}.

\subsubsection{Optimal Uniform Random Pricing.}
\label{subsec:wass_linear_rules}

For a fixed interval $[L, H]$, optimizing the dual in \eqref{eq:wass_fixed_menu_dual} gives its worst-case revenue. The seller then optimizes this revenue over the interval. Optimizing a degenerate interval over its common endpoint yields the best posted price guarantee $R_1(\rho)$. For $L<H$, the payment is quadratic on $(L, H)$, leading to the following three transport regimes.

\begin{lemma}[Worst-Case Revenue of a Fixed LIN Interval]
\label{lem:wass_fixed_interval_s3}
Fix $0 \leq L < H \leq 1$. The worst-case revenue is zero if $\rho \geq (1-L)^2/2$. For $0 \leq \rho < (1-L)^2/2$, it equals
\[
\inf_{\mathbb{F} \in \mathcal{F}_\rho} \Rev(M_{L,H}, \mathbb{F}) 
=\begin{cases}
J_1(L,H,\rho), & \text{if } H^2 < L^2 + 2L\sqrt{2\rho},\\
J_2(L,H,\rho), & \text{if } L^2 + 2L\sqrt{2\rho} \leq H^2 \leq 1 - 2\rho,\\
J_3(L,H,\rho), & \text{if } H^2 > 1 - 2\rho,
\end{cases}
\]
where
\[
\begin{aligned}
J_1(L,H,\rho) &= \frac{H+L}{2}\bigl(1 - L - \sqrt{2\rho}\bigr),\\
J_2(L,H,\rho) &= \frac{3H^2 - 3L^2 + 2L^3 - 2(H^2 + 2\rho)^{3/2} + 4\rho\sqrt{2\rho}}{6(H-L)},\\
J_3(L,H,\rho) &= \frac{1 - 6\rho + 4\rho\sqrt{2\rho} + 2L^3 - 3L^2}{6(H-L)}.
\end{aligned}
\]
\end{lemma}

The expressions agree at branch boundaries. For $\rho\in(0,1/2)$ and fixed $L\in[0,1-\sqrt{2\rho})$, the worst-case revenue increases strictly with $H$ on the first branch ($J_1$) and decreases strictly on the third ($J_3$), so moving $H$ toward the middle branch $J_2$ strictly improves revenue. Because some nondegenerate interval also strictly outperforms the optimal posted price, it suffices to maximize $J_2$ over its feasible region.

\begin{theorem}[Optimal Uniform Random Pricing]
\label{thm:wass_uniform_optimal}
For every $\rho\in(0,1/2)$, the unique optimal LIN mechanism has endpoints $(L^*,H^*)$ that maximize $J_2(L,H,\rho)$ over $0<L<1-\sqrt{2\rho}$ and $\sqrt{L^2+2L\sqrt{2\rho}}<H<\sqrt{1-2\rho}$. The maximin revenue satisfies
\begin{equation}
R_{\LIN}(\rho)=J_2(L^*,H^*,\rho)=L^*(1-L^*)=H^*\left(1-\sqrt{(H^*)^2+2\rho}\right).
\label{eq:wass_uniform_foc}
\end{equation}
The functions $L^*(\rho)$, $H^*(\rho)$, and $R_{\LIN}(\rho)$ are continuously differentiable on $(0,1/2)$.
\end{theorem}

Under the uniform reference, Nature attains the worst-case revenue by moving the interval of length $\sqrt{2\rho}$ ending at $\sqrt{(H^*)^2+2\rho}$ to its lower endpoint in $(L^*, H^*)$, leaving unit density elsewhere. The sale probabilities at the two endpoint prices, $L^*$ and $H^*$, become $1-L^*$ and $1-\sqrt{(H^*)^2+2\rho}$, respectively. Thus \eqref{eq:wass_uniform_foc} equates their revenues under the worst-case distribution.

\begin{remark}[Optimal Pricing under General Reference Distributions]
\label{rem:wass_general_reference}
Suppose $\mathbb{G}$ has a continuous distribution function and full support on $[0,1]$.  At a fixed positive multiplier, the rising segments of an optimal finite-menu envelope form disjoint active blocks (Proposition~\ref{prop:wass_active_blocks}). Prices within a block are geometric and equally weighted, although weights can differ across blocks.  \citet[Theorems~2--3 and Corollary~1]{chen2026menu} obtains the corresponding structure for a given radius.

Now suppose $r_{\mathbb{G}}$ is strictly unimodal, i.e., it rises strictly to an interior peak and falls strictly thereafter. For any $0<\rho<\E_{\mathbb{G}}[\tilde v]$, only one block remains. Theorem~\ref{thm:wass_finite_menu} characterizes the unique optimal $n$-price rule, assigning equal probability $1/n$ to $a_n r_n^{i-1}$, $i=1,\ldots,n$, where 
\[
 r_{\mathbb{G}}(a_n)=r_{\mathbb{G}}(a_nr_n^n),\qquad
 \rho=\int_{a_n}^{a_nr_n^n}\bar{\mathbb{G}}(p)\dd p-n(1-r_n^{-1})r_{\mathbb{G}}(a_n),
 \qquad R_n(\mathbb{G},\rho)=\frac{r_{\mathbb{G}}(a_n)}{r_n}.
\]
Theorem~\ref{thm:wass_general_lin} gives a scalar search for the unique optimal uniform interval without requiring a reference density. Nature's unique worst-case distribution moves valuations in $(a,b]$ to $a$, with $L^*<a<H^*<b$, and leaves the remaining valuations unchanged. The endpoint prices earn the same revenue under this worst-case distribution, and $R_{\LIN}(\mathbb{G},\rho)=r_{\mathbb{G}}(L^*)$. For the finite menu, equal revenues at the block endpoints are evaluated under the reference distribution. Both $L^*$ and $R_{\LIN}(\mathbb{G},\rho)$ decrease strictly with $\rho$. An empirical reference with atoms calls for the separate computations in Section~\ref{sec:numerical}.
\end{remark}

\subsection{Optimal Pricing under the Mean Ambiguity Set}
\label{sec:mean}

We next consider a seller who knows only the support and mean of the valuation distribution. For $\mu\in[0,1]$, define $$\mathcal{F}_\mu=\{\mathbb{F}\in\mathcal{P}\mid\mathbb{E}_{\mathbb{F}}[\tilde{v}]=\mu\}.$$ The only feasible distribution is $\delta_0$ when $\mu=0$ and $\delta_1$ when $\mu=1$. The maximin revenue problems for finite menus and LIN are
\[
\begin{aligned}
R_n(\mu)=\sup_{M\in\mathcal{M}_n}\inf_{\mathbb{F}\in\mathcal{F}_\mu}\Rev(M,\mathbb{F}),
\quad R_{\LIN}(\mu)
=\sup_{0\leq L\leq H\leq1}\inf_{\mathbb{F}\in\mathcal{F}_\mu}
\Rev(M_{L,H},\mathbb{F}).
\end{aligned}
\]
Let $R_{\OPT}(\mu)$ denote the corresponding optimal robust screening revenue. These values are unchanged if the mean constraint is relaxed to $\mathbb{E}_{\mathbb{F}}[\tilde{v}]\geq\mu$. Indeed, mixing any distribution with mean above $\mu$ with $\delta_0$ yields a distribution with mean $\mu$ without increasing expected payment. 
The mean lower bound characterization of \citet{wang2025power} therefore gives the optimal finite menu for $\mathcal{F}_\mu$.

\begin{proposition}[Optimal Finite Menus; \citealp{wang2025power}, Proposition~11]
\label{prop:mean_finite_benchmark}
For $\mu\in(0,1)$ and integer $n\geq1$, let $p_1^*\in(0,1)$ be the unique solution of $\mu=(n+1)p_1^*-n(p_1^*)^{1+1/n}$. An optimal $n$-price menu assigns probability $1/n$ to each price $p_i^*=(p_1^*)^{(n+1-i)/n}, i=1,\ldots,n$, and yields maximin revenue $R_n(\mu)=(p_1^*)^{1+1/n}$.
\end{proposition}

For $n=1$, $R_1(\mu)=(1-\sqrt{1-\mu})^2$, which is the highest revenue a degenerate LIN interval can guarantee.
For a fixed LIN interval $[L, H]$ with $L<H$, Nature minimizes expected payment over distributions with mean $\mu$. The resulting worst-case revenue equals the lower convex envelope of $t_{L, H}$ evaluated at $\mu$. The following lemma gives its explicit characterization.

\begin{lemma}[Worst-Case Revenue of a Fixed LIN Interval]
\label{lem:mean_fixed_interval}
Fix $\mu\in(0,1)$ and $0\leq L<H\leq1$. If $L\geq\mu$, the worst-case revenue is zero. If $L<\mu$, then
\begin{equation}
\begin{aligned}
\inf_{\mathbb{F}\in\mathcal{F}_\mu}\Rev(M_{L,H},\mathbb{F})=
\begin{cases}
\frac{\mu^2-L^2}{2(H-L)},
& \text{if } H\geq\sqrt{\mu(2-\mu)},\\ 
\frac{L+H}{2}-\frac{(1-\mu)(1-\sqrt{1-H^2})}{H-L},
& \text{if } \sqrt{L(2-L)}<H <\sqrt{\mu(2-\mu)},\\ 
\frac{(L+H)(\mu-L)}{2(1-L)},
& \text{if } H\leq\sqrt{L(2-L)}.
\end{cases}
\end{aligned}
\label{eq:mean_fixed_interval_revenue}
\end{equation}
\end{lemma}

For fixed $L<\mu$, the first branch of \eqref{eq:mean_fixed_interval_revenue} decreases strictly in $H$, and the third increases strictly. Since the expressions agree at the interfaces, it suffices to maximize the middle expression over its region and its feasible boundary points.

\begin{theorem}[Optimal Uniform Random Pricing]
\label{thm:mean_opt_maximin}
For $\mu\in(0,1)$, let $z\in(0,1)$ be the unique solution of $\mu=z^2(3-z^2)/(1+z^2)$. The unique optimal LIN mechanism has interval $[L^*,H^*]$, where
$L^*=2z^3/(1+z^2)$ and $H^*=2z/(1+z^2)$.
Its maximin revenue is $R_{\LIN}(\mu)=L^*$. 
Nature's unique worst-case distribution is $(1-z^2)\delta_{v_0}+z^2\delta_1$, where $v_0=2z^2/(1+z^2)=\sqrt{L^*H^*}$.
\end{theorem}

The seller can compute both endpoints directly using $z^2=2\mu/[3-\mu+\sqrt{(1-\mu)(9-\mu)}]$. The optimal interval satisfies $L^*<v_0<\mu<H^*$. The worst-case distribution places mass at the geometric mean of the interval endpoints, where a supporting line touches the payment function, and at the upper support point to preserve the known mean. Both endpoints increase with $\mu$.

\subsection{Revenue Rankings and Losses}
\label{subsec:revenue_rankings_losses}
Within each ambiguity set, we compare the revenue guarantees of finite menus, $R_n$, and LIN, $R_{\LIN}$, measuring each format's revenue loss relative to the unrestricted benchmark $R_{\OPT}$.

\subsubsection{Wasserstein Ambiguity Set.}
\label{subsec:wass_uniform_comparisons}

Under the uniform reference distribution, \citet[Proposition~6 and Example~3]{chen2024screening} characterize the optimal mechanism for unrestricted robust screening. Its revenue $R_{\OPT}(\rho)=\pi^*\in(0,1/4)$ is the unique solution of
\begin{equation}
\frac{\sqrt{1-4\pi^*}}{2}-\pi^*\ln\frac{1+\sqrt{1-4\pi^*}}{1-\sqrt{1-4\pi^*}}=\rho.
\label{eq:wass_opt_root}
\end{equation}
With $u^*=(1-\sqrt{1-4\pi^*})/2$ and $w^*=(1+\sqrt{1-4\pi^*})/2$, an optimal price density is
\begin{equation}
g_{\OPT}(p)=\frac{1}{p\ln(w^*/u^*)},\qquad p\in[u^*,w^*].
\label{eq:wass_opt_benchmark}
\end{equation}
The density is zero elsewhere. Equation~\eqref{eq:wass_opt_root} gives two boundary limits. As $\rho\downarrow0$, $[1/4-R_{\OPT}(\rho)]/\rho^{2/3}$ converges to $3^{2/3}/4$, and as $\rho\uparrow1/2$, $-R_{\OPT}(\rho)\ln(1/2-\rho)/(1/2-\rho)$ converges to $1$. %As shown in \eqref{eq:wass_opt_small_s3} and \eqref{eq:wass_opt_large_s3}. 

\begin{theorem}[Revenue Rankings and Single Crossing]
\label{thm:wass_uniform_crossing}
For every $\rho\in(0,1/2)$, $R_2(\rho)<R_{\LIN}(\rho)<R_{\OPT}(\rho)$. 
For each integer $n\geq3$, there is a unique threshold $\rho_n\in(0,1/2)$ such that $R_n(\rho)\geq R_{\LIN}(\rho)$ if and only if $\rho\geq\rho_n$, with equality exactly at $\rho_n$. The thresholds $\rho_n$ decrease strictly to $0$.
\end{theorem}

At the optimal multiplier for two prices, a uniform draw between them has the same transport envelope. Widening the interval slightly and symmetrically keeps the average price fixed. It preserves the cap of the envelope, raises the envelope on a set of positive reference probability, and lowers it nowhere. This gives a strict gain at the same multiplier. The optimal LIN mechanism cannot attain $R_\OPT$ because its unique worst-case distribution has an interior atom, whereas an unrestricted screening worst-case distribution is continuous there. Proposition~\ref{prop:wass_general_ranking} extends both strict inequalities to the single-peaked case in Remark~\ref{rem:wass_general_reference}. By contrast, the proof of a unique crossing for $n\geq3$ uses the uniform reference.

\begin{remark}[Revenue Unimodality]
\label{rem:wass_two_peaks}
Two separated revenue peaks can favor a two-price menu that skips intermediate prices. For $\mathbb{G}=(\delta_{1/2}+\delta_1)/2$ and $\rho=0.01$, an equally weighted menu over $\{0.45,0.90\}$ guarantees at least $0.405$, whereas every LIN mechanism guarantees at most $0.404$. This strict reversal persists for nearby continuous reference distributions with full support (Section~\ref{ec:wass_general_comparison_proof}).
\end{remark}

\begin{figure}[htbp]
\centering
\vspace{-0.1in}
\begin{minipage}[t]{0.45\linewidth}
\FIGURE
{\includegraphics[width=\linewidth]{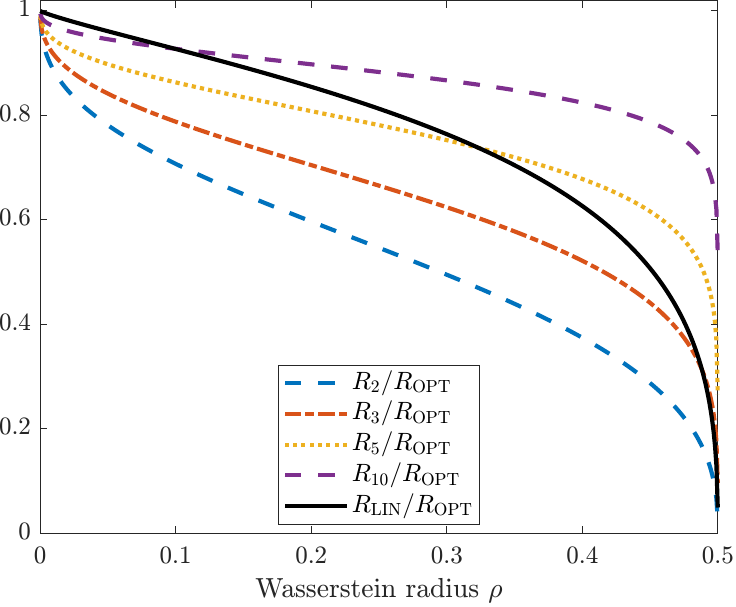}}
{Relative Maximin Revenue under a Uniform Reference Distribution\label{fig:wass_revenue_ratio}}
{}
\end{minipage}\hfill
\begin{minipage}[t]{0.45\linewidth}
\FIGURE
{\includegraphics[width=\linewidth]{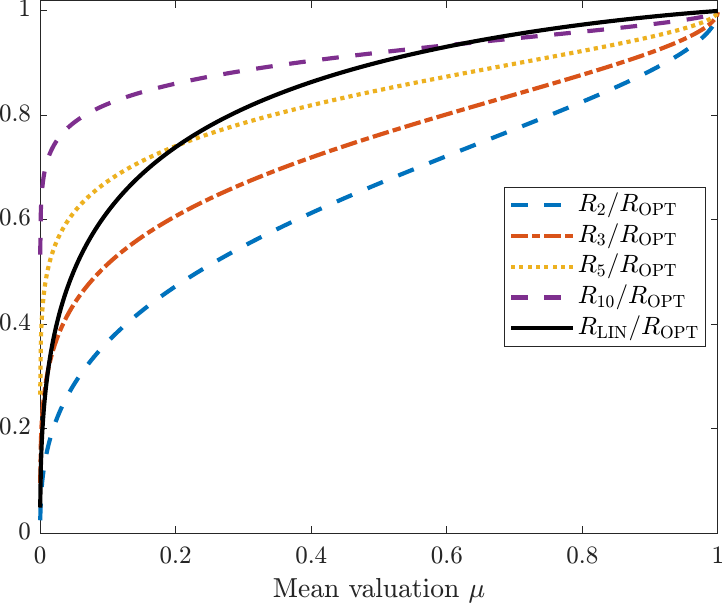}}
{Relative Maximin Revenue under the Mean Ambiguity Set\label{fig:mean_revenue_ratio}}
{}
\end{minipage}
\vspace{-0.2in}
\end{figure}

The boundary behavior explains why the ranking in Theorem~\ref{thm:wass_uniform_crossing} reverses for each fixed $n\geq3$. For fixed $n\geq1$, both revenue guarantees approach the optimal posted price revenue $1/4$ as $\rho\downarrow0$. The scaled shortfalls $[1/4-R_n(\rho)]/\sqrt{\rho}$ and $[1/4-R_{\LIN}(\rho)]/\rho^{2/3}$ converge to $1/\sqrt{2n}$ and $3^{2/3}/4$, respectively. Continuous LIN avoids the payment jumps that expose finite menus to local downward shifts near $1/2$. It approaches $1/4$ faster, although $R_n/R_{\LIN}\to1$. As $\rho\uparrow1/2$, both guarantees vanish. The ratios $R_n(\rho)/(1/2-\rho)^{1+1/n}$ and $R_{\LIN}(\rho)/(1/2-\rho)^{3/2}$ converge to $(n+1)^{-1-1/n}$ and $2/(3\sqrt{3})$, respectively. For $n\geq3$, the smaller decay exponent makes $R_n/R_{\LIN}\to\infty$. Under severe ambiguity, geometric menus retain probability across several low-price scales, whereas a uniform density spreads probability evenly over its interval. For $n=2$, the ratio $R_2(\rho)/R_{\LIN}(\rho)\to1/2$, and $R_1(\rho)/R_{\LIN}(\rho)\to0$ for $n=1$. Figure~\ref{fig:wass_revenue_ratio} plots the guarantees of both formats relative to $R_{\OPT}(\rho)$. The crossings for $n=3,5,10$ occur at $\rho_n\approx0.488,0.323,0.099$, respectively.

%We next quantify the cost of each restriction relative to optimal robust screening. 

\begin{proposition}[Revenue Losses under the Wasserstein Ambiguity Set]
\label{prop:wass_revenue_losses}
(i) Fix $\rho\in(0,1/2)$. For every integer $n\geq1$, $0<R_{\OPT}(\rho)-R_n(\rho)\leq 1/n$, and
$\lim_{n\to\infty}n\bigl[R_{\OPT}(\rho)-R_n(\rho)\bigr]
=(\pi^*/2)\ln(w^*/u^*)$.
(ii) The gap $R_{\OPT}(\rho)-R_{\LIN}(\rho)$ is positive on $(0,1/2)$ and extends continuously to zero at both endpoints. It attains a positive maximum at an interior radius, and every maximizing radius satisfies
\begin{equation}
\frac{\sqrt{(H^*)^2+2\rho}-\sqrt{2\rho}}{H^*-L^*}
=\frac{1}{\ln(w^*/u^*)},
\label{eq:wass_uniform_loss_stationarity}
\end{equation}
where $(L^*,H^*)$ are the optimal endpoints in Theorem~\ref{thm:wass_uniform_optimal}. The gap is asymptotic to $\rho/2$ as $\rho\downarrow0$ and to $R_{\OPT}(\rho)$ as $\rho\uparrow1/2$.
\end{proposition}

As $n\to\infty$, the lowest and highest optimal prices converge to $u^*$ and $w^*$, respectively. As \citet[Corollary~4]{chen2026menu} shows, the optimal price distribution converges weakly to the law with density~\eqref{eq:wass_opt_benchmark}. The leading relative loss is $\ln(w^*/u^*)/(2n)$, so a wider logarithmic price range requires more quotations for the same small relative loss. 
Proposition~\ref{prop:wass_general_loss} establishes the same $1/n$ bound and leading absolute loss $[\pi^*/(2n)]\ln(w^*/u^*)$ under the conditions of Remark~\ref{rem:wass_general_reference} with strictly unimodal $r_{\mathbb{G}}$, where $u^*<w^*$ are the two prices earning $\pi^*=R_{\OPT}(\mathbb{G},\rho)$ under $\mathbb{G}$. These fixed-radius loss formulas also follow from \citet[Theorem~4]{chen2026menu}, since strict unimodality gives an active region of logarithmic length $\ln(w^*/u^*)$. The comparison with LIN asks how many prices suffice as both the radius and the target guarantee change. Holding $n\geq1$ fixed and varying $\rho$ yields a different boundary pattern. By the boundary expansions above, $R_n(\rho)/R_{\OPT}(\rho)$ tends to $1$ as $\rho\downarrow0$ and $0$ as $\rho\uparrow1/2$. Near the upper boundary, a menu of any fixed size $n\geq3$ therefore outperforms LIN while retaining a vanishing fraction of the optimal robust screening revenue.

The revenue loss from a finite menu vanishes as $n$ grows. For LIN, the loss remains positive at every interior radius even after optimizing the interval endpoints. Equation~\eqref{eq:wass_uniform_loss_stationarity} equates the marginal revenue declines of LIN and OPT. Solving this equation numerically gives a stationary point near $\rho=0.215$ with a gap of approximately $0.013$. Whether other stationary points exist and whether this one attains the global maximum remain open questions. At zero radius the common leading shortfall cancels, leaving the linear gap. At the upper boundary the absolute gap vanishes while the relative LIN loss approaches one. A format comparison should therefore report both its monetary scale and its share of the unrestricted guarantee.

\begin{remark}[Menu Size with Maintenance Costs]
\label{rem:wass_menu_cost}
Fix $\rho\in(0,1/2)$ and suppose that the seller chooses how many prices to maintain at a cost $h>0$ per price per potential buyer. Let $n_h$ be any maximizer of $R_n(\rho)-hn$ over integers $n\geq1$. As $h\downarrow0$,
\[\sqrt{h} n_h\to\sqrt{\frac{\pi^*\ln(w^*/u^*)}{2}},\qquad
\frac{\pi^*-[R_{n_h}(\rho)-hn_h]}{\sqrt{h}}\to\sqrt{2\pi^*\ln(w^*/u^*)}.
\]
\end{remark}

For a program making $N$ offers with valuation cap $\bar v$, the break-even cost of adding one price is $N\bar v(R_{n+1}-R_n)$. The corresponding threshold for switching from LIN to an $n$-price menu is $N\bar v(R_n-R_{\LIN})$. For example, at $\rho=0.494$ the optimal three-price menu beats LIN by about $0.000015$ in normalized revenue (Theorems~\ref{thm:wass_uniform_finite} and~\ref{thm:wass_uniform_optimal}). With a \$20 valuation cap and 10,000 offers, this strict gain is worth only about \$3 in total. Even a small additional administrative cost can reverse the choice.

\subsubsection{Mean Ambiguity Set.}

By  \citet[Proposition~5]{carrasco2018optimal}, the optimal robust screening revenue is $R_{\OPT}(\mu)=\theta$, where $\theta\in(0,1)$ uniquely satisfies $\theta(1-\ln\theta)=\mu$. The price density $1/[p\ln(1/\theta)]$ on $[\theta,1]$ attains this benchmark. This revenue satisfies $R_{\OPT}(\mu)\ln(1/\mu)/\mu \to 1$ as $\mu \downarrow 0$ and $[1-R_{\OPT}(\mu)]/\sqrt{2(1-\mu)}\to 1$ as $\mu \uparrow 1$. 
%Under mean information, the ranking also reverses exactly once for each $n\geq3$, with the optimal finite menu offering the higher guarantee at low means.
 
\begin{theorem}[Revenue Rankings and Single Crossing]
\label{thm:crossing}
For every $\mu\in(0,1)$, $R_2(\mu)<R_{\LIN}(\mu)<R_{\OPT}(\mu)$. 
For each integer $n\geq3$, there is a unique threshold $\mu_n\in(0,1)$ such that $R_n(\mu)\geq R_{\LIN}(\mu)$ if and only if $\mu\leq\mu_n$, with equality exactly at $\mu_n$. The thresholds $\mu_n$ increase strictly to $1$.
\end{theorem}

Theorem~\ref{thm:crossing} shows that LIN strictly outperforms every two-price menu, even though neither class contains the other. For each $n\geq3$, the single-crossing thresholds $\mu_n$ identify when adding a price changes which format offers the higher guarantee. For $\mu_n<\mu<\mu_{n+1}$, LIN outperforms the best $n$-price menu, while the best $(n+1)$-price menu outperforms LIN. No fixed menu size dominates LIN across all means.

The boundary behavior explains the ranking reversal. As $\mu\downarrow0$, $R_n(\mu)/\mu^{1+1/n}$ converges to $(n+1)^{-1-1/n}$ for each fixed $n\geq1$ and $R_{\LIN}(\mu)/\mu^{3/2}$ converges to $2/(3\sqrt{3})$, matching the boundary asymptotics as $\rho\uparrow1/2$ with $1/2-\rho$ replaced by $\mu$ (Section~\ref{subsec:wass_uniform_comparisons}). Thus $R_2(\mu)/R_{\LIN}(\mu)\to1/2$, whereas $R_n(\mu)/R_{\LIN}(\mu)\to\infty$ for every $n\geq3$. As $\mu\uparrow1$, both guarantees approach $1$. For each fixed $n\geq1$, the scaled shortfalls $[1-R_n(\mu)]/\sqrt{1-\mu}$ and $[1-R_{\LIN}(\mu)]/\sqrt{1-\mu}$ converge to $\sqrt{2(n+1)/n}$ and $\sqrt{2}$, respectively. The strictly larger shortfall coefficient for finite menus gives LIN the higher guarantee near $1$, even though $R_n(\mu)/R_{\LIN}(\mu)\to1$. Figure~\ref{fig:mean_revenue_ratio} plots the guarantees of both formats relative to $R_{\OPT}(\mu)$. The crossings for $n=3,5,10$ occur at $\mu_n\approx0.012,0.205,0.623$, respectively. All displayed curves fall toward zero near $\mu=0$ and approach one near $\mu=1$, a boundary pattern analyzed below relative to OPT.

We next quantify the maximin revenue shortfalls of finite menus and LIN relative to optimal robust screening. The asymptotic loss formula in Proposition~\ref{prop:mean_revenue_losses}(i) also follows from \citet[Theorems~4.3(ii) and~6.1]{vaneck2026meanvariance}, by setting the mean to $1$ and the mean absolute deviation to $2(1-\mu)$ in their model.

\begin{proposition}[Revenue Losses under the Mean Ambiguity Set]
\label{prop:mean_revenue_losses}
(i)  Fix $\mu\in(0,1)$. For every integer $n\geq1$, 
$0<R_{\OPT}(\mu)-R_n(\mu)\leq1/n$.
Moreover,
$\lim_{n\to\infty}n\bigl[R_{\OPT}(\mu)-R_n(\mu)\bigr]
=(\theta/2)\ln(1/\theta)
=(\mu-\theta)/2$.
(ii) The absolute loss $R_{\OPT}(\mu)-R_{\LIN}(\mu)$ and the mean-normalized loss $[R_{\OPT}(\mu)-R_{\LIN}(\mu)]/\mu$ are positive on $(0,1)$ and extend continuously to zero at both endpoints. Their unique maximizers $\mu_{\mathrm{abs}},\mu_{\mathrm{mean}}\in(0,1)$ are the unique values of $\mu\in(0,1)$ solving
\begin{equation}
\frac{1}{\ln(1/R_{\OPT}(\mu))}=\frac{z}{1-z^2}
\quad\text{and}\quad
\frac{R_{\OPT}(\mu)}{\ln(1/R_{\OPT}(\mu))}=\frac{z^3}{1-z^2},
\label{eq:mean_loss_stationarity}
\end{equation}
respectively, satisfying $\mu_{\mathrm{mean}}<\mu_{\mathrm{abs}}$, where $z$ is the parameter in Theorem~\ref{thm:mean_opt_maximin}. Moreover, $[R_{\OPT}(\mu)-R_{\LIN}(\mu)]\ln(1/\mu)/\mu$ converges to $1$ as $\mu\downarrow0$, while $[R_{\OPT}(\mu)-R_{\LIN}(\mu)]/(1-\mu)$ converges to $1/12$ as $\mu\uparrow1$. 
\end{proposition}

For fixed $\mu$, the relative revenue loss of the optimal finite menu is $1-R_n(\mu)/R_{\OPT}(\mu)=\ln(1/\theta)/(2n)+o(1/n)$ as $n\to\infty$, with the same dependence on the logarithmic price range of the optimal mechanism as in Proposition~\ref{prop:wass_revenue_losses}(i). Under the per-price maintenance cost in Remark~\ref{rem:wass_menu_cost}, the optimal finite-menu size satisfies $n_h=\sqrt{(\mu-\theta)/(2h)}[1+o(1)]$ as $h\downarrow0$. For fixed $n$, however, $R_n(\mu)/R_{\OPT}(\mu)$ tends to $0$ as $\mu\downarrow0$ and to $1$ as $\mu\uparrow1$. No fixed menu size therefore guarantees a positive fraction of $R_{\OPT}(\mu)$ uniformly over interior means.

The first equation in \eqref{eq:mean_loss_stationarity} equates the marginal revenue gains of OPT and LIN, while the second equates the marginal loss to the average loss per unit of mean. At $\mu_{\mathrm{mean}}$, the marginal loss is therefore strictly positive and the absolute loss is still rising, which explains why $\mu_{\mathrm{mean}}<\mu_{\mathrm{abs}}$.
Solving \eqref{eq:mean_loss_stationarity} numerically gives a maximum absolute loss of about $0.0184$ at $\mu_{\mathrm{abs}}\approx0.471$ and a maximum mean-normalized loss of about $9.23\%$ at $\mu_{\mathrm{mean}}\approx0.011$.

Although both the absolute loss and the mean-normalized loss vanish near the endpoints of $(0,1)$, the revenue ratio $R_{\LIN}(\mu)/R_{\OPT}(\mu)$ behaves oppositely at the two boundaries. As $\mu\downarrow0$, both revenues vanish, yet $R_{\LIN}(\mu)$ decays faster than $R_{\OPT}(\mu)$, so $R_{\LIN}(\mu)/R_{\OPT}(\mu)\to0$. As $\mu\uparrow1$, both revenues approach $1$ with the same leading shortfall $\sqrt{2(1-\mu)}$, which cancels in their difference to leave a linear gap of $(1-\mu)/12$. Thus, even when the absolute and mean-normalized losses are small, LIN can still lose almost all of $R_{\OPT}(\mu)$ when the mean valuation is low.

\subsection{Menu Size Requirements}
\label{subsec:menu_size_requirements}
We now take the LIN guarantee as the revenue target. For either ambiguity set $\mathcal{F}$ and an allowable revenue shortfall $\varepsilon\geq 0$ per potential buyer, define
\[
n_{\varepsilon}(\mathcal{F})
=\min\{n\in\mathbb{Z}_{\geq 1}\mid R_n(\mathcal{F})\geq R_{\LIN}(\mathcal{F})-\varepsilon\}.
\]
We write $n_{\varepsilon}(\rho)$ for the uniform-reference Wasserstein ambiguity model and $n_{\varepsilon}(\mu)$ for the mean ambiguity model. At zero tolerance, the finite menu must attain or exceed the LIN guarantee.

\begin{proposition}[Menu Size for Matching the LIN Guarantee]
\label{prop:menu_size_requirements}
The following statements hold.
\begin{enumerate}[(i)]
\item {Under the Wasserstein ambiguity set with a uniform reference distribution, the exact matching size satisfies $\lim_{\rho\downarrow0}\rho^{2/3}n_0(\rho)=3^{1/3}/2$, and the crossing thresholds in Theorem~\ref{thm:wass_uniform_crossing} satisfy $\lim_{n\to\infty}n^{3/2}\rho_n=\sqrt{3/8}$.}
\item Under the mean ambiguity set, the exact matching size satisfies $\lim_{\mu\uparrow1}n_0(\mu)\sqrt{1-\mu}=6\sqrt{2}$, and the crossing thresholds in Theorem~\ref{thm:crossing} satisfy $\lim_{n\to\infty}n^2(1-\mu_n)=72$.
\item Let $[L^*, H^*]$ be an optimal LIN interval for a nonempty ambiguity set $\mathcal{F}$. For every integer \mbox{$n\geq1$},
$R_n(\mathcal{F})\geq R_{\LIN}(\mathcal{F})-(H^*-L^*)/(2n)$.
Consequently, for every $\varepsilon>0$, \mbox{$n_\varepsilon(\mathcal{F})\leq\max\bigl\{1,\lceil(H^*-L^*)/(2\varepsilon)\rceil\bigr\}$}.
\end{enumerate}
\end{proposition}

Parts (i) and (ii) show that exact matching requires arbitrarily many prices as $\rho\downarrow0$ and $\mu\uparrow1$, respectively, even though $R_{\LIN}-R_n\to0$ for every fixed $n$ in both limits. By Theorems~\ref{thm:wass_uniform_crossing} and \ref{thm:crossing}, $n_0(\rho)=\min\{n\in\mathbb{Z}_{\geq3}\mid\rho\geq\rho_n\}$ is nonincreasing on $(0,1/2)$ and $n_0(\mu)=\min\{n\in\mathbb{Z}_{\geq3}\mid\mu\leq\mu_n\}$ is nondecreasing on $(0,1)$. They equal $3$ on $[\rho_3,1/2)$ and $(0,\mu_3]$, respectively.

Part (iii) gives a sufficient count for any positive tolerance. Its revenue bound follows by partitioning the optimal LIN interval into $n$ equal subintervals and rounding each draw down to the left endpoint of its subinterval. The exact minimum $n_\varepsilon(\mathcal{F})$ can be smaller. Under the Wasserstein ambiguity set with a uniform reference distribution, it can be obtained by solving the scalar equation~\eqref{eq:wass_tolerance_root_s3} when one price falls short of the target. Under the mean ambiguity set, \eqref{eq:mean_tolerance_exact} gives the exact minimum using the $W_{-1}$ branch of the Lambert function.

\begin{figure}[htbp]
  \vspace{-0.1in}
\FIGURE
{\begin{minipage}{\linewidth}
\centering
\figurepanel{~Wasserstein Ambiguity Set}{fig:wass_menu_size}
{\includegraphics[height=0.34\linewidth]{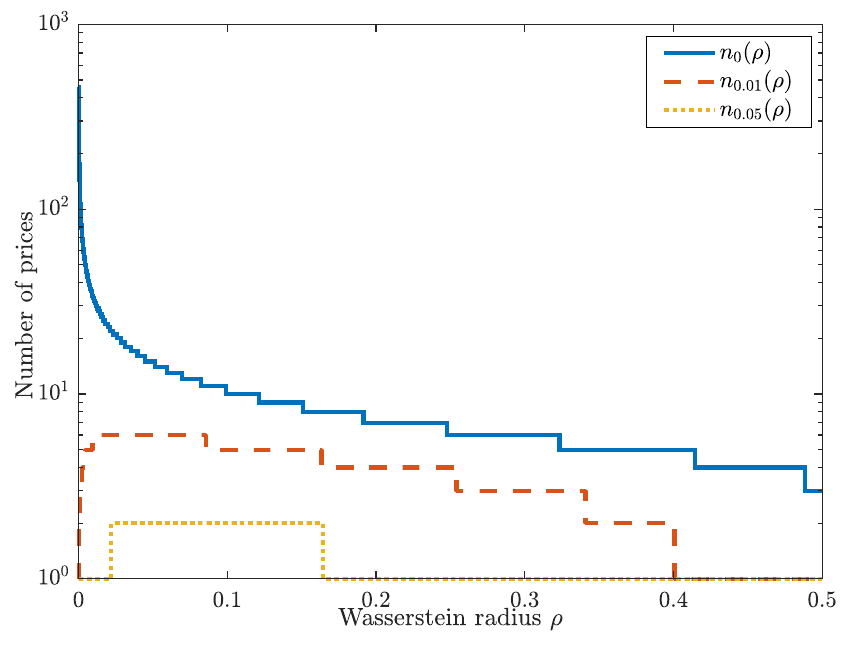}}\hfill
\figurepanel{~Mean Ambiguity Set}{fig:mean_menu_size}
{\includegraphics[height=0.34\linewidth]{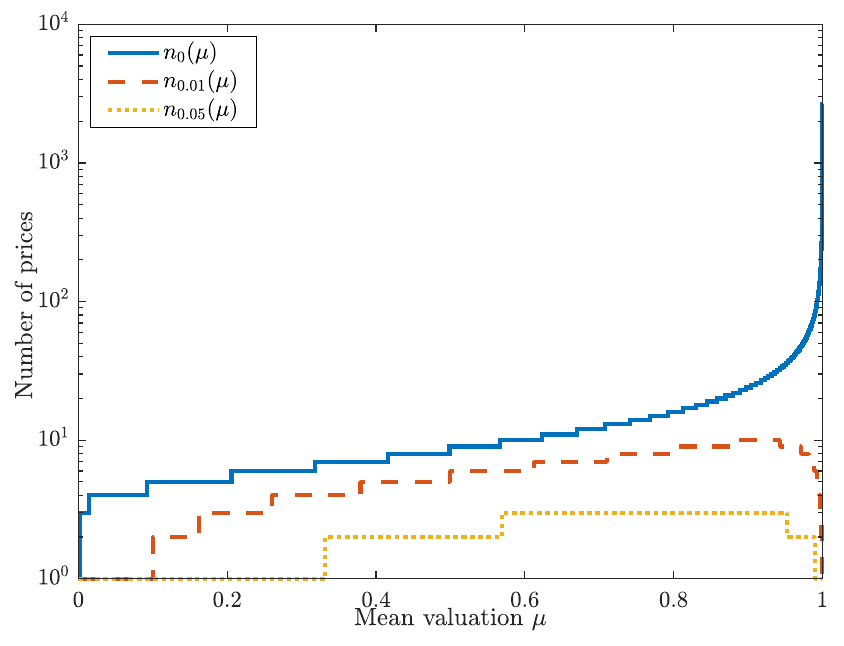}}
\end{minipage}}
{Minimum Menu Size for Additive Approximation of the LIN Guarantee\label{fig:menu_size_matching}}
{The solid, dashed, and dotted curves correspond to additive tolerances of $0$, $0.01$, and $0.05$, respectively.}
\vspace{-0.2in}
\end{figure}

At $\rho=0.01$, exact matching requires 33 prices, compared with 6 for $\varepsilon=0.01$ and 1 for $\varepsilon=0.05$ (Figure~\ref{fig:menu_size_matching}\subref{fig:wass_menu_size}). At $\mu=0.99$, the corresponding counts are 82, 6, and 2 (Figure~\ref{fig:menu_size_matching}\subref{fig:mean_menu_size}).
In both models, a single price eventually suffices near either boundary for any fixed positive tolerance because $R_{\LIN}-R_1\to0$. A seller can therefore determine the acceptable revenue shortfall before deciding how many prices to authorize.

\section{Information, Population Revenue, and Stability}
\label{sec:information_performance}
Section~\ref{sec:pricing_formats} compares the worst-case revenue guarantees of finite menus and uniform random pricing for a given ambiguity set. To guide the seller's choice of pricing format, we examine three further questions. We study when retained moment information makes uniform random pricing optimal among all feasible mechanisms (Section~\ref{sec:information}), whether a higher revenue guarantee implies higher population revenue under a common valuation distribution (Section~\ref{sec:realized}), and how sensitive revenue is to distributional perturbations and mean estimation (Section~\ref{subsec:revenue_stability}).

\subsection{Uniform Random Pricing under Retained Moment Information}
\label{sec:information}

Fix a cap $c\in(0,1]$ before data collection, and let $\mathbb{F}_0\in\mathcal{P}$ denote the true valuation distribution. The seller draws a randomized price $\tilde{p}\sim\operatorname{Unif}[0,c]$ independently of valuation $\tilde{v}\sim\mathbb{F}_0$, and observes only the price $\tilde{p}$ and purchase decision $\mathbf{1}_{\{\tilde{v}\geq\tilde{p}\}}$. Prices in $[0,c]$ cannot distinguish valuations at or above $c$, motivating summaries of the capped valuation $\tilde{v}\wedge c$. Taking the retained population summaries as given, we characterize when LIN attains the optimal robust screening revenue and bound its revenue loss otherwise. The seller can choose a different price distribution for subsequent sales.

\subsubsection{Optimality and Revenue Loss under a Generalized Moment.}
\label{subsec:information_shape}
Let $\phi\colon[0,c]\to[0,\infty)$ be absolutely continuous, with $\phi(0)=0$ and a continuous, strictly positive derivative on $(0,c]$. The seller knows the generalized moment $m\in(0,\phi(c))$ of the capped valuation $\tilde{v}\wedge c$ and considers the ambiguity set 
\begin{equation}
\mathcal{F}_{\phi,m}=\left\{\mathbb{F}\in\mathcal{P}\mid\mathbb{E}_{\mathbb{F}}[\phi(\tilde{v}\wedge c)]=m\right\}.
\label{eq:capped_generalized_moment_set}
\end{equation}
The dependence on $c$ is implicit in the domain of $\phi$. For example, $\phi(v)=v$ and $\phi(v)=v^2$ give the capped mean and capped second moment, respectively. Valuations remain in $[0,1]$. Setting $c=1$ gives an uncapped moment.  
The uniform price experiment identifies $m$ from observed prices and purchase decisions. Conditioning on $\tilde{v}$ and integrating over $\tilde{p}$ gives $m=\mathbb{E}[c\phi'(\tilde{p})\mathbf{1}_{\{\tilde{v}\geq\tilde{p}\}}]$. The ambiguity set in \eqref{eq:capped_generalized_moment_set} retains only this weighted average.

\citet{carrasco2018optimal} characterize optimal robust screening under mean and bounded support information, and note that their moment-based approach extends to general increasing moment functions (footnote 5). We apply this approach to a capped generalized moment and establish the following characterization, including uniqueness of the optimal price distribution.

\begin{proposition}[Optimal Robust Screening]
\label{prop:information_shape}
There is a unique $p_0\in(0,c)$ satisfying
\begin{equation}
m=\phi(p_0)+p_0\int_{p_0}^c\frac{\phi'(p)}{p}\dd p.
\label{eq:moment_cutoff}
\end{equation}
The unique optimal price distribution has density
\begin{equation}
g^*(p)=\frac{\phi'(p)/p}{\int_{p_0}^c\phi'(s)/s\dd s},
\qquad p\in[p_0,c],
\label{eq:moment_shape_density}
\end{equation}
with $g^*(p)=0$ elsewhere. The corresponding allocation rule is $q^*(v)=\int_0^v g^*(p)\dd p$, and the optimal robust screening revenue is $R_{\OPT}(\mathcal{F}_{\phi,m})=p_0$. 
\end{proposition}

The price density $g^*$ guarantees expected revenue of at least $p_0$ for every $\mathbb{F}\in\mathcal{F}_{\phi,m}$. Conversely, consider the distribution $\mathbb{F}^*\in\mathcal{P}$ with survival function $\bar{\mathbb{F}}^*(p)=\min\{1,p_0/p\}$ for $0<p\leq c$ and $\bar{\mathbb{F}}^*(p)=0$ for $p>c$. This distribution belongs to $\mathcal{F}_{\phi,m}$ by \eqref{eq:moment_cutoff}. Under $\mathbb{F}^*$, every posted price earns $p\bar{\mathbb{F}}^*(p)\leq p_0$, with equality on $[p_0,c]$, so no mechanism in $\mathcal{M}$ can earn more than $p_0$. Thus $g^*$ is optimal and $\mathbb{F}^*$ is a worst-case distribution. The key to uniqueness of the optimal price distribution is that every optimal rule must have a payment function that is affine in $\phi(v)$ on $[p_0,c]$ and vanishes at $p_0$. 

The function $\phi'(p)/p$ determines the relative weights assigned to active prices, while the moment level $m$ determines the cutoff $p_0$. For $\phi(v)=v^r$, $r>0$, the density is proportional to $p^{r-2}$. It decreases when $r<2$, is constant when $r=2$, and increases when $r>2$. The case $r=1$ with $c=1$ recovers the mechanism under mean information in \citet[Proposition~5]{carrasco2018optimal}.

Because the optimal price density in \eqref{eq:moment_shape_density} is proportional to $\phi'(p)/p$ on $[p_0,c]$, we measure its departure from uniformity by
\[
\gamma=\ln\frac{\max_{p\in[p_0,c]}\{\phi'(p)/p\}}{\min_{p\in[p_0,c]}\{\phi'(p)/p\}}.
\]
The maintained assumptions make both extrema finite and strictly positive. Hence $\gamma\geq0$, with equality exactly when the optimal price density is constant on $[p_0,c]$.

\begin{theorem}[Optimality and Revenue Loss of Uniform Random Pricing]
\label{thm:generalized_moment_lin}
Under the conditions of Proposition~\ref{prop:information_shape}, for each $m\in(0,\phi(c))$ let $p_0$ be the solution of \eqref{eq:moment_cutoff}. 
\begin{enumerate}[(i)]
\item For a given $m$, $R_{\LIN}(\mathcal{F}_{\phi,m})=R_{\OPT}(\mathcal{F}_{\phi,m})$ if and only if  $\gamma=0$, or equivalently, $\phi(v)=K_0+Kv^2$ on $[p_0,c]$ for some $K_0\in\mathbb{R}$ and $K>0$. In this case, $M_{p_0,c}$ is the unique optimal LIN mechanism. Moreover, LIN attains $R_{\OPT}(\mathcal{F}_{\phi,m})$ for every $m\in(0,\phi(c))$ if and only if $\phi(v)=Kv^2$ on $[0,c]$ for some $K>0$. Then, for each such $m$, the unique optimal LIN mechanism is $M_{p_0,c}$, with $R_{\LIN}=R_{\OPT}=p_0=c-\sqrt{c^2-m/K}$.
\item The revenue loss from optimized LIN satisfies
\begin{equation}
0\leq R_{\OPT}(\mathcal{F}_{\phi,m}) - R_{\LIN}(\mathcal{F}_{\phi,m}) \leq \min\bigl\{c\tanh(\gamma/4),\, p_0(1-e^{-\gamma})\bigr\}.
\label{eq:near_quadratic_bound}
\end{equation}
The same upper bound applies to the revenue loss from using $M_{p_0,c}$ without optimizing the interval endpoints.
\end{enumerate}
\end{theorem}

Under the mean ambiguity set of Section~\ref{sec:mean}, the optimal menu with any fixed $n\geq3$ prices outperforms LIN when the mean is sufficiently low. When the seller knows only the capped second moment, $\phi(v)=v^2$ and $\gamma=0$. Hence LIN attains the optimal robust screening revenue, so no finite menu can improve the maximin guarantee.

When $\gamma>0$, $R_{\LIN}<R_{\OPT}$. The upper bound  shows that the loss tends to zero as $\gamma\downarrow0$. Because $R_n-R_{\LIN}\leq R_{\OPT}-R_{\LIN}$ for every $n$, the same bound limits any positive revenue advantage of a finite menu over optimized LIN.
If the bound in \eqref{eq:near_quadratic_bound} does not exceed the seller's tolerated shortfall from $R_{\OPT}$, the seller can use $M_{p_0,c}$ directly. This rule guarantees at least $p_0e^{-\gamma}$, an $e^{-\gamma}$ fraction of the optimal robust screening revenue. For $\phi(v)=v^r$, $r>0$, we have $\gamma=|r-2|\ln(c/p_0)$, so the bound is small when $r$ is close to $2$ or $p_0$ is close to $c$.

\subsubsection{Additional Capped Mean Information.}
\label{subsec:additional_mean_information}

We now examine whether the optimality of LIN under the capped second moment alone persists when the seller also retains the capped mean from the same price experiment. Conditioning on $\tilde{v}$ gives
\[
\mathbb{E}[c\mathbf{1}_{\{\tilde{v}\geq \tilde{p}\}}]=\mathbb{E}_{\mathbb{F}_0}[\tilde{v}\wedge c],
\qquad
\mathbb{E}[2c\tilde{p}\mathbf{1}_{\{\tilde{v}\geq \tilde{p}\}}]=\mathbb{E}_{\mathbb{F}_0}[(\tilde{v}\wedge c)^2].\] 
Multiplying the purchase rate by $c$ gives the capped mean, and multiplying average revenue per offer by $2c$ gives the capped second moment. The joint distribution of prices and purchase decisions contains information beyond these summaries, and each pricing class is reoptimized under the retained information.

We treat both population moments as known and consider the set
$$\mathcal{F}_{c,\nu,m}=\{\mathbb{F}\in\mathcal{P}\mid\mathbb{E}_{\mathbb{F}}[\tilde{v}\wedge c]=\nu,\ \mathbb{E}_{\mathbb{F}}[(\tilde{v}\wedge c)^2]=m\}.$$ 
This set is nonempty exactly when the moment pair $(\nu,m)$ satisfies $0\leq\nu\leq c$ and $\nu^2\leq m\leq c\nu$. At $m=\nu^2$ or $m=c\nu$, deterministic pricing is robustly optimal, with $R_n=R_{\LIN}=R_{\OPT}=\nu$ for every $n\geq1$. 
For interior moment pairs $\nu^2<m<c\nu$, Theorem~\ref{thm:generalized_moment_lin}(i) with $\phi(v)=v^2$ gives $p_0=c-\sqrt{c^2-m}$ as the optimal robust screening revenue under the capped second moment alone.
We can restrict Nature to distributions on $[0,c]$ and rescale valuations to $[0,1]$.
The optimal screening mechanisms for the resulting mean--variance problem follow from \citet[Theorem~EC.1 and Proposition~EC.1]{chen2024screening}. The following result characterizes when optimized LIN attains the same revenue guarantee.

\begin{proposition}[Uniform Random Pricing with Two Capped Moments]
\label{prop:joint_capped_moments}
Fix $c\in(0,1]$, suppose $\nu^2<m<c\nu$, and let $p_0=c-\sqrt{c^2-m}$. On $\mathcal{F}_{c,\nu,m}$, $R_{\LIN}=R_{\OPT}$ if and only if $\nu=p_0[1+\ln(c/p_0)]$. When this moment condition holds, the LIN mechanism $M_{p_0,c}$ is robustly optimal with revenue $p_0$. Otherwise, the optimized LIN is strictly suboptimal, and $R_n>R_{\LIN}$ for all sufficiently large $n$.
\end{proposition}

For interior moment pairs on the curve $\nu=p_0[1+\ln(c/p_0)]$, the equal-revenue distribution $\mathbb{F}^*$ constructed after Proposition~\ref{prop:information_shape} belongs to $\mathcal{F}_{c,\nu,m}$, so both $M_{p_0,c}$ and the nonuniform optimal mechanism under the capped mean alone attain $p_0$. Because optimal mechanisms under two capped moments need not be unique, we rule out every LIN interval off the curve to establish $R_{\LIN}<R_{\OPT}$. Adding the capped mean weakly increases each format's maximin revenue. For a seller who already records revenue per offer, retaining the purchase rate from the same experiment can therefore change which format offers stronger protection.

\subsection{Population Revenue across Evaluation Distributions}
\label{sec:realized}

A higher maximin guarantee need not imply higher population revenue, even when the evaluation distribution belongs to the ambiguity set. A mechanism's \emph{population revenue} under a specified valuation distribution is its expected payment per potential buyer, averaged over valuations and mechanism randomization.

Fix either the Wasserstein ball $\mathcal{F}(\mathbb{U},\rho)$ with $\rho\in(0,1/2)$ or the mean ambiguity set $\mathcal{F}_{\mu}$ with $\mu\in(0,1)$. Let $M_n$ ($n\geq1$) and $M_{\LIN}=M_{L^*,H^*}$ denote the optimal $n$-price menu and the optimal LIN mechanism from Section~\ref{sec:pricing_formats}, respectively. We compare $M_1$, $M_2$, $M_3$, and $M_{\LIN}$, since LIN strictly outperforms every two-price menu in maximin revenue, whereas a third price can reverse this ranking (Theorems~\ref{thm:wass_uniform_crossing} and \ref{thm:crossing}).

We evaluate these mechanisms under a common valuation distribution $\mathbb{F}$, holding their robustly optimized designs fixed. For $M_n$ with optimal prices $p_1^*,\ldots,p_n^*$ and $M_{\LIN}$ with optimal interval $[L^*,H^*]$, their population revenues under $\mathbb{F}$ are
\[
\begin{aligned}
\Rev(M_n,\mathbb{F}) =\frac{1}{n}\sum_{i=1}^n p_i^*\bar{\mathbb{F}}(p_i^*),\qquad 
\Rev(M_{\LIN},\mathbb{F}) =\frac{1}{H^*-L^*}\int_{L^*}^{H^*}p\bar{\mathbb{F}}(p)\dd p.
\end{aligned}
\]

\citet{ma2026optimization} use Beta valuation distributions to evaluate robust pricing mechanisms. To isolate the effect of valuation concentration at a fixed mean, we evaluate the four mechanisms under $\mathbb{F}_{\mu,\kappa}=\operatorname{Beta}(\kappa\mu,\kappa(1-\mu))$, with $\mu\in(0,1)$ and $\kappa>0$. At fixed mean $\mu$, the variance is $\mu(1-\mu)/(\kappa+1)$. For large $\kappa$, valuations concentrate near $\mu$, so revenue depends on which prices buyers accept near the mean. Let $t_j(v)$ denote the expected payment at valuation $v$ under $M_j$ for $j\in\{1,2,3,\LIN\}$. As $\kappa\downarrow0$, valuations concentrate near $0$ and $1$ with limiting weights $1-\mu$ and $\mu$, respectively. The limiting revenue of $M_j$ is therefore $\mu t_j(1)$, where $t_j(1)$ is its expected posted price.

{Under the Wasserstein ball $\mathcal{F}_\rho$ with $\rho\in(0,1/2)$, we fix the evaluation mean at $1/2$, the mean of the uniform reference $\mathbb{U}$, and evaluate the mechanisms under the symmetric Beta family $\mathbb{F}_{1/2,\kappa}$.} An evaluation distribution belongs to $\mathcal{F}_\rho$ precisely when $D(\kappa)\leq\rho$, where
\begin{equation*}
D(\kappa)=d(\mathbb{F}_{1/2,\kappa},\mathbb{U})=\left|\frac{1}{4}-\frac{2^{1-\kappa}}{\kappa B(\kappa/2,\kappa/2)}\right|.
\end{equation*}
Here $B$ denotes the beta function. The distance decreases strictly to zero at $\kappa=2$ and then increases strictly, with limit $1/4$ at both concentration extremes. For $\rho<1/4$, $\mathbb{F}_{1/2,\kappa}$ belongs to $\mathcal{F}_\rho$ exactly when $\kappa$ lies in an intermediate interval. For $\rho\geq1/4$, the entire evaluation family lies in the Wasserstein ambiguity set. {Under the mean ambiguity set $\mathcal{F}_\mu$ with $\mu\in(0,1)$, every evaluation distribution $\mathbb{F}_{\mu,\kappa}$ belongs to $\mathcal{F}_\mu$, so varying $\kappa$ compares the same four mechanisms across valuation environments that all satisfy the seller's mean restriction.}

\begin{proposition}[Revenue Maximizers at Extreme Concentrations]
\label{prop:population_concentrated_choice}
{The population revenue maximizers among the four robustly optimized mechanisms $M_1$, $M_2$, $M_3$, and $M_{\LIN}$ at extreme concentrations are as follows.}
\begin{enumerate}[(i)]
\item For the mechanisms designed under $\mathcal{F}_\rho$ and evaluated under $\mathbb{F}_{1/2,\kappa}$, the equation $t_{\LIN}(1/2)=t_3(1)$ holds at exactly two radii $\underline{\rho}$ and $\overline{\rho}$ in $(0,1/2)$, which satisfy $(5-2\sqrt{5})/4<\underline{\rho}<\overline{\rho}<1/2$, and $\overline{\rho}$ is the unique solution of $t_{\LIN}(1)=t_3(1)$. For each fixed $\rho\in(0,1/2)$, the unique revenue maximizer for all sufficiently large $\kappa$ is
\[
\begin{cases}
M_2, & 0<\rho\leq(5-2\sqrt{5})/4,\\
M_3, & (5-2\sqrt{5})/4<\rho<\underline{\rho},\\
M_{\LIN}, & \underline{\rho}\leq\rho\leq\overline{\rho},\\
M_3, & \overline{\rho}<\rho<1/2,
\end{cases}
\]
and for all sufficiently small positive $\kappa$, it is $M_{\LIN}$ if $\rho\leq\overline{\rho}$ and $M_3$ otherwise.
\item For the mechanisms designed under $\mathcal{F}_\mu$ and evaluated under $\mathbb{F}_{\mu,\kappa}$, the equation $t_{\LIN}(1)=t_3(1)$ holds at a unique mean $\bar{\mu}\in(0,1)$. For each fixed $\mu\in(0,1)$, the unique revenue maximizer for all sufficiently large $\kappa$ is
\[
\begin{cases}
M_1, & 0<\mu\leq1/2,\\
M_2, & 1/2<\mu\leq(1+\sqrt{13})/6,\\
M_3, & (1+\sqrt{13})/6<\mu<1,
\end{cases}
\]
and for all sufficiently small positive $\kappa$, it is $M_{\LIN}$ if $\mu\geq\bar{\mu}$ and $M_3$ otherwise.
\end{enumerate}
\end{proposition}

{For each fixed design parameter, the two ambiguity sets produce different format rankings once $\kappa$ is sufficiently large because they position prices differently relative to the evaluation mean. Under the Wasserstein ball, $M_1$ never wins in this regime, whereas $M_{\LIN}$ wins on $[\underline{\rho},\overline{\rho}]$, reflecting a trade-off between sale probability and the price paid when a sale occurs.} At small radii, the winning finite menu ($M_2$ or $M_3$) places all prices below the evaluation mean, whereas some LIN prices are too high for concentrated buyers to accept. In the intermediate region, the finite menus already sell with probability approaching $1$, but LIN earns a higher average price among accepted offers, enough to offset any remaining disadvantage in sale probability. Near the upper radius boundary, all four mechanisms post prices below the evaluation mean and sell with probability approaching $1$, so the higher expected posted price of $M_3$ becomes decisive. 
{Under the mean ambiguity set, the optimal LIN interval always extends above the mean, so concentrated buyers rarely accept its upper prices and $M_{\LIN}$ never wins. Instead, the winning format moves from $M_1$ to $M_2$ and then to $M_3$ as the mean rises above the highest price of the next larger menu. All prices of the larger menu are then accepted with probability approaching $1$, allowing its higher expected posted price to translate into higher revenue.}

{For each fixed design parameter, both ambiguity sets exhibit the same ranking principle once $\kappa$ is sufficiently small. Buyers near the upper support bound generate almost all revenue, so expected posted prices $t_j(1)$ determine the limiting ranking. Because $t_1(1)<t_2(1)<t_3(1)$ in both settings, only $M_{\LIN}$ and $M_3$ can maximize revenue for sufficiently small positive $\kappa$, and the mechanism with the higher expected posted price wins. When their expected posted prices coincide, namely at $\overline{\rho}$ and $\bar{\mu}$, the two mechanisms have the same limiting revenue, but $M_{\LIN}$ earns strictly more for all sufficiently small positive $\kappa$.}

\begin{figure}[htbp]
  \vspace{-0.1in}
\FIGURE
{\begin{minipage}{\linewidth}
\centering
\figurepanel{~Wasserstein Ambiguity Set}{fig:population_choice_wass}
{\includegraphics[width=0.45\linewidth]{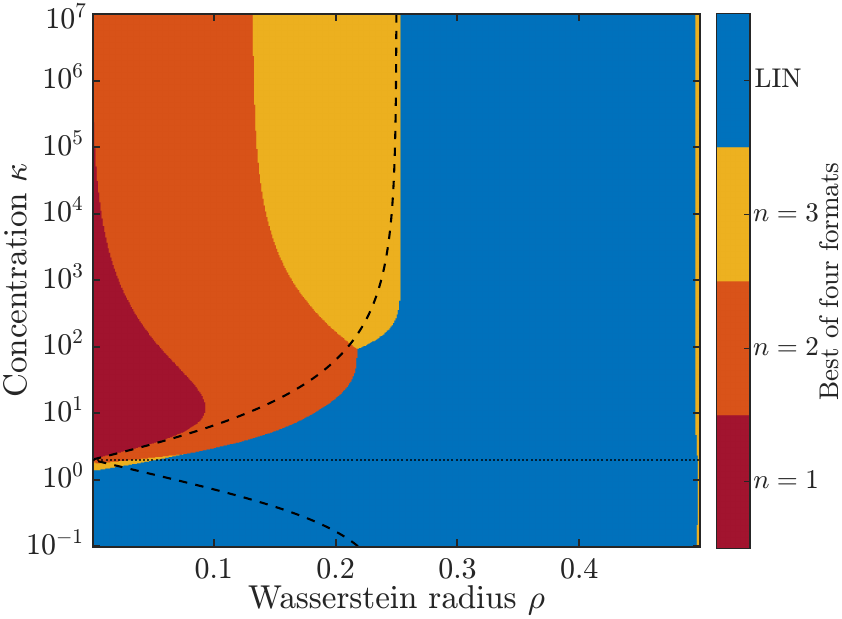}}\hfill
\figurepanel{~Mean Ambiguity Set}{fig:population_choice_mean}
{\includegraphics[width=0.45\linewidth]{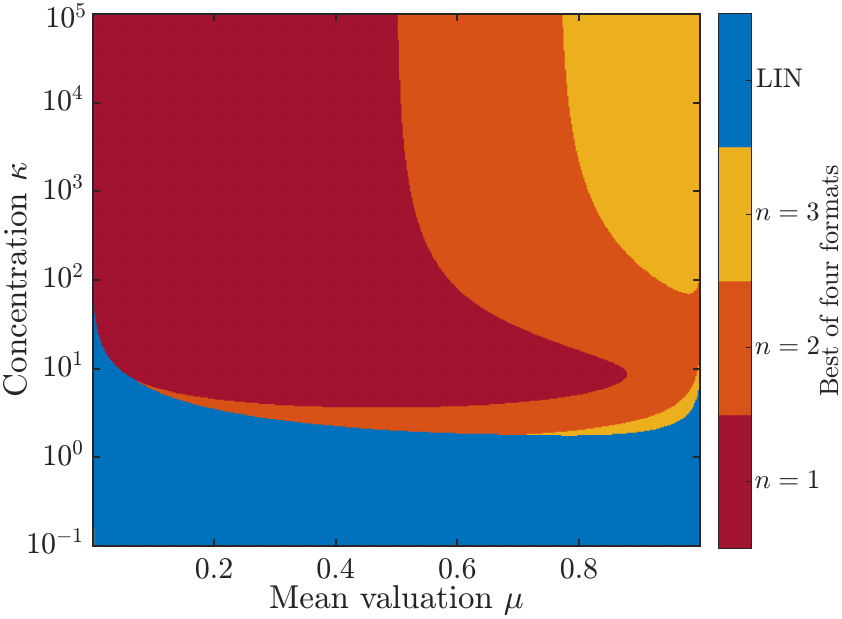}}
\end{minipage}}
{Population Revenue Maximizers among Four Pricing Formats\label{fig:population_format_choice}}
{At each parameter pair, all four robustly optimized mechanisms are evaluated under the same Beta distribution. In panel~\subref{fig:population_choice_wass}, the dashed curve marks $D(\kappa)=\rho$. Evaluation distributions on or to its right belong to $\mathcal{F}(\mathbb{U},\rho)$. The dotted line marks $\kappa=2$, where $\mathbb{F}_{1/2,2}=\mathbb{U}$. In panel~\subref{fig:population_choice_mean}, all evaluation distributions belong to $\mathcal{F}_\mu$.}
\vspace{-0.2in}
\end{figure}

Figure~\ref{fig:population_format_choice} shows that the revenue maximizer among the four formats at intermediate concentrations can differ from the winners at both extremes. In panel~\subref{fig:population_choice_wass}, the single posted price $M_1$ outperforms the other three formats in an intermediate concentration region, even though it never wins at either extreme. Similarly, in panel~\subref{fig:population_choice_mean}, $M_1$ wins at intermediate concentrations even for some $\mu>1/2$, where $M_2$ or $M_3$ leads for sufficiently large $\kappa$ and $M_{\LIN}$ leads for sufficiently small positive $\kappa$. A seller using these comparisons should first check whether the evaluation law meets the design restrictions. In panel~(a), for example, neither concentration extreme is admissible when $\rho<1/4$.

\subsection{Revenue Stability}
\label{subsec:revenue_stability}
For a fixed pricing rule, a small perturbation of the valuation distribution can reduce revenue by shifting probability mass just below a posted price. When the valuation distribution is fixed, refitting a menu to an estimated mean can cause a similar loss if a price rises above a valuation atom.

\subsubsection{Revenue Sensitivity of Fixed Pricing Rules.}
\label{subsec:revenue_transport_sensitivity}

We now quantify local revenue sensitivity without restricting the evaluation distribution to the Beta family. For a fixed mechanism $M\in\mathcal{M}$ and baseline distribution $\mathbb{F}_0\in\mathcal{P}$, define
$$\Delta_M(\mathbb{F}_0,\eta)
=\Rev(M,\mathbb{F}_0)
-\inf_{\mathbb{F}\in\mathcal{F}(\mathbb{F}_0,\eta)}\Rev(M,\mathbb{F}),
\qquad \eta>0.$$ 
The quantity $\Delta_M(\mathbb{F}_0,\eta)$ measures the largest revenue loss of the fixed mechanism $M$ over a Wasserstein ball of radius $\eta$ around $\mathbb{F}_0$. This perturbation ball need not coincide with the ambiguity set used to optimize $M$.

\begin{proposition}[Distributional Sensitivity of a Fixed Mechanism]
\label{prop:revenue_transport_sensitivity}
Let $M\in\mathcal{M}_n$ be a fixed mechanism with $k\in\{1,\ldots,n\}$ distinct positive prices $0<p_1<\cdots<p_k\leq1$ and corresponding probabilities $x_i>0$. For every $\mathbb{F}_0\in\mathcal{P}$, we have $\lim_{\eta\downarrow0}\Delta_M(\mathbb{F}_0,\eta)=\sum_{i=1}^k p_i x_i \Pr_{\mathbb{F}_0}(\tilde{v}=p_i)$.
If all positive prices are strictly below $1$ and $\mathbb{F}_0$ has a locally Lipschitz density $f_0$ near each price, with $f_0(p_i)>0$, then 
\begin{equation}
\Delta_M(\mathbb{F}_0,\eta)=\left(2\eta\sum_{i=1}^k f_0(p_i)(p_i x_i)^2\right)^{1/2}+O(\eta),\qquad \eta\downarrow0.
\label{eq:revenue_transport_sqrt}
\end{equation}
For any fixed $M\in\mathcal{M}$ with a $K$-Lipschitz payment, $0\leq\Delta_M(\mathbb{F}_0,\eta)\leq K\eta$ for every $\mathbb{F}_0\in\mathcal{P}$ and $\eta>0$.
\end{proposition}

Finite-menu sensitivity arises from payment jumps at selected prices. If $\mathbb{F}_0$ has an atom at $p_i$, moving that mass just below $p_i$ incurs arbitrarily small transportation cost but eliminates revenue $p_ix_i\Pr_{\mathbb{F}_0}(\tilde{v}=p_i)$. Under density assumptions, moving valuations from $[p_i,p_i+\varepsilon]$ to just below $p_i$ incurs transportation cost of order $\varepsilon^2$ but reduces revenue by order $\varepsilon$, explaining the square root loss in \eqref{eq:revenue_transport_sqrt}. Two equal-sized menus can therefore differ in sensitivity through price locations, draw probabilities, and local valuation densities.

A fixed LIN mechanism with $L<H$ has an $H/(H-L)$-Lipschitz payment, so its loss is at most $[H/(H-L)]\eta$, including at atomic baselines. Under density conditions in Proposition~\ref{prop:revenue_transport_sensitivity}, this loss is smaller than that of a fixed finite menu for sufficiently small $\eta$. Because any mechanism with bounded price density has a Lipschitz payment, the optimal robust screening mechanisms under the mean ambiguity set and the Wasserstein ambiguity set with a uniform reference distribution have Lipschitz payments at interior parameters, so their local losses are $O(\eta)$. On a currency grid, even a uniform draw over consecutive prices is a finite menu. The seller can assess its exposure by checking how many bids equal each quoted price.

\subsubsection{Revenue Consistency under Mean Estimation.}
\label{subsec:population_estimated_mean}
In the price experiment of Section~\ref{sec:information}, the seller observes prices and purchase decisions. Here the seller directly observes independent and identically distributed valuations $\tilde{v}_1,\ldots,\tilde{v}_N$ from a fixed distribution $\mathbb{F}_0$ with mean $\mu=\mathbb{E}_{\mathbb{F}_0}[\tilde{v}]\in(0,1)$. Let $\widehat{\mu}_N=(1/N)\sum_{i=1}^N \tilde{v}_i$ denote their sample mean.

For each $u\in[0,1]$, let $M_j(u)$ be the mechanism in format
$j\in\{n,\LIN,\OPT\}$ optimized over the mean ambiguity set $\mathcal{F}_u$, as characterized
in Section~\ref{sec:pricing_formats}, and define
$\Rev_j(u)=\Rev(M_j(u),\mathbb{F}_0)$. Thus $\Rev_j(\widehat{\mu}_N)$ is the mechanism's population revenue conditional on the estimation sample, whereas $\Rev_j(\mu)$ uses the true mean. For a fixed $n\geq1$, the menu prices $p_i(u)$, $i=1,\ldots,n$, are continuous and strictly increasing in $u$, each with probability $1/n$. At $u=0$ and $u=1$, take every format to post the corresponding endpoint. Price convergence then follows from mean consistency, but revenue convergence can fail at valuation atoms.

\begin{proposition}[Revenue Discontinuity under Mean Estimation]
\label{prop:mean_estimation_atoms} 
Fix $n\geq1$ and define $A_n(\mu)=(1/n)\sum_{i=1}^n p_i(\mu)\Pr_{\mathbb{F}_0}(\tilde{v}=p_i(\mu))$. 
\begin{enumerate}[(i)]
\item $\Rev_n(\mu^-)=\Rev_n(\mu)$ and $\Rev_n(\mu^+)=\Rev_n(\mu)-A_n(\mu)$.
\item If $\mathbb{F}_0$ has positive variance, then $\Rev_n(\widehat{\mu}_N)-\Rev_n(\mu)$ converges in distribution to $(\delta_0+\delta_{-A_n(\mu)})/2$ and $\mathbb{E}[\Rev_n(\widehat{\mu}_N)]-\Rev_n(\mu)\to-A_n(\mu)/2$ as $N\to\infty$, where the expectation is over the sample.
\item For $j\in\{\LIN,\OPT\}$,
$\Rev_j(\widehat{\mu}_N)\xrightarrow{\mathrm{a.s.}}\Rev_j(\mu)$ as $N\to\infty$.
For $j=n$, this convergence holds if and only if
$A_n(\mu)=0$ or $\mathbb{F}_0$ has zero variance.
\end{enumerate}
\end{proposition}

If $\widehat{\mu}_N>\mu$, buyers with valuation $p_i(\mu)$ reject the higher price $p_i(\widehat{\mu}_N)$. As the error vanishes, the loss approaches $A_n(\mu)=\lim_{\eta\downarrow0}\Delta_{M_n(\mu)}(\mathbb{F}_0,\eta)$, as in Proposition~\ref{prop:revenue_transport_sensitivity} for the fixed menu. Underestimation preserves all original sales and entails only a vanishing price reduction.
For a finite menu, almost sure revenue consistency fails exactly when $\mathbb{F}_0$ has positive variance and an atom at some $p_i(\mu)$. In this case, the probability of overestimation tends to $1/2$, yielding a limiting expected loss of $A_n(\mu)/2$. Even without atoms, valuations concentrated just above a menu price can cause substantial finite-sample losses. LIN and OPT remain revenue consistent because their payments are continuous in the design mean.

This asymmetry motivates adjusting the estimated mean downward. The next proposition shows that a vanishing adjustment restores almost sure revenue consistency for fixed finite menus and provides simultaneous bounds on revenue shortfall. 
\begin{proposition}[Revenue Consistency under Downward Mean Adjustment]
\label{prop:mean_one_sided_buffer}
Fix $n\geq1$ and $\alpha\in(0,1)$. Define $b_N=\sqrt{\ln[\pi^2N^2/(3\alpha)]/(2N)}$ and $\underline{\mu}_N=(\widehat{\mu}_N-b_N)_+$. Then $\Rev_n(\underline{\mu}_N)\xrightarrow{\mathrm{a.s.}}\Rev_n(\mu)$ \mbox{as $N\to\infty$}. 
With probability at least $1-\alpha$, simultaneously for all $N\geq1$, we have $(\mu-2b_N)_+\leq\underline{\mu}_N\leq\mu$ and
\[
\begin{aligned}
[\Rev_n(\mu)-\Rev_n(\underline{\mu}_N)]_+  \leq\frac{1}{n}\sum_{i=1}^n\left[p_i(\mu)-p_i\bigl((\mu-2b_N)_+\bigr)\right].
\end{aligned}
\]
\end{proposition}

On the stated event, $p_i(\underline{\mu}_N)\leq p_i(\mu)$, so buyers accepting the original prices also accept their adjusted values. The bound limits the revenue shortfall and allows for gains from additional purchases at the lower prices. For fixed $n$, $\alpha$, and $\mu\in(0,1)$, the upper bound is $O(\sqrt{\ln N/N})$. Although $\mathbb{F}_0$ need not belong to $\mathcal{F}_{\underline{\mu}_N}$, its mean is at least $\underline{\mu}_N$ on this event. The equivalence between a specified mean and a mean lower bound in Section~\ref{sec:mean} therefore ensures $\Rev_n(\underline{\mu}_N)\geq R_n(\underline{\mu}_N)$. The adjustment can reduce revenue in finite samples, as the simulations in Section~\ref{subsec:s7_simulation} illustrate. Applying this prescription to households sampled in clusters would require a bound that accounts for dependence within clusters.

\section{Numerical Experiments}
\label{sec:numerical}
We first simulate how errors in the estimated mean affect population revenue under continuous and discrete valuations. We then use Ghana water filter bids \citep{berry2020eliciting} to compare the revenue that each fitted rule guarantees with the payments it would collect on held-out bids. We consider both mean and empirical Wasserstein ambiguity sets.

\subsection{Revenue Stability in Finite Samples}
\label{subsec:s7_simulation}

To illustrate Proposition~\ref{prop:mean_estimation_atoms} under the mean ambiguity set, we compare $\mathbb{F}_{\mathrm{cont}}=\operatorname{Beta}(17/16,17/16)$ and $\mathbb{F}_{\mathrm{disc}}=\delta_{0.1}/4+\delta_{0.5}/2+\delta_{0.9}/4$. Both distributions have mean $1/2$ and equal variance, so they induce the same mechanisms at the true mean and the same sampling variance for $\widehat{\mu}_N$. For $N\in\{25,100,400,1600,6400\}$, we optimize the five pricing formats ($M_1$, $M_2$, $M_3$, LIN, and OPT) over $\mathcal{F}_{\widehat{\mu}_N}$ using the same sample mean $\widehat{\mu}_N$. We evaluate each resulting mechanism's population revenue under the true valuation distribution, conditional on the estimation sample.
 
\begin{figure}[htbp]
  \vspace{-0.1in}
\FIGURE
{\begin{minipage}{\linewidth}
\centering
\figurepanel{~Continuous Valuations}{fig:mean_stability_continuous}
{\includegraphics[width=0.45\linewidth]{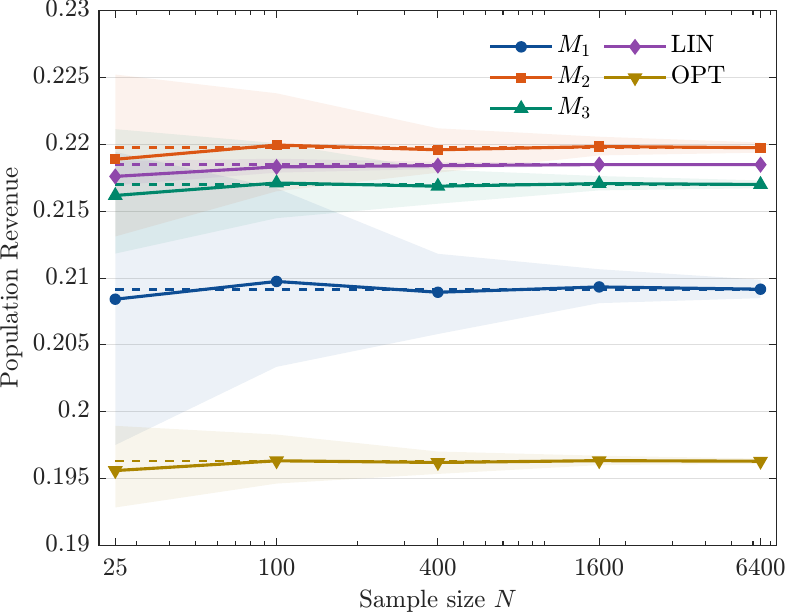}}\hfill
\figurepanel{~Discrete Valuations}{fig:mean_stability_discrete}
{\includegraphics[width=0.45\linewidth]{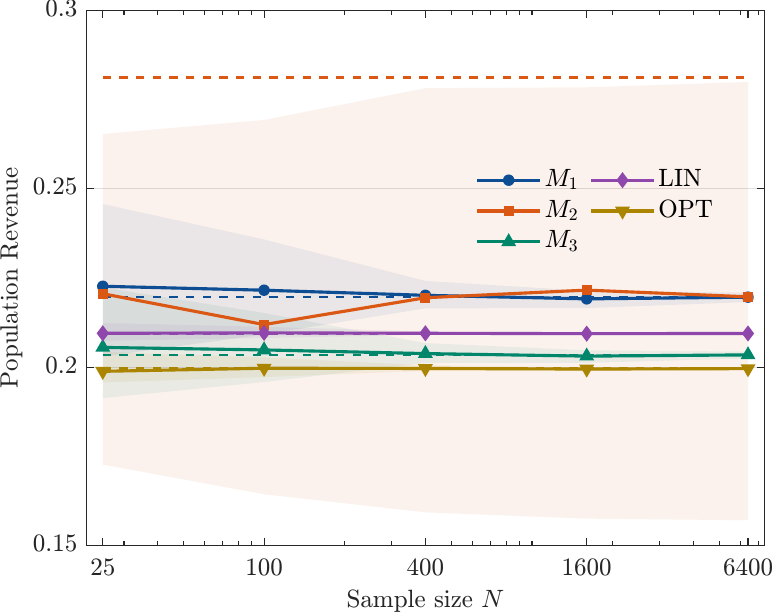}}
\end{minipage}}
{Population Revenue with an Estimated Mean\label{fig:mean_stability_comparison}}
{For each format and sample size, we compute the rule from each of 100 independent training samples and evaluate its population revenue. Solid lines show the average of these revenues, and shaded bands show their interquartile range (25th to 75th percentiles across training samples%, not confidence intervals for expected revenue
). Dashed lines show population revenue for the rules computed at the true mean.}
\vspace{-0.2in}
\end{figure}

For each of the five formats, the average population revenue of the fitted rule under $\mathbb{F}_{\mathrm{cont}}$ approaches the revenue of the rule computed at the true mean as the sample size grows (Figure~\ref{fig:mean_stability_comparison}\subref{fig:mean_stability_continuous}). Under $\mathbb{F}_{\mathrm{disc}}$ (Figure~\ref{fig:mean_stability_comparison}\subref{fig:mean_stability_discrete}), $M_2$ posts $1/4$ and $1/2$ with equal probabilities at the true mean, so its higher price coincides with the middle valuation atom. A small upward estimation error moves this price above $1/2$, eliminating sales at that price to half the buyers. Although $M_2$ has higher limiting expected revenue than LIN, the probability that it earns more than LIN in a single sample tends to $1/2$ (Section~\ref{ec:mean_estimation_experiments}).

\begin{figure}[htbp]
  \vspace{-0.1in}
\FIGURE
{\begin{minipage}{\linewidth}
\centering
\figurepanel{~Continuous Valuations}{fig:mean_buffer_continuous}
{\includegraphics[width=0.45\linewidth]{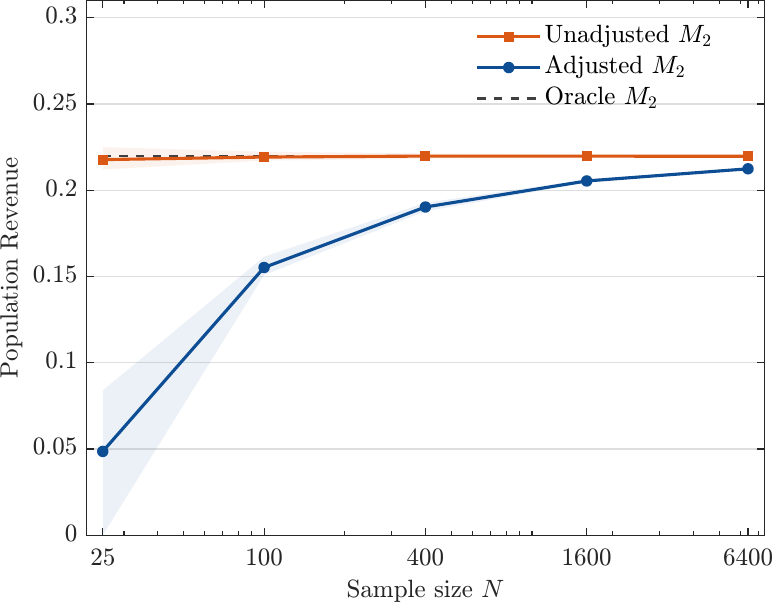}}\hfill
\figurepanel{~Discrete Valuations}{fig:mean_buffer_discrete}
{\includegraphics[width=0.45\linewidth]{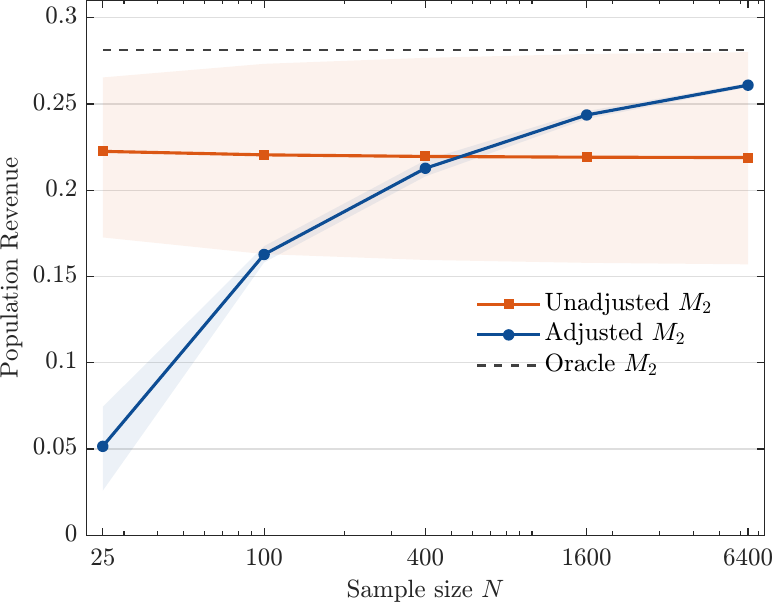}}
\end{minipage}}
{Population Revenue Effects of the Downward Mean Adjustment\label{fig:mean_buffer_comparison}}
{At each sample size, solid lines show the average population revenue across 100 independent training samples in panel~\subref{fig:mean_buffer_continuous} and the exact expected population revenue under the sampling distribution of $\widehat{\mu}_N$ in panel~\subref{fig:mean_buffer_discrete}. Shaded bands show the corresponding interquartile ranges (25th to 75th percentiles across training samples%, not confidence intervals for expected revenue
). Dashed lines show population revenue for the menu computed at the true mean.}
\vspace{-0.2in}
\end{figure}

Figure~\ref{fig:mean_buffer_comparison} applies the downward adjustment in Proposition~\ref{prop:mean_one_sided_buffer} to $M_2$ with $\alpha=0.05$. Under $\mathbb{F}_{\mathrm{cont}}$ (panel~\subref{fig:mean_buffer_continuous}), the adjusted menu earns less on average at every sample size shown. Under $\mathbb{F}_{\mathrm{disc}}$ (panel~\subref{fig:mean_buffer_discrete}), the adjustment lowers expected revenue at the three smaller sample sizes and raises it at the two larger ones, tightening dispersion across samples and eliminating the limiting expected revenue loss caused by the atom. The adjustment protects sales at the atom but also lowers the price paid by buyers who would have purchased anyway. Its consistency guarantee assumes independent, identically distributed observations and does not extend directly to the clustered bids below.

\subsection{Counterfactual Evaluation with Ghana Data}
\label{subsec:empirical_oos_data}

\citet{berry2020eliciting} measure willingness to pay for water filters in Ghana. We use their bid data to compare $M_1$, $M_2$, $M_3$, LIN, and OPT, adding $M_4$ and $M_5$ under the mean ambiguity set. Monetary amounts are in Ghanaian cedis (GHS), and revenues are per respondent. The Becker--DeGroot--Marschak sample contains $N=607$ bids from 275 compounds across three treatment variants. Pooling the variants with equal respondent weights gives 33 distinct bids ranging from 0 to 19, with a mean of $3.051$ and a sample variance of $5.145$. The reported price at the nearest town market \citep[Online Appendix~J.4]{berry2020eliciting} motivates our baseline support bound of $\bar v=20$. Table~\ref{tab:ghana_support_sensitivity} examines other support bounds. We evaluate each rule at the reported bids, counting a purchase whenever the bid equals or exceeds the price drawn. The resulting payments hold bids fixed. Predicting sales under a different pricing protocol would require evidence on how buyers respond to that protocol.

For $i\in\{1,\ldots,N\}$, let $v_i\in[0,1]$ denote respondent $i$'s reported bid divided by $\bar{v}$. For cross-fitting, we randomly partition the 275 compounds into five folds of 55 compounds each, keeping all respondents from the same compound together. We use this partition for all pricing formats, ambiguity sets, and radii. For $f\in\{1,\ldots,5\}$, let $\mathcal{I}_f$ index respondents in test fold $f$ and $\mathcal{I}_{-f}$ respondents in the remaining four training folds. Thus $\mathcal{I}_f\cap\mathcal{I}_{-f}=\varnothing$ and $\mathcal{I}_f\cup\mathcal{I}_{-f}=\{1,\ldots,N\}$. Write $\widehat{\mu}_{-f}=|\mathcal{I}_{-f}|^{-1}\sum_{i\in\mathcal{I}_{-f}}v_i$ for the normalized training mean and $\widehat{\mathbb{G}}_{-f}=|\mathcal{I}_{-f}|^{-1}\sum_{i\in\mathcal{I}_{-f}}\delta_{v_i}$ for the empirical distribution of normalized training bids. If $t_j^{(-f)}(v_i)$ is the expected payment in normalized units at bid $v_i$ under the rule computed from $\mathcal{I}_{-f}$ in format $j$, the cross-fitted out-of-sample (OOS) revenue estimate is
$
\frac{\bar{v}}{N}\sum_{f=1}^5\sum_{i\in\mathcal{I}_f}t_j^{(-f)}(v_i).$ 
We also report worst-case revenue over the training ambiguity sets, averaging the fold-specific guarantees with weights $|\mathcal{I}_f|/N$.

\subsubsection{Mean Ambiguity Set.}
\label{subsec:empirical_oos_mean}

At $\bar{v}=20$, the normalized training means range from $0.148$ to $0.156$ and the test means from $0.138$ to $0.168$ (Table~\ref{tab:ghana_fold_diagnostics}). All ten means lie strictly between $\mu_4\approx0.091$ and $\mu_5\approx\nobreak 0.205$.
At each of these means, Theorem~\ref{thm:crossing} gives $R_4(\mu)<R_{\LIN}(\mu)<R_5(\mu)$.
Five prices are thus necessary and sufficient to match LIN's guarantee at each training mean. The same minimum applies at each test mean, although only the training means enter the pricing decisions. No test mean equals its training counterpart, so each test distribution lies outside the corresponding exact-mean ambiguity set.

The single-price rule has the lowest training guarantee and the highest cross-fitted OOS revenue estimate, whereas OPT has the highest guarantee and the lowest OOS revenue estimate (Table~\ref{tab:ghana_oos_mean_revenue}). The two-price menu guarantees less than LIN in every fold, averaging $0.300$ versus $0.484$, yet earns $0.217$ more on held-out bids ($0.955$ versus $0.738$). Across 2,000 paired bootstrap replications, the $0.025$ and $0.975$ quantiles of this difference are $0.045$ and $0.241$, conditional on the fold partition. The revenue difference is sensitive to the assumed support bound. Raising $\bar{v}$ from 20 to 21.5 reduces it from $0.217$ to $0.043$ as the higher price of $M_2$ crosses 5 (Table~\ref{tab:ghana_support_sensitivity}). Bids of exactly 5 cease to qualify for that offer.

\subsubsection{Wasserstein Ambiguity Set.}
\label{subsec:empirical_oos_wass}

In fold $f$, the ball around $\widehat{\mathbb{G}}_{-f}$ has radius $\rho_{-f}(\xi)=\xi\widehat{\mu}_{-f}$ for $\xi\in\{0.1,0.2,\ldots,0.9\}$. For $\xi=0.2$, the allowed average displacement ranges from GHS~0.59 to GHS~0.62 per respondent across training folds. Only one test empirical distribution lies in its training ball at $\xi=0.1$, whereas all five do for $\xi\geq 0.2$ (Table~\ref{tab:ghana_fold_diagnostics}). These inclusion checks describe the observed split. They do not establish population coverage. 

The empirical reference $\widehat{\mathbb{G}}_{-f}$
is discrete and therefore violates the continuity
assumption in Remark~\ref{rem:wass_general_reference}. Let $M_n$ denote the corresponding $n$-price menu under the empirical Wasserstein ball. \citet[Theorem~5]{chen2026menu} gives an exact finite reduction of the menu problem for such a reference. We compute $M_1$ directly, solve OPT by bisection \citep{chen2024screening}, and approximate $M_2$, $M_3$, and LIN by branch and bound over continuous menu parameters or interval endpoints (Section~\ref{ec:continuous_price_optimization}).

\begin{figure}[htbp]
  \vspace{-0.1in}
\FIGURE
{\begin{minipage}{\linewidth}
\centering
\figurepanel{~In-Sample Worst-Case Revenue}{fig:ghana_radius_training}
{\includegraphics[width=0.45\linewidth]{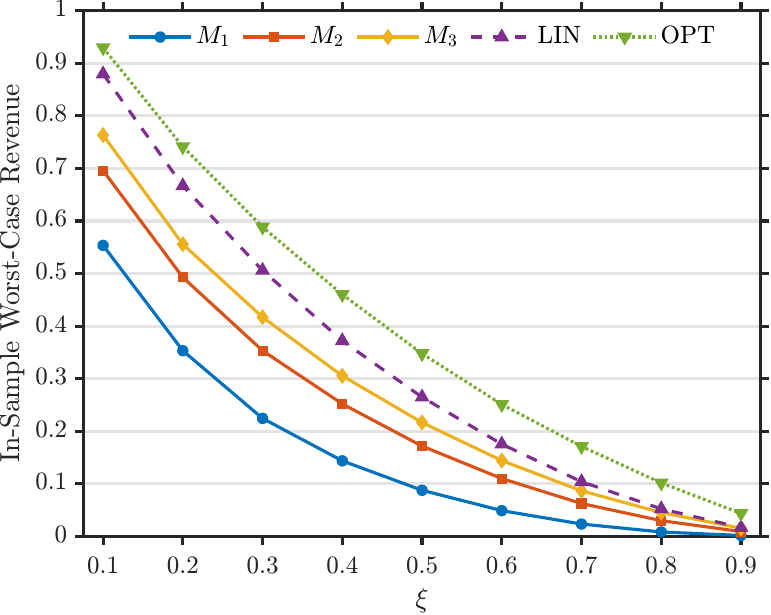}}\hfill
\figurepanel{~Cross-Fitted OOS Revenue Estimate}{fig:ghana_radius_oos}
{\includegraphics[width=0.45\linewidth]{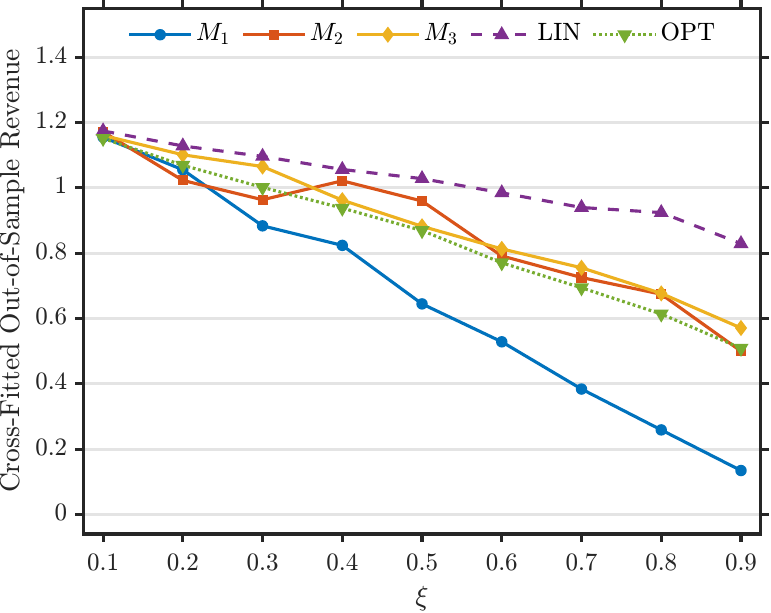}}
\end{minipage}}
{Ghana Revenues under the Relative Wasserstein Radius\label{fig:s7_ghana_relative_radius}}
{Panel~\subref{fig:ghana_radius_training} reports the training guarantees of the computed mechanisms. For $M_2$, $M_3$, and LIN, the numerical upper bound on training suboptimality is at most GHS~$0.001$ in every fold at every displayed radius (Section~\ref{ec:ghana_results}). Panel~\subref{fig:ghana_radius_oos} reports the cross-fitted OOS revenue estimates on the test bids. Revenues are in GHS per respondent.}
\vspace{-0.2in}
\end{figure}

At all nine radii, LIN achieves higher fold-averaged training guarantees than $M_1$, $M_2$, and $M_3$ (Figure~\ref{fig:s7_ghana_relative_radius}\subref{fig:ghana_radius_training}), as confirmed by the separation of their computed revenue bounds. LIN also yields higher cross-fitted OOS revenue estimates than these three computed menus at each radius (Figure~\ref{fig:s7_ghana_relative_radius}\subref{fig:ghana_radius_oos}). The second ranking applies to the selected rules. Nearly tied guarantees can yield different test payments if the fitted prices fall on opposite sides of a common bid. A program should specify how it will choose among such rules before examining the test bids. At $\xi=0.2$, OPT has a higher training guarantee than LIN ($0.741$ versus $0.667$), but LIN has a higher OOS revenue estimate ($1.129$ versus $1.069$). As $\xi$ rises from $0.3$ to $0.4$, the higher price of the computed two-price menu crosses 2 from above in every fold, so the 131 respondents bidding exactly 2 begin accepting that price. Dividing each group's change in total expected payments by 607 gives contributions of $+0.183$ from these respondents and $-0.125$ from the others, yielding a net increase of $0.058$ in the cross-fitted OOS revenue estimate.

\subsubsection{Pricing on a Common Grid with a Revenue Floor}\label{sec:ghana-grid}
Suppose the seller can quote only multiples of GHS~0.20. Section~\ref{ec:common_price_grid} gives the approximation bounds and optimization models for this grid, and Section~\ref{ec:s7_common_grid_experiments} reports the Ghana results. At $\xi=0.2$, the best uniform draw over consecutive prices guarantees 0.628 on average, compared with 0.554 for the best three-price menu (Table~\ref{tab:s7_common_grid_selection}).

Now suppose the seller sets a minimum guarantee equal to the best single-price guarantee in each fold and maximizes expected training payments subject to that floor. Both the two- and three-price menus earn more on training and test bids than the selected uniform block. For example, the three-price menu earns 1.453 on held-out bids versus 1.320 for the block. The same floor allows different achieved guarantees, averaging 0.352 and 0.377, respectively. Raising the floor by 50\% makes two prices infeasible in every fold. Three prices still suffice in each fold, and a uniform block remains feasible.

\section{Conclusion}\label{sec:conclusion}
A seller deciding how many prices to authorize should first specify the revenue that the list must protect. When the alternative is a uniform draw, the relevant target is the guarantee of the best interval the seller could use. We characterize that interval without a density assumption for continuous, full-support Wasserstein references with strictly unimodal posted-price revenue. We also solve for it in closed form with a known mean and support. In both cases, a lottery over two optimized prices falls strictly short at every interior parameter value. The shape restriction matters in the Wasserstein model. With two separated revenue peaks, a menu can place weight near both while skipping the prices between them.

For three or more prices, the direction of the comparison matters. A menu of a given size overtakes the uniform draw as the radius around a uniform forecast rises past its threshold. With only the mean and support known, it does so as the mean falls below its threshold. The number of prices needed to meet the exact guarantee can grow without bound even while the advantage of the interval over a single price vanishes. A program that can tolerate a small monetary shortfall may therefore have little reason to maintain a long list.

What the program records also matters. If pilot prices are drawn uniformly from zero to a cap and the seller retains only the population mean payment, an optimized uniform draw attains the unrestricted guarantee. Retaining the purchase rate too can give a sufficiently large menu a strict advantage. Estimated prices deserve particular scrutiny near frequently reported valuations, where a small increase can eliminate many sales. The Ghana exercise illustrates the value of reporting the required floor, the protection the selected policy actually provides, and estimated payments on separate bids. These quantities answer different questions, and their rankings can differ.

Two questions remain open. Which nonuniform reference distributions preserve a single crossing for larger menus? How should a seller choose the interval when posted-price revenue has several peaks? It would also be useful to study how the comparisons change under minimax regret or a maximin ratio objective.

\section*{Code and Data Disclosure} 
The Ghana water filter bid data are from \citet{berry2020eliciting} and are available at \url{https://doi.org/10.7910/DVN/RAOYMQ}.

%\THEEndNotes
\begingroup \parindent 0pt \parskip 0.0ex \def\enotesize{\normalsize} 
\theendnotes 
\endgroup

% Appendix here
% Options are (1) APPENDIX (with or without general title) or
%             (2) APPENDICES (if it has more than one unrelated sections)
% Outcomment the appropriate case if necessary
%
% \begin{APPENDIX}{<Title of the Appendix>}
% \end{APPENDIX}
%
%   or
%
% \begin{APPENDICES}
% \section{<Title of Section A>}
% \section{<Title of Section B>}
% etc
% \end{APPENDICES}

% Acknowledgments here
%\ACKNOWLEDGMENT{We would like to express our sincere gratitude to [acknowledge individuals, organizations, or institutions] for their invaluable contributions to this research. We are also grateful to [mention any additional acknowledgements, such as technical assistance, data providers, or colleagues] for their support and assistance throughout the course of this work.}

% References here (outcomment the appropriate case)

% CASE 1: BiBTeX used to constantly update the references
%   (while the paper is being written).
%\bibliographystyle{informs2014} % outcomment this and next line in Case 1
%\bibliography{<your bib file(s)>} % if more than one, comma separated

%\bibliographystyle{informs2014} % outcomment this and next line in Case 1
%\bibliography{sample} % if more than one, comma separated

\bibliographystyle{informs2014}
\bibliography{ref}

\clearpage

\newpage

\begin{table}[!htb]
\TABLE
{Position Relative to the Closest Antecedents\label{tab:contribution_comparison}}
{%
\begin{tabular}{@{}
  >{\centering\arraybackslash}p{7.5em}@{\qquad}
  >{\raggedright\arraybackslash}p{13.25em}@{\qquad}
  >{\raggedright\arraybackslash}p{21.125em}@{}}
\hline\up
Study & \centering\arraybackslash Established result & \centering\arraybackslash Distinctive contribution of this paper \down\\
\hline\up
\citet{li2019revenue,chen2024screening}
&
Unrestricted Wasserstein screening, duality, and potentially multiple active price intervals.
&
One monotone equation identifies the unique optimal uniform interval under continuity, full support, and strictly unimodal posted-price revenue. No density is required. \\
\up\citet{chen2026menu}
&
Optimal finite menus under Wasserstein ambiguity, geometric prices within blocks, and first-order losses relative to unrestricted screening. & Comparing both formats at a common multiplier establishes the strict gain over two prices. Under a uniform reference, each larger menu overtakes the best interval at a unique radius.
\\
\up\citet{wang2025power}
&
Optimal finite menus with a known mean and support bound. & We solve for the uniform interval in closed form. It beats all two-price menus. Each larger menu wins below a unique mean threshold.
\\
\up\citet{vaneck2026meanvariance}
&
Moment-based finite menus and leading losses as menu size increases at fixed information. & We obtain sharp growth rates for the number of prices that match a changing uniform guarantee and quantify how monetary tolerance reduces this number.
\\
\up\citet{carrasco2018optimal,chen2024screening}
&
Generalized-moment screening and unrestricted first- and second-moment solutions.
&
We characterize uniform optimality on the active price interval and identify when adding a capped mean makes every uniform interval suboptimal.
\\
\up\citet{hart2026root}
&
Revenue continuity under Wasserstein perturbations and protection by price discounts. & We separate fixed-rule sensitivity from losses caused by refitting prices at atoms and give a consistent adjustment for each fixed menu size. \down\\
\hline
\end{tabular}%
}
\noindent{\footnotesize Note. The general Wasserstein uniqueness results require a continuous, full-support reference distribution with strictly unimodal posted price revenue and an interior ambiguity radius. Strict format rankings concern interior parameter values. The mean finite-menu solution and its leading inverse-menu-size loss coefficient are established results. %All format comparisons use a common absolute maximin expected revenue criterion.
}
\vspace{-0.2in}
\end{table}

\begin{table}[!htb]
\TABLE
{Revenue Performance under the Mean Ambiguity Set\label{tab:ghana_oos_mean_revenue}}
{%
\begin{tabular}{@{}c@{\qquad}c@{\qquad}c@{\qquad}c@{\qquad}c@{}}
\hline\up
Format & \shortstack{In-Sample\up\\Worst-Case Revenue} & \shortstack{Cross-Fitted \\Out-of-Sample Revenue} & \shortstack{Bootstrap\\Standard Deviation} & \shortstack{Bootstrap\\0.025--0.975 Quantiles} \down\\
\hline\up
$M_1$ & 0.126 & 1.166 & 0.063 & $[1.069,1.313]$ \\
$M_2$ & 0.300 & 0.955 & 0.048 & $[0.786,0.977]$ \\
$M_3$ & 0.399 & 0.803 & 0.051 & $[0.712,0.897]$ \\
$M_4$ & 0.460 & 0.779 & 0.040 & $[0.728,0.891]$ \\
$M_5$ & 0.500 & 0.797 & 0.044 & $[0.707,0.868]$ \\
LIN   & 0.484 & 0.738 & 0.046 & $[0.654,0.834]$ \\
OPT   & 0.701 & 0.705 & 0.037 & $[0.637,0.778]$ \down\\
\hline
\end{tabular}%
}
\noindent{\footnotesize Note. All amounts are in GHS per respondent. Out-of-sample revenue is the average expected payment on test bids. We report the sample standard deviation and the 0.025 and 0.975 quantiles across 2,000 bootstrap replications, resampling compounds within each fixed fold and recomputing the pricing rules. See Section~\ref{ec:ghana_results} for details.}
\vspace{-0.2in}
\end{table}

% CASE 2: BiBTeX used to generate mypaper.bbl (to be further fine tuned)
%\input{mypaper.bbl} % outcomment this line in Case 2

%If you don't use BiBTex, you can manually itemize references as shown below.

%% 
\ECRUNAUTHOR{}
\ECAUpunct{}
\ECRUNTITLE{\theRUNTITLE}
\ECSwitch
\hypersetup{naturalnames=true,citecolor=black}
%\ECDisclaimer 
%\ECHead{Electronic Companion}
\begin{center}
  {\LARGE\bfseries Electronic Companion\par}
  \smallskip
  \parbox{0.75\linewidth}{\centering\Large\theTITLE\par}
\end{center}
\section{Preliminaries and General Wasserstein Results}
\label{ec:wass_general_references}

Let $r_{\mathbb{G}}(p)=p\bar{\mathbb{G}}(p)$ denote posted price revenue under $\mathbb{G}$. At $\rho=0$, posting a maximizer of $r_{\mathbb{G}}$ is optimal in all three classes. At $\rho\geq\mathbb{E}_{\mathbb{G}}[\tilde{v}]$, all guarantees vanish because $d(\mathbb{G},\delta_0)=\mathbb{E}_{\mathbb{G}}[\tilde{v}]$. We study $0<\rho<\mathbb{E}_{\mathbb{G}}[\tilde{v}]$.

\subsection{Duality and Shared Pricing Arguments}
\label{ec:fixed_mechanism_evaluation}

For $M=(q,t)$, use the envelope $h_{M,\lambda}$ from Section~\ref{sec:wasserstein}. For any $\mathbb{G}\in\mathcal{P}$ and $\rho>0$,
\begin{equation}
  \begin{aligned}
   \inf_{\mathbb{F}\in\mathcal{F} (\mathbb{G},\rho)}\Rev(M,\mathbb{F}) =\max_{\lambda\geq0}\left\{\int_{[0,1]}h_{M,\lambda}(x)\dd \mathbb{G}(x)-\lambda\rho\right\}.
  \end{aligned}
\label{eq:wass_general_fixed_dual}
\end{equation}
This representation and the formulas below allow atoms in $\mathbb{G}$.

\begin{proposition}[Evaluation of a Fixed Mechanism]
\label{prop:wass_general_uniform_s3}
Let $\mathbb{G}\in\mathcal{P}$.
\begin{enumerate}[(i)]
\item For a finite menu $M$ with distinct prices $p_1<\cdots<p_k$, probabilities $x_j$, and payment $t$, the envelope is
\begin{equation}
h_{M,\lambda}(x)=
\min\left\{
t(x), 
\min_{\substack{j\\0<p_j\leq x}}
\left[\sum_{i<j}p_ix_i+\lambda(x-p_j)\right]
\right\},
\label{eq:wass_menu_envelope_s3}
\end{equation}
where an empty inner minimum is omitted. For every $\rho>0$,
\begin{equation}
\inf_{\mathbb{F}\in\mathcal{F}(\mathbb{G},\rho)}\Rev(M,\mathbb{F})
=
\max_{0\leq\lambda\leq1/\rho}
\{-\lambda\rho+\mathbb{E}_{\mathbb{G}}[h_{M,\lambda}(\tilde{v})]\}.
\label{eq:wass_menu_dual_s3}
\end{equation}
At $\rho=0$, the worst-case revenue is the nominal revenue $\mathbb{E}_{\mathbb{G}}[t(\tilde{v})]$.

\item For $0\leq L<H\leq1$, let $z_\lambda(x)=\min\{x,\max\{L,\min\{H,\lambda(H-L)\}\}\}$.
The LIN envelope is
\begin{equation}
h_{M_{L,H},\lambda}(x)=
\begin{cases}
0,&x\leq L,\\
\min\bigl\{t_{L,H}(x),t_{L,H}(z_\lambda(x))+\lambda(x-z_\lambda(x))\bigr\},&x>L.
\end{cases}
\label{eq:wass_general_uniform_envelope_s3}
\end{equation}
For every $\rho\geq0$,
\begin{equation}
  \begin{aligned}
   \inf_{\mathbb{F}\in\mathcal{F}(\mathbb{G},\rho)}\Rev(M_{L,H},\mathbb{F})=\max_{0\leq\lambda\leq H/(H-L)}\{-\lambda\rho+\mathbb{E}_{\mathbb{G}}[h_{M_{L,H},\lambda}(\tilde{v})]\}.
  \end{aligned}
\label{eq:wass_general_uniform_value_s3}
\end{equation}
\end{enumerate}
\end{proposition}

\begin{proof}{Proof of Proposition~\ref{prop:wass_general_uniform_s3}.}
We first establish \eqref{eq:wass_general_fixed_dual}. Fix $M\in\mathcal{M}$, $\mathbb{G}\in\mathcal{P}$, and $\rho>0$. By \eqref{eq:random_price_payment}, $t$ is nondecreasing, $t(0)=0$, and $0\leq t\leq1$. Set $t_-(0)=0$ and $t_-(v)=\lim_{u\uparrow v}t(u)$ for $v>0$. Under the convention that a buyer purchases at equality,
\begin{equation}
\inf_{\mathbb{F}\in\mathcal{F}(\mathbb{G},\rho)}\mathbb{E}_{\mathbb{F}}[t(\tilde{v})]
=\min_{\mathbb{F}\in\mathcal{F}(\mathbb{G},\rho)}\mathbb{E}_{\mathbb{F}}[t_-(\tilde{v})].
\label{eq:wass_left_limit_s3}
\end{equation}
Since $t_-\leq t$, the right-hand side is a lower bound. It is attained because $t_-$ is lower semicontinuous and the ambiguity set is weakly compact. For a minimizer $\mathbb{F}^*$, let $\mathbb{F}_\varepsilon$ be the distribution of $(\tilde{v}-\varepsilon)_+$ with $\tilde{v}$ drawn from $\mathbb{F}^*$. Then $d(\mathbb{F}_\varepsilon,\mathbb{G})\leq\rho+\varepsilon$, and the mixture $(\rho \mathbb{F}_\varepsilon+\varepsilon \mathbb{G})/(\rho+\varepsilon)$ is feasible by convexity of transport cost. Its expected payment tends to $\mathbb{E}_{\mathbb{F}^*}[t_-(\tilde{v})]$ by bounded convergence, proving \eqref{eq:wass_left_limit_s3}. \citet[Section~2.2, footnote~1]{chen2026menu} uses the same argument to establish this equality for finite menus.

Apply Wasserstein duality \citep[Theorem~1]{gao2023distributionally} to $-t_-$. Destinations above $x$ cannot improve on staying at $x$, since $t_-$ is nondecreasing. For positive destinations at or below $x$, each left limit is approached from below, and the payments agree at zero. The pointwise dual envelope is therefore $h_{M,\lambda}(x)$. It is $1$-Lipschitz in $\lambda$ because distances are at most one. The dual objective equals zero at $\lambda=0$ and is bounded above by $1-\lambda\rho$, so its maximum is attained on $[0,1/\rho]$. This proves \eqref{eq:wass_general_fixed_dual}. Taking $\mathbb{G}=\mathbb{U}$ gives \eqref{eq:wass_fixed_menu_dual}.

For part (i), $t(v)+\lambda(x-v)$ is nonincreasing between prices. Its infimum occurs at $x$ or as $v\uparrow p_j$ for $0<p_j\leq x$, giving \eqref{eq:wass_menu_envelope_s3} and \eqref{eq:wass_menu_dual_s3}. At $\rho=0$, only $\mathbb{G}$ is feasible, so a bid equal to $p_j$ pays $t(p_j)$.

For part (ii), staying at $x\leq L$ costs zero. For $x>L$, the derivative $v/(H-L)-\lambda$ on $(L,\min\{x,H\})$ makes $z_\lambda(x)$ a minimizer of $t_{L,H}(v)-\lambda v$ on $[0,\min\{x,H\}]$. For $x>H$, staying at $x$ minimizes the same expression on $[H,x]$. This proves \eqref{eq:wass_general_uniform_envelope_s3}. Since $t_{L,H}$ is $H/(H-L)$-Lipschitz, the envelope equals the payment for $\lambda\geq H/(H-L)$. The endpoint multiplier thus recovers nominal revenue at $\rho=0$, and no larger multiplier improves the dual for $\rho>0$, proving \eqref{eq:wass_general_uniform_value_s3}.
\Halmos\end{proof}

\paragraph{Attainment of LIN revenue.}
For every nonempty ambiguity set $\mathcal{F}$, some LIN mechanism attains $R_{\LIN}(\mathcal{F})$. The distribution $\operatorname{Unif}[L,H]$, interpreted as $\delta_L$ when $L=H$, varies weakly continuously on the compact triangle $0\leq L\leq H\leq1$. For each $\mathbb{F}$, posted price revenue $p\bar{\mathbb{F}}(p)$ is bounded and upper semicontinuous under the convention $\tilde{v}\geq p$. By the Portmanteau theorem, expected revenue is upper semicontinuous in $(L, H)$. Its infimum over $\mathbb{F}\in\mathcal{F}$ retains this property and attains a maximum on the triangle.

\paragraph{Downward price rounding.}
For any coupled prices $0\leq\widehat{p}\leq \tilde{p}$ and every valuation $v$,
\begin{equation}
\widehat{p}\mathbf{1}_{\{v\geq\widehat{p}\}}
\geq \tilde{p}\mathbf{1}_{\{v\geq \tilde{p}\}}-(\tilde{p}-\widehat{p}).
\label{eq:price_rounding_s3}
\end{equation}
Both sides equal $\widehat{p}$ if $v\geq\tilde{p}$, and the right side is nonpositive otherwise. The expected loss is thus at most $\mathbb{E}[\tilde{p}-\widehat{p}]$ under every valuation distribution and after taking the infimum over $\mathcal{F}$.

\paragraph{Finite-menu envelopes.}
Fix $\lambda>0$. For distinct positive prices $p_1<\cdots<p_k$ with probabilities $x_i>0$, put $T_0=0$ and $T_i=\sum_{j\leq i}p_jx_j$. By \eqref{eq:wass_menu_envelope_s3}, the envelope $h$ has slopes zero and $\lambda$ and is flat only at payment levels $T_i$. For each $T_{i-1}<h(1)$, the rise from $T_{i-1}$ to $\min\{T_i,h(1)\}$ occupies one segment $[s_i,s_i+d_i]$. Since $h(x)\leq T_{i-1}$ for $x\leq p_i$, we have $s_i\geq p_i$ and $\lambda d_i\leq p_ix_i$. The segments have disjoint interiors, and integrating $h(x)=\lambda\sum_i\min\{(x-s_i)_+,d_i\}$ gives
\begin{equation}
    \lambda\sum_i\frac{d_i}{s_i}\leq\lambda\sum_i\frac{d_i}{p_i}\leq\sum_{i=1}^k x_i\leq1,\qquad
    \mathbb{E}_{\mathbb{G}}[h(\tilde{v})]=\lambda\sum_i\int_{s_i}^{s_i+d_i}\bar{\mathbb{G}}(p)\dd p.
\label{eq:wass_menu_segments_s3}
\end{equation}

Any finite family of segments $[s_i,s_i+d_i]\subset(0,1]$ with disjoint interiors and $\lambda\sum_i d_i/s_i=1$ is implemented by posting $s_i$ with probability $\lambda d_i/s_i$. Its sum of ramps is $\lambda$-Lipschitz and lies below the step payment, hence below its envelope. Staying at $x$ on a flat part or taking $v\uparrow s_i$ on a rising segment gives equality, with endpoints covered by continuity. Conversely, whenever the budget binds for the segments of an original menu, equality throughout the inequalities in \eqref{eq:wass_menu_segments_s3} forces $s_i=p_i$ and $x_i=\lambda d_i/s_i$ at every jump, with no probability left at zero.

\subsection{Active Blocks at a Fixed Multiplier}
\label{ec:wass_active_blocks}

An active block is a maximal interval on which the transport envelope has slope $\lambda$. Distinct blocks are separated by flat intervals of positive length.

\begin{proposition}[Block Structure at a Fixed Multiplier]
\label{prop:wass_active_blocks}
Let $\mathbb{G}$ have full support on $[0,1]$ and a continuous cumulative distribution function (CDF). For every integer $n\geq1$ and every $\lambda>0$, the maximum of $\int h_{M,\lambda}\dd \mathbb{G}$ over $M\in\mathcal{M}_n$ is attained. Every maximizing price distribution has exactly $n$ positive prices, grouped into disjoint active blocks $[a_j,b_j]\subset(0,1)$, $j=1,\ldots,J$, with $r_{\mathbb{G}}(a_j)=r_{\mathbb{G}}(b_j)$. Block $j$ contains $n_j\geq1$ prices $a_jr_j^{i-1}$, $i=1,\ldots,n_j$, where $r_j=(b_j/a_j)^{1/n_j}$. Each receives probability $\lambda(r_j-1)$.
\end{proposition}

Thus $\sum_j n_j=n$ and $\lambda\sum_j n_j(r_j-1)=1$. Probabilities can differ across blocks.

\begin{proof}{Proof.}
For an upper bound, maximize the last expression in \eqref{eq:wass_menu_segments_s3} over $n$ ordered segments, allowing zero lengths. With $d_i=s_i(\eta_i-1)$ and $s_{n+1}=1$, the constraints $0\leq s_i\leq1$, $\eta_i\geq1$, $s_i\eta_i\leq s_{i+1}$, and $\lambda\sum_i(\eta_i-1)\leq1$ define a compact set. The continuous objective has a positive maximum by full support. In any maximizer, discard zero-length segments and group touching segments into maximal blocks.

Scaling a block $[a,b]$ by $t$ preserves its budget. Its contribution $\lambda\int_{ta}^{tb}\bar{\mathbb{G}}(p)\dd p$ has derivative $\lambda[r_{\mathbb{G}}(b)-r_{\mathbb{G}}(a)]$ at $t=1$. A block ending at one would gain from a small downward scaling since $r_{\mathbb{G}}(1)=0<r_{\mathbb{G}}(a)$. The gaps thus permit scaling in either direction, so each block's endpoints earn equal revenue. The budget binds since extending the last segment would otherwise raise the integral. Splitting a segment of ratio $\eta>1$ into two of ratio $\sqrt{\eta}$ preserves the integral and frees $\lambda(\sqrt{\eta}-1)^2$ of budget, so all $n$ segments are used. Within a block $[a,b]$, the ratios have product $b/a$. By the arithmetic--geometric mean inequality, replacing unequal ratios by their geometric mean would likewise free budget.

The construction following \eqref{eq:wass_menu_segments_s3} attains the bound. Every optimal menu thus induces a maximizing configuration, and equality throughout \eqref{eq:wass_menu_segments_s3} gives the stated prices and probabilities.
\Halmos\end{proof}

\subsection{A Single Active Block}
\label{subsec:wass_finite_proof_s3}

\begin{assumption}[Strictly Unimodal Revenue]
\label{ass:wass_reference}
The reference distribution $\mathbb{G}$ has a continuous CDF and full support on $[0,1]$. There exists $p^\circ\in(0,1)$ such that $r_{\mathbb{G}}$ is strictly increasing on $[0,p^\circ]$ and strictly decreasing on $[p^\circ,1]$.
\end{assumption}

\begin{lemma}[Scalar Reduction at a Fixed Multiplier]
\label{cor:wass_finite_envelope}
Fix an integer $n\geq1$ and $\lambda>0$, and set $r=1+1/(n\lambda)$. Under Assumption~\ref{ass:wass_reference}, the maximum of $\int h_{M,\lambda}\dd \mathbb{G}$ over $M\in\mathcal{M}_n$ equals $\lambda\max_{0\leq a\leq r^{-n}}\int_a^{ar^n}\bar{\mathbb{G}}(p)\dd p$. The unique maximizing $a$ belongs to $(0,r^{-n})$ and satisfies $r_{\mathbb{G}}(a)=r_{\mathbb{G}}(ar^n)$. The unique maximizing price distribution assigns probability $1/n$ to each price $ar^{i-1}$, $i=1,\ldots,n$.
\end{lemma}

\begin{proof}{Proof.}
By Proposition~\ref{prop:wass_active_blocks}, equal endpoint revenues force every block to contain $p^\circ$ in its interior. Hence there is one block, with ratio $r$ and equal probabilities by the binding budget. Conversely, these prices implement $[a,ar^n]$ for every $0<a\leq r^{-n}$ by \eqref{eq:wass_menu_segments_s3}. On $a<p^\circ<ar^n$, the two endpoint revenues vary strictly in opposite directions with $a$, so equality determines $a$ uniquely.
\Halmos\end{proof}

\subsection{Optimal Finite Menus}
\label{ec:wass_general_finite_proof}

\begin{theorem}[Optimal Finite Menus]
\label{thm:wass_finite_menu}
Under Assumption~\ref{ass:wass_reference}, for every integer $n\geq1$ and $0<\rho<\mathbb{E}_{\mathbb{G}}[\tilde{v}]$, there is a unique $r_n>1$ satisfying
\begin{equation}
\rho=\int_{a_n}^{a_n r_n^n}\bar{\mathbb{G}}(p)\dd p-n(1-1/r_n)r_{\mathbb{G}}(a_n),
\label{eq:wass_general_finite_root}
\end{equation}
where $a_n$ is the maximizing endpoint in Lemma~\ref{cor:wass_finite_envelope} at $r=r_n$. The unique optimal price distribution assigns probability $1/n$ to each price $a_n r_n^{i-1}$, $i=1,\ldots,n$, and earns $R_n(\mathbb{G},\rho)=r_{\mathbb{G}}(a_n)/r_n$. This revenue is continuous and strictly decreasing in $\rho$ for fixed $n$, and strictly increasing in $n$ for fixed $\rho$.
\end{theorem}

\begin{proof}{Proof.}
For $0<z<r_{\mathbb{G}}(p^\circ)$, let $a(z)<b(z)$ be the two prices earning $z$. Their ratio $b(z)/a(z)$ decreases continuously and strictly from infinity to one. The common endpoint revenue $z=z(r)$ solves $b(z)/a(z)=r^n$ and decreases continuously and strictly to zero as $r\to\infty$. Put $I_n(r)=\max_{0\leq b\leq1}\int_{b/r^n}^b\bar{\mathbb{G}}(p)\dd p$. For $\lambda>0$, Lemma~\ref{cor:wass_finite_envelope} and \eqref{eq:wass_general_fixed_dual} give the objective $(I_n(r)-\rho)/[n(r-1)]$. The unique maximizing endpoint and continuity of $\bar{\mathbb{G}}$ give $I_n'(r)=nz(r)/r$ by the envelope theorem. This derivative decreases strictly. The endpoints coalesce as $r\downarrow1$ and tend to zero and one as $r\to\infty$, so $I_n(1^+)=0$ and $I_n(\infty)=\mathbb{E}_{\mathbb{G}}[\tilde{v}]$. Also $(r-1)I_n'(r)\to0$ as $r\to\infty$.

The derivative of the objective has the sign of $\rho-[I_n(r)-(r-1)I_n'(r)]$. The bracket equals $\int_1^r[I_n'(s)-I_n'(r)]\dd s$, so it increases continuously and strictly from zero to $\mathbb{E}_{\mathbb{G}}[\tilde{v}]$. Its unique crossing of $\rho$ gives \eqref{eq:wass_general_finite_root} and the maximum $I_n'(r_n)/n=z(r_n)/r_n>0$. Since the dual value at $\lambda=0$ is zero, every optimal menu attains the unique positive maximizing multiplier and is identified by the lemma. As $\rho$ increases, $r_n$ increases continuously and strictly, so $z(r_n)/r_n$ decreases continuously and strictly. At fixed $\lambda>0$, the endpoint ratio $(1+1/(n\lambda))^n$ increases strictly with $n$. Holding the old upper endpoint fixed therefore extends the integral strictly to the left under full support. Evaluation at the optimal multiplier for $n$ gives $R_{n+1}>R_n$.
\Halmos\end{proof}

\subsection{Optimal Uniform Random Pricing}
\label{ec:wass_general_lin}

\begin{theorem}[The Optimal LIN Interval]
\label{thm:wass_general_lin}
Under Assumption~\ref{ass:wass_reference}, fix $0<\rho<\mathbb{E}_{\mathbb{G}}[\tilde{v}]$. The unique optimal mechanism in $\mathcal{M}_{\LIN}$ draws the price uniformly on $[L^*,H^*]$. The endpoints and transport thresholds are the unique solution with $0<L^*<a<H^*<b<1$ of the simultaneous system
\[
\left\{
\begin{aligned}
&\int_{(a,b]}(v-a)\dd \mathbb{G}(v)=\rho,\\
&(H^*)^2=a(2b-a),\\
&r_{\mathbb{G}}(L^*)=H^*\bar{\mathbb{G}}(b),\\
&\int_{L^*}^{a}r_{\mathbb{G}}(p)\dd p=(ab-L^*H^*)\bar{\mathbb{G}}(b).
\end{aligned}
\right.
\]
The solution can be computed by bisection in $b$, and the optimal guarantee is $R_{\LIN}(\mathbb{G},\rho)=r_{\mathbb{G}}(L^*)$. The unique worst-case distribution is obtained by moving all valuations in $(a,b]$ to $a$ and leaving the others unchanged. The optimal deterministic price lies strictly between $L^*$ and $a$. Both $L^*$ and $R_{\LIN}(\mathbb{G},\rho)$ are strictly decreasing in $\rho$.
\end{theorem}

\begin{proof}{Proof.}
\emph{Worst-case revenue on a fixed interval.} Write $J(L,H)$ for the guarantee. Moving $(a,b]$ to $a$ costs $C(a,b)=\int_a^b[\bar{\mathbb{G}}(p)-\bar{\mathbb{G}}(b)]\dd p$. Full support gives $C_a=\bar{\mathbb{G}}(b)-\bar{\mathbb{G}}(a)<0$ for $a<b$ and strict increase in $b$. Since $C(a, a)=0$ and $C(0,1)>\rho$, the curve $C(a,b)=\rho$ runs from $a=0$ to $b=1$, with each coordinate continuous and strictly increasing in the other. Along it, $a(2b-a)$ increases strictly.

Fix $L<H$. If $C(L,1)\leq\rho$, moving all valuations above $L$ to $L$ gives $J(L,H)=0$. Otherwise follow $C(a,b)=\rho$ from $a=L$ to $b=1$. Select the point with $a(2b-a)=H^2$ if it exists. Select the initial point $a=L$ if $H^2$ is below this range and the terminal point $b=1$ if it is above. In each case, moving $(a,b]$ to $a$ and leaving the other valuations unchanged attains the transport envelope in \eqref{eq:wass_general_uniform_envelope_s3}. Indeed, on the middle branch $\lambda=a/(H-L)$ makes $a$ the tangency point and gives $t_{L,H}(a)+\lambda(b-a)=t_{L,H}(H)$. On the lower branch $\lambda=(L+H)/[2(b-L)]\leq L/(H-L)$ gives the same equality at $a=L$. On the upper branch $\lambda=a/(H-L)$ gives $t_{L,H}(a)+\lambda(1-a)\leq t_{L,H}(H)$. The map uses exactly $\rho$, so its expected payment equals the dual objective in \eqref{eq:wass_general_fixed_dual}. Prices in $[L, a]$ retain their reference sale probabilities, and prices in $(a,H]$ sell with probability $\bar{\mathbb{G}}(b)$. Putting $N(L,H)=(H-L)J(L,H)$, all three branches satisfy
\begin{equation}
N(L,H)=\int_L^a r_{\mathbb{G}}(p)\dd p+\frac{H^2-a^2}{2}\bar{\mathbb{G}}(b).
\label{eq:wass_fixed_lin_numerator}
\end{equation}

Suppose $C(L,1)>\rho$ and take a minimum-cost coupling from $\mathbb{G}$ to any worst-case distribution. Equality in \eqref{eq:wass_general_fixed_dual} forces its destination to minimize $t_{L,H}(v)+\lambda|x-v|$ over $v$ almost surely. Since $\lambda>0$ and $t_{L,H}$ is nondecreasing, every $v>x$ costs strictly more than staying at $x$. The function $t_{L,H}(v)-\lambda v$ decreases strictly on $[0,a]$ and increases strictly on $[a,H]$. Together with the constant payment on $[H,1]$ and the comparison at $b$, this gives the unique destination $a$ for $a<x<b$ and $x$ for $x\leq a$ or $x>b$. Only $x=b$ can admit two destinations, and $\mathbb{G}(\{b\})=0$, so the worst-case distribution is unique.

\emph{Derivatives and interiority.} On the middle branch $a,b$ depend only on $H$ and $\rho$, so $N_L=-r_{\mathbb{G}}(L)$. For fixed $L$ and sufficiently close $H<H'$, $a(H')<H<H'<b(H)$. Since $N(L,H)=\min_{\mathbb{F}\in\mathcal{F}(\mathbb{G},\rho)}\int_L^H p\bar{\mathbb{F}}(p)\dd p$, evaluating each objective at the other's minimizer bounds $[N(L,H')-N(L,H)]/\int_H^{H'}p\dd p$ between $\bar{\mathbb{G}}(b(H'))$ and $\bar{\mathbb{G}}(b(H))$. Hence $N_H=H\bar{\mathbb{G}}(b)$ by continuity, with one-sided derivatives at the junctions.

Let $a_1$ and $b_1=a_1r_1$ be the deterministic block endpoints from Theorem~\ref{thm:wass_finite_menu}. Equation~\eqref{eq:wass_general_finite_root} and $r_{\mathbb{G}}(a_1)=r_{\mathbb{G}}(b_1)$ give $C(a_1,b_1)=\rho$ and $R_1=a_1\bar{\mathbb{G}}(b_1)>0$. At $L=a_1$ and $H>L$ sufficiently close to $L$, the lower branch gives $J=(L+H)\bar{\mathbb{G}}(b_1)/2>R_1$. An optimum exists by Section~\ref{ec:fixed_mechanism_evaluation} and is therefore positive and nondegenerate. On the positive lower branch $J_H=\bar{\mathbb{G}}(b)/2>0$, and on the upper branch $J_H=-J/(H-L)<0$. The middle derivative $J_H=(H\bar{\mathbb{G}}(b)-J)/(H-L)$ agrees at both junctions. At $L=0$ on the middle branch, $J_L=J/H>0$. Every optimum thus has $0<L<a<H<b<1$. Stationarity gives $J=r_{\mathbb{G}}(L)=H\bar{\mathbb{G}}(b)$. Substitution in \eqref{eq:wass_fixed_lin_numerator} using $H^2=a(2b-a)$ gives the fourth equation of the theorem.

\emph{Uniqueness and bisection.} At any solution the fourth equation implies $\int_L^a[r_{\mathbb{G}}(p)-r_{\mathbb{G}}(b)]\dd p=L(b-H)\bar{\mathbb{G}}(b)>0$. If $a\leq p^\circ$, this forces $r_{\mathbb{G}}(a)>r_{\mathbb{G}}(b)$ by monotonicity on $[L,a]$. If $a>p^\circ$, strict decrease beyond $p^\circ$ gives the same inequality. Along $C(a,b)=\rho$, the difference $r_{\mathbb{G}}(a)-r_{\mathbb{G}}(b)$ is negative for $b\leq p^\circ$, positive for $a\geq p^\circ$, and strictly increasing while $a<p^\circ<b$. Its unique zero is $(a_1,b_1)$, so every solution has $a>a_1$ and $b>b_1$.

For $b_1<b<1$, solve $C(a,b)=\rho$ and put $H=\sqrt{a(2b-a)}$. For a second point $(a',b')$ on this curve with $a'>a$, $\int_{(b,b']}(v-a)\dd\mathbb{G}(v)=C(a,b')-C(a',b')$. Since $b-a<v-a\leq b'-a$ on $(b,b']$, dividing by $a'-a$ and letting the points coalesce gives $\diff\mathbb{G}(b)/\diff a=-C_a/(b-a)$ by continuity of $C_a$. Thus $a\bar{\mathbb{G}}(b)$ decreases strictly, with derivative $[r_{\mathbb{G}}(b)-r_{\mathbb{G}}(a)]/(b-a)<0$. So does $r_{\mathbb{G}}(b)$ since $b>b_1>p^\circ$. For $a<b$, the square $(H\bar{\mathbb{G}}(b))^2=a\bar{\mathbb{G}}(b)[2r_{\mathbb{G}}(b)-a\bar{\mathbb{G}}(b)]$ is strictly increasing in each of these two quantities. Thus $H\bar{\mathbb{G}}(b)$ decreases strictly. Since $0<H\bar{\mathbb{G}}(b)<r_{\mathbb{G}}(b)<r_{\mathbb{G}}(a)$, the equation $r_{\mathbb{G}}(L)=H\bar{\mathbb{G}}(b)$ has a unique root below $a$, on the increasing branch of $r_{\mathbb{G}}$. Its other root exceeds $b$. As $b$ increases, $L$ decreases and $H$ increases.

By \eqref{eq:wass_fixed_lin_numerator}, the fourth equation is equivalent to $N-(H-L)H\bar{\mathbb{G}}(b)=0$. For $b_1<b<b'<1$, use primes for the endpoints at $b'$. Since $L'<L<a$ and $a$ increases with $H$, $[L',L]\times[H,H']$ lies on the middle branch. There $\min\{N_H,-N_L\}\geq H'\bar{\mathbb{G}}(b')=r_{\mathbb{G}}(L')$ by monotonicity and $L<p^\circ$. Integrating along two sides shows that $N-(H-L)H\bar{\mathbb{G}}(b)$ increases by at least $(H-L)[H\bar{\mathbb{G}}(b)-H'\bar{\mathbb{G}}(b')]>0$. The interior optimum supplies a zero, so the limits at $b_1$ and $1$ bracket it strictly. Bisection gives the unique root and thus the unique optimal interval.

\emph{Price ordering and comparative statics.} At the solution $r_{\mathbb{G}}(L^*)<r_{\mathbb{G}}(b)<r_{\mathbb{G}}(b_1)=r_{\mathbb{G}}(a_1)$. Since $L^*,a_1<p^\circ$ and $a>a_1$, we have $L^*<a_1<a$. For $0<\rho'<\rho$, evaluating the same interval and its optimal multiplier $\lambda=a/(H^*-L^*)>0$ at $\rho'$ gives $R_{\LIN}(\mathbb{G},\rho')\geq R_{\LIN}(\mathbb{G},\rho)+\lambda(\rho-\rho')$. Thus the guarantee decreases strictly with $\rho$, as does $L^*$ because $R_{\LIN}(\mathbb{G},\rho)=r_{\mathbb{G}}(L^*)$ on the increasing branch.
\Halmos\end{proof}

\subsection{Revenue Ranking with Two Prices}
\label{ec:wass_general_comparison_proof}

\begin{proposition}[Revenue Ranking under a General Reference]
\label{prop:wass_general_ranking}
Let $\mathbb{G}$ satisfy Assumption~\ref{ass:wass_reference}. For every $0<\rho<\mathbb{E}_{\mathbb{G}}[\tilde{v}]$, $R_2(\mathbb{G},\rho)<R_{\LIN}(\mathbb{G},\rho)<R_{\OPT}(\mathbb{G},\rho)$.
\end{proposition}

\begin{proof}{Proof.}
By Theorem~\ref{thm:wass_finite_menu}, the optimal two prices $u$ and $v=ur$ have equal probabilities and multiplier $\lambda=1/[2(r-1)]$. Their single active block gives the envelope $\min\{\lambda(x-u)_+,(u+v)/2\}$. Since $u/(v-u)=2\lambda$, choose $d>0$ small enough that $[u-d,v+d]\subset(0,1)$ and $(u-d)/(v-u+2d)>\lambda$. By \eqref{eq:wass_general_uniform_envelope_s3}, the LIN envelope for this interval is $\min\{\lambda(x-u+d)_+,(u+v)/2\}$, nowhere lower than the two-price envelope and strictly higher on $(u-d,u)$. By full support, evaluating the dual at the same $\lambda$ gives $R_{\LIN}>R_2$.

Let $\pi^*=R_{\OPT}(\mathbb{G},\rho)$. By \citet[Lemma~1 and Theorem~4]{chen2024screening}, the distribution with tail $\bar{\mathbb{F}}^*(p)=\min\{\bar{\mathbb{G}}(p),\pi^*/p\}$ for $p>0$ belongs to $\mathcal{F}(\mathbb{G},\rho)$. Each posted price earns at most $\pi^*$ under $\mathbb{F}^*$, so the same bound holds for the optimal LIN mechanism. If $R_{\LIN}=\pi^*$, feasibility gives the reverse bound and $\mathbb{F}^*$ is a worst-case distribution for this mechanism. Its tail is continuous on $(0,1)$ since $\mathbb{G}$ has a continuous CDF. This contradicts Theorem~\ref{thm:wass_general_lin}, which gives a unique worst-case distribution with mass $\mathbb{G}(b)-\mathbb{G}(a)>0$ at $a$. Hence $R_{\LIN}<R_{\OPT}$.
\Halmos\end{proof}

\begin{proof}{Proof of Remark~\ref{rem:wass_two_peaks}.}
At $\lambda=4.5$, the transport envelope takes values $0.225$ and $0.675$ at the two atoms. Equation~\eqref{eq:wass_menu_dual_s3} gives a revenue guarantee of at least $(0.225+0.675)/2-4.5\rho=0.405$.

Set $c=0.404$. Consider two adverse distributions with weak survival functions, for $0<p\leq1$,
\[
\bar{\mathbb{F}}_A(p)=
\begin{cases}
\min\{1,c/p\}, & p\leq1/2,\\
1/2, & p>1/2,
\end{cases}
\qquad
\bar{\mathbb{F}}_B(p)=
\begin{cases}
1, & p\leq1/2,\\
\min\{1/2,c/p\}, & p>1/2.
\end{cases}
\]
Integrating the reduction in survival gives $d(\mathbb{G},\mathbb{F}_A)=d(\mathbb{G},\mathbb{F}_B)=1/2-c+c\ln(2c)<0.0099$. For $L\leq1/2$, choose $\mathbb{F}_A$. Every price up to $1/2$ earns at most $c$, and if $H>1/2$, the average revenue over $(1/2,H]$ is $(1/2+H)/4\leq0.375<c$. For $L>1/2$, choose $\mathbb{F}_B$, under which every price in $[L,H]$ earns at most $c$. Thus $R_{\LIN}(\mathbb{G},\rho)\leq c$. 
Both distributions remain feasible whenever $d(\mathbb{G},\mathbb{G}')\leq10^{-4}$. The $4.5$-Lipschitz envelope then gives a menu guarantee of at least $0.405-4.5\times10^{-4}>c$. Spreading each atom uniformly over an interval of length $\varepsilon$ immediately to its left and mixing in weight $\varepsilon$ of $\mathbb{U}$ yields a continuous full-support reference within distance $2\varepsilon$ of $\mathbb{G}$, with two revenue peaks for sufficiently small $\varepsilon>0$.
\Halmos\end{proof}

\subsection{Revenue Loss from Finite Menus}
\label{ec:wass_menu_asymptotic_proof}

\begin{proposition}[Revenue Loss from Finite Menus]
\label{prop:wass_general_loss}
Fix $\mathbb{G}$ satisfying Assumption~\ref{ass:wass_reference} and $0<\rho<\mathbb{E}_{\mathbb{G}}[\tilde{v}]$. Let $\pi^*=R_{\OPT}(\mathbb{G},\rho)$ and let $u^*<w^*$ be the two prices earning $\pi^*$ under $\mathbb{G}$. For each integer $n\geq1$, $0<\pi^*-R_n(\mathbb{G},\rho)\leq1/n$. As $n\to\infty$, $n[\pi^*-R_n(\mathbb{G},\rho)]\to(\pi^*/2)\ln(w^*/u^*)$.
\end{proposition}

For fixed $\mathbb{G}$ and $\rho$, the lowest and highest optimal menu prices converge to $u^*$ and $w^*$ as $n\to\infty$. The price distribution converges weakly to the optimal price distribution in \citet[Proposition~6]{chen2024screening}, with density $1/[p\ln(w^*/u^*)]$ on $[u^*,w^*]$.

\begin{proof}{Proof.}
Rounding each price drawn by OPT down to the grid $\{0,1/n,\ldots,(n-1)/n\}$ loses at most $1/n$ by \eqref{eq:price_rounding_s3}. Theorem~\ref{thm:wass_finite_menu} gives $R_n<R_{n+1}\leq\pi^*$. For the two prices $a(z)<b(z)$ earning $z\in(0,r_{\mathbb{G}}(p^\circ))$, write $C(z)=\ln[b(z)/a(z)]$ and $\Phi(z)=\int_0^1(\bar{\mathbb{G}}(p)-z/p)_+\dd p$. The integrand is positive on $(a(z),b(z))$. These intervals locally stay away from zero, so differentiation under the integral gives $\Phi'(z)=-C(z)$. By \citet[Theorem~4]{chen2024screening}, $\Phi(\pi^*)=\rho$.

At $z_n=r_{\mathbb{G}}(a_n)=r_n R_n$, the block endpoints satisfy $C(z_n)=n\ln r_n$, so $R_n=z_n e^{-C(z_n)/n}$. The integral in \eqref{eq:wass_general_finite_root} equals $\Phi(z_n)+z_nC(z_n)$, hence
\begin{equation}
\Phi(\pi^*)-\Phi(z_n)=z_n\{C(z_n)-n[1-e^{-C(z_n)/n}]\}.
\label{eq:wass_menu_gap_identity}
\end{equation}
Since $C$ decreases and $z_n\geq R_1>0$, $C(z_n)\leq C(R_1)$, so $r_n\to1$. The rounding bound gives $R_n\to\pi^*$ and hence $z_n\to\pi^*$. The right side of \eqref{eq:wass_menu_gap_identity} is $z_nC(z_n)^2/(2n)+O(n^{-2})$. The mean value theorem and $\Phi'(\pi^*)=-C(\pi^*)<0$ give $n(z_n-\pi^*)\to\pi^*C(\pi^*)/2$. Using $R_n=z_n e^{-C(z_n)/n}$, $n(z_n-R_n)\to\pi^*C(\pi^*)$. Subtraction yields the stated loss.

The extreme prices $a(z_n)$ and $b(z_n)/r_n$ converge to $u^*$ and $w^*$ by continuity. If $\tilde{u}$ is uniform on $[0,1]$, the draw $a(z_n)\exp\{C(z_n)\lfloor n\tilde{u}\rfloor/n\}$ has the optimal menu distribution and converges almost surely to $u^*\exp\{C(\pi^*)\tilde{u}\}$, which has the stated density.
\Halmos\end{proof}

\section{Proofs and Supporting Derivations}
\label{ec:proof}

\subsection{Proofs for Section~\ref{sec:wasserstein}}
\label{ec:proofs_section3}

\begin{proof}{Proof of Lemma~\ref{lem:wass_uniform_finite_envelope} and Theorem~\ref{thm:wass_uniform_finite}.}
Since $r_{\mathbb{U}}(p)=p(1-p)$ is strictly unimodal, Lemma~\ref{cor:wass_finite_envelope} gives $b=ar^n>a$ and $a+b=1$. Hence $a=1/(1+r^n)$ and $\lambda\int_a^b(1-p)\dd p=\lambda(1/2-a)$. Substitution in Theorem~\ref{thm:wass_finite_menu} yields \eqref{eq:wass_finite_root} and the formula for $R_n(\rho)$, with the stated uniqueness, continuity, and monotonicity.
\Halmos\end{proof}

\begin{proof}{Proof of Lemma~\ref{lem:wass_fixed_interval_s3}.}
Under $\mathbb{U}$, the transport cost in the proof of Theorem~\ref{thm:wass_general_lin} is $C(a,b)=(b-a)^2/2$. Let $s=\sqrt{2\rho}$. For $0<s<1-L$, $b=a+s$ and $a$ equals $L$, $\sqrt{H^2+s^2}-s$, or $1-s$ as $H^2$ falls below, within, or above $[L^2+2Ls,1-s^2]$. Substitution in \eqref{eq:wass_fixed_lin_numerator} gives $J_1,J_2,J_3$, which agree at the junctions. At $s=0$, $J_2$ gives nominal revenue. For $s\geq1-L$, $C(L,1)\leq\rho$ gives zero revenue.
\Halmos\end{proof}

\begin{proof}{Proof of Theorem~\ref{thm:wass_uniform_optimal}.}
With $s=\sqrt{2\rho}$, Theorem~\ref{thm:wass_general_lin} gives a unique optimum with $0<L<a<H<b<1$, $b-a=s$, and $H^2=a(2b-a)$. Thus $0<L<1-s$ and $L^2+2Ls<H^2<1-s^2$, placing the optimum inside the $J_2$ region of Lemma~\ref{lem:wass_fixed_interval_s3}. Nature moves $(b-s,b]$ to $b-s$, where $b=\sqrt{H^2+s^2}$.

Differentiation gives $(H-L)\partial_L J_2=J_2-L(1-L)$ and $(H-L)\partial_H J_2=H(1-b)-J_2$, which yield \eqref{eq:wass_uniform_foc} at stationarity. There the Hessian is diagonal with entries $(2L-1)/(H-L)$ and $(1-2b+s^2/b)/(H-L)$. By Theorem~\ref{thm:wass_general_lin}, $L<(1-s)/2<a$, so $b>(1+s)/2$ and $1-2b+s^2/b<-s(1-s)/(1+s)<0$. Both entries are negative. The implicit function theorem gives a locally continuously differentiable stationary point in $\rho$. It remains interior and hence solves the system in Theorem~\ref{thm:wass_general_lin}. Uniqueness identifies it with the optimum, whose value is therefore continuously differentiable as well.
\Halmos\end{proof}

\subsection{Proofs for Section~\ref{sec:mean}}
\label{ec:proofs_section4}

\begin{proof}{Proof of Lemma~\ref{lem:mean_fixed_interval}.}
If $L\geq\mu$, the feasible distribution $\delta_\mu$ gives zero revenue. For $L<\mu$, let $x=1-\sqrt{1-H^2}$ and $c=\max\{L,x\}$. If $H=1$, then $c=1$ and the payment is convex. For $H<1$, join $t_{L,H}$ on $[0,c]$ to its chord on $[c,1]$. When $x>L$, $H^2=x(2-x)$ gives the chord slope $t_{L,H}'(x)=x/(H-L)$. When $x\leq L$, the chord slope $(L+H)/[2(1-L)]$ is at most the right derivative $L/(H-L)$ at $L$. The joined function is convex and lies below the payment. Every convex minorant is bounded by the chord on $[c,1]$, so the joined function is the lower convex envelope. For $H<1$ and $c=x>L$, strict convexity on $[L, H]$ and the positive chord slope imply that the supporting line touches the payment only at $c$ and $1$. 
Jensen's inequality gives the envelope value at $\mu$ as a lower bound, attained by $\delta_\mu$ if $\mu\leq c$ and otherwise by the distribution on $\{c,1\}$ with mass $(\mu-c)/(1-c)$ at $1$. Substitution gives \eqref{eq:mean_fixed_interval_revenue}, with agreement at $x=L$ and $x=\mu$.
\Halmos\end{proof}

\begin{proof}{Proof of Theorem~\ref{thm:mean_opt_maximin}.}
The interval $[0,1]$ guarantees $\mu^2/2>0$. By the branch monotonicity following \eqref{eq:mean_fixed_interval_revenue}, it suffices to maximize the middle expression including its interfaces. Write $y=\sqrt{1-H^2}$. On $0\leq L<H<1$, the middle expression has second derivative $-2(1-\mu)(1-y)/(H-L)^3<0$ in $L$ and Hessian determinant $(1-\mu)^2(1-y)^2(2+y)/[y^3(H-L)^4]>0$, so it is strictly concave.

The first-order conditions give $(H-L)^2=2(1-\mu)(1-y)$ and $H(H-L)=2y(1-y)$. Eliminating $H-L$ yields $2y^2/(1+y)=1-\mu$. The left side increases strictly from zero to one, giving a unique $y\in(0,1)$ and hence $H^*=\sqrt{1-y^2}$ and $L^*=(1-y)^2/H^*$.

Since $H^*>1-y$ and $1-\mu=2y^2/(1+y)<y$, we have $L^*<1-y<\mu$. The stationary point is interior to the middle branch and hence uniquely optimal among nondegenerate intervals. The first condition gives $R_{\LIN}=(L^*+H^*)/2-(H^*-L^*)/2=L^*$. Degenerate intervals are strictly worse. At the optimal deterministic price $p_1^*=1-\sqrt{1-\mu}\in(0,\mu)$, the third branch gives $[p_1^*,p_1^*+\varepsilon]$ revenue $(p_1^*+\varepsilon/2)(\mu-p_1^*)/(1-p_1^*)>R_1$ for all sufficiently small $\varepsilon>0$.

Here the supporting line in the proof of Lemma~\ref{lem:mean_fixed_interval} touches the payment only at $v_0=1-y=\sqrt{L^*H^*}$ and $1$. Equality in the expected payment bound forces support on these two points, with mass $(1-\mu)/y$ at $v_0$. Substitution of $z=\sqrt{(1-y)/(1+y)}$ gives the stated endpoints, mean, and probabilities. Both endpoints increase strictly in $z$, and so does $\mu$, since $\diff\mu/\diff z=2z(1-z^2)(3+z^2)/(1+z^2)^2>0$. Finally, $H^*-\mu=z(1-z)^2(z+2)/(1+z^2)>0$.
\Halmos\end{proof}

\subsection{Proofs for Section~\ref{subsec:revenue_rankings_losses}}
\label{ec:proofs_revenue_rankings_losses}

\paragraph{OPT boundary expansions.}
Let $s=\sqrt{1-4\pi^*}$. As $\rho\downarrow0$, expanding the logarithm in \eqref{eq:wass_opt_root} gives $\rho=s^3/3+O(s^5)$ and hence
\begin{equation}
R_{\OPT}(\rho)=\frac{1}{4}-\frac{3^{2/3}}{4}\rho^{2/3}+O(\rho^{4/3}).
\label{eq:wass_opt_small_s3}
\end{equation}
As $\rho\uparrow1/2$, the same equation gives $1/2-\rho=\pi^*\ln(1/\pi^*)(1+o(1))$. Taking logarithms yields $\ln[1/(1/2-\rho)]/\ln(1/\pi^*)\to1$, so
\begin{equation}
R_{\OPT}(\rho)=\frac{1/2-\rho}{\ln[1/(1/2-\rho)]}[1+o(1)].
\label{eq:wass_opt_large_s3}
\end{equation}
Together with the finite-menu and LIN expansions below, these limits give the boundary revenue ratios relative to OPT in Section~\ref{subsec:wass_uniform_comparisons}.

\begin{proof}{Proof of Theorem~\ref{thm:wass_uniform_crossing}.}
The inequalities $R_2(\rho)<R_{\LIN}(\rho)<R_{\OPT}(\rho)$ follow from Proposition~\ref{prop:wass_general_ranking}, since $r_{\mathbb{U}}(p)=p(1-p)$ is strictly unimodal and $\mathbb{E}_{\mathbb{U}}[\tilde{v}]=1/2$.

For the reversal, first fix $n$ and put $h=r_n-1$. Expanding the expressions for $\rho$ and $R_n(\rho)$ in Theorem~\ref{thm:wass_uniform_finite} at $h=0$ gives $\rho=nh^2/8+O(h^3)$ and $R_n=1/4-h/4+O(h^2)$. Hence
\begin{equation}
R_n(\rho)=\frac{1}{4}-\sqrt{\frac{\rho}{2n}}+O(\rho).
\label{eq:wass_finite_small_s3}
\end{equation}
At the other boundary, let $\rho\uparrow1/2$. Since $r_n\to\infty$, \eqref{eq:wass_finite_root} gives $(1/2-\rho)r_n^n\to n+1$ and the revenue formula in Theorem~\ref{thm:wass_uniform_finite} gives $R_n r_n^{n+1}\to1$. Thus
\begin{equation}
R_n(\rho)=\left(\frac{1/2-\rho}{n+1}\right)^{1+1/n}[1+o(1)].
\label{eq:wass_finite_large_s3}
\end{equation}

\emph{LIN parameterization.} Write $L=L^*$, $H=H^*$, $s=\sqrt{2\rho}$, $q=H/(\sqrt{H^2+s^2}+s)$, $x=L/H$, and $z=(1-x)/(1-q)$.
Interiority gives $0<x<q<1$ and $z>1$.
Substituting $s/H=(1-q^2)/(2q)$ into the endpoint equality in \eqref{eq:wass_uniform_foc} gives $1/H=1+x+(1-q)/(2qz)$.
Then $J_2-L(1-L)=-(1-q)H^2g(z,q)/(12qz)$, where $g(z,q)=q^2+2q+3-(1-q)(2qz^3+3z)$, so $g(z,q)=0$.

For $z>1$, the quadratic $g(z,\cdot)$ has roots of opposite signs and $g(z,1)>0$.
At the positive root $q\in(0,1)$, $g_q>0>g_z$, so $q$ increases strictly with $z$.
This root determines $x,H,s$ and hence $\rho$ for each $z$.
As $\rho\downarrow0$, $R_1\leq R_{\LIN}\leq H(1-H)\leq1/4$ gives $H\to1/2$, so $q\to1$ and $g=0$ forces $z\to\infty$.
As $\rho\uparrow1/2$, $H^2<1-2\rho$ gives $q\to0$ and hence $z\to1$.
Thus the continuous, injective map $\rho\mapsto z$ is a decreasing bijection onto $(1,\infty)$.
Since $z(\rho)$ is continuously differentiable by Theorem~\ref{thm:wass_uniform_optimal} and its inverse is smooth by $g_q>0$, the chain rule gives $z'(\rho)<0$.

\emph{Boundary behavior.} As $z\to\infty$, expanding $g=0$ gives $1-q=3z^{-3}-(9/2)z^{-5}+O(z^{-6})$.
Hence $s=(3/2)z^{-3}+O(z^{-6})$ and $L=1/2-(3/4)z^{-2}-(3/8)z^{-4}+O(z^{-5})$.
Using $R_{\LIN}=L(1-L)$ and $\rho=s^2/2$ gives
\begin{equation}
R_{\LIN}(\rho)
=\frac{1}{4}-\frac{3^{2/3}}{4}\rho^{2/3}-\frac{\rho}{2}+o(\rho).
\label{eq:wass_uniform_small_s3}
\end{equation}

As $q\downarrow0$, $g(1+q,q)=2q^4(q+2)$ and $g_z(1,0)=-3$ give $z=1+q+O(q^4)$.
Thus $x/q^2\to1$, $H/q\to2$, and $s=1-3q^2+O(q^3)$. By \eqref{eq:wass_uniform_foc}, $R_{\LIN}/q^3=(x/q^2)(H/q)(1-L)\to2$. Since $(1/2-\rho)/q^2\to3$, we obtain
\begin{equation}
R_{\LIN}(\rho)=\frac{2}{3\sqrt{3}}(1/2-\rho)^{3/2}+o\bigl((1/2-\rho)^{3/2}\bigr).
\label{eq:wass_uniform_large_s3}
\end{equation}

For each fixed $n\geq3$, \eqref{eq:wass_finite_small_s3} and \eqref{eq:wass_uniform_small_s3} give $R_n<R_{\LIN}$ near zero. Equations~\eqref{eq:wass_finite_large_s3} and \eqref{eq:wass_uniform_large_s3} give $R_n/R_{\LIN}\to\infty$ near $1/2$ because $1+1/n<3/2$. By continuity, the two guarantees coincide at some interior radius.

\emph{Comparison at a common multiplier.} By the proof of Theorem~\ref{thm:wass_general_lin}, the reciprocal of the optimal LIN multiplier is $w_{\LIN}=(H-L)/(qH)=(1-q)z/q$.
Using $g=0$ gives $w_{\LIN}=(q+2+3/q)/(2qz^2+3)$.
As $z$ increases, the numerator has negative derivative and the denominator has positive derivative, so $w_{\LIN}'(\rho)>0$.
Since $z^2w_{\LIN}\to3$ as $\rho\downarrow0$ and $qw_{\LIN}\to1$ as $\rho\uparrow1/2$, $w_{\LIN}$ maps $(0,1/2)$ onto $(0,\infty)$. Define $T(w_{\LIN})=1/2-\rho-w_{\LIN}R_{\LIN}$.
At the optimum $R_{\LIN}'(\rho)=\partial_\rho J_2=-qH/(H-L)=-1/w_{\LIN}$, so $T'(w_{\LIN})=-R_{\LIN}$.

For the menu, let $T_n(w)=[1+(1+w/n)^n]^{-1}$ and $w_n=n(r_n-1)$.
By Lemma~\ref{lem:wass_uniform_finite_envelope}, $[1/2-\rho-T_n(w)]/w\leq R_n$ for every $w>0$, with equality at $w_n$.
Differentiation gives $T_n'(w_n)=-R_n$ by the revenue formula in Theorem~\ref{thm:wass_uniform_finite}.
Since the maximizer $w_n$ varies continuously with $\rho$ by \eqref{eq:wass_finite_root}, the envelope theorem gives $R_n'(\rho)=-1/w_n$.
Likewise, $[1/2-\rho-T(w)]/w\leq R_{\LIN}$, with equality at $w_{\LIN}$.
Indeed, fix the optimal LIN interval and multiplier $1/w$ at the corresponding radius and evaluate them at any other radius in \eqref{eq:wass_fixed_menu_dual}.

\emph{Monotonicity.} At $w=w_{\LIN}$, set $\beta(w)=[T(w)(1-T(w))-R_{\LIN}]/(wR_{\LIN})$.
As $z\to\infty$, $T=1/2+O(z^{-2})$ and $R_{\LIN}=1/4+O(z^{-4})$, so $\beta=O(z^{-2})\to0$.
As $q\downarrow0$, $wR_{\LIN}/q^2\to2$ and $T/q^2\to1$, so $\beta\to1/2$.
Since $T'=-R_{\LIN}<0$, these limits give $0<T<1/2$.

Substitution using $g=0$ gives $1-2T=s^2+2wR_{\LIN}=w(H+L)/2$.
Thus $4[T(1-T)-R_{\LIN}]=(1-2L)^2-(1-2T)^2$ yields
\begin{equation}
\beta(w)=\frac{(1-q)\bigl[(1+2qz^2)^2-z^4(1+x)^2\bigr]}{8z^2x(1-q+2qz)}.
\label{eq:wass_crossing_beta}
\end{equation}
Substitute $x=1-(1-q)z$ in \eqref{eq:wass_crossing_beta} and denote the partial derivatives by $\beta_z$ and $\beta_q$.
Then $P=4z^3x^2(1-q+2qz)^2(g_q\beta_z-g_z\beta_q)$ is a polynomial of degree six in $q$.

Expanding $\operatorname{Res}_q(g,P)$ in powers of $z-1$ gives nonzero coefficients precisely at degrees $5$ through $31$, all positive.
For a direct check, the resultant is $(1+2z^3)^6$ times the product of the values of $P$ at the two roots of $g$.
Using their sum $(2z^3-3z-2)/(1+2z^3)$ and product $3(1-z)/(1+2z^3)$ gives the first nonzero coefficient $104976$ at degree $5$ and the smallest nonzero coefficient $73728$ at degree $31$.
Thus $g$ and $P$ have no common root for $z>1$, so $\diff\beta/\diff z=(g_q\beta_z-g_z\beta_q)/g_q$ has constant nonzero sign along the optimal branch.
The endpoint limits imply that $\beta$ increases strictly with $w$.

\emph{Uniqueness.} Let $F_n(w)=\ln[(1-T(w))/T(w)]-n\ln(1+w/n)$.
Then $F_n(0^+)=0$ and $F_n'(w)=1/[1+w\beta(w)]-1/(1+w/n)$.
For $n\geq3$, $\beta$ crosses $1/n$ exactly once, so $F_n$ first increases strictly and then decreases strictly.
In particular, $F_n'<0$ at any positive zero.

At an interior tie, evaluating each revenue bound at the other optimizer gives $T(w_{\LIN})\leq T_n(w_{\LIN})$ and $T(w_n)\geq T_n(w_n)$.
Since $\ln[(1-T_n(w))/T_n(w)]=n\ln(1+w/n)$, we have $F_n(w_{\LIN})\geq0\geq F_n(w_n)$, hence $w_{\LIN}\leq w_n$.
Equality would give $T=T_n$ and $T'=T_n'$ at a positive zero of $F_n$, contradicting $F_n'<0$ there.
Thus $(R_n-R_{\LIN})'(\rho)=1/w_{\LIN}-1/w_n>0$ at every tie.
The difference changes sign from negative to positive at each zero, so the crossing $\rho_n$ is unique.
By Theorem~\ref{thm:wass_uniform_finite}, $R_{n+1}(\rho_n)>R_n(\rho_n)=R_{\LIN}(\rho_n)$, hence $\rho_{n+1}<\rho_n$.
At every interior radius, Propositions~\ref{prop:wass_general_ranking} and \ref{prop:wass_general_loss} give $R_n\to R_{\OPT}>R_{\LIN}$, so $\rho_n\downarrow0$.
\Halmos\end{proof}

\begin{proof}{Proof of Proposition~\ref{prop:wass_revenue_losses}.}
\emph{Part (i).}
Under $\mathbb{U}$, $a(z)=(1-\sqrt{1-4z})/2$, $b(z)=1-a(z)$, and $C(z)=\ln[b(z)/a(z)]$ for $0<z<1/4$. Proposition~\ref{prop:wass_general_loss} and its proof give both loss results, convergence of the extreme prices to $u^*=a(\pi^*)$ and $w^*=b(\pi^*)$, and weak convergence of the price distribution to the distribution with density \eqref{eq:wass_opt_benchmark}.

\emph{Part (ii).}
The gap is positive by Theorem~\ref{thm:wass_uniform_crossing}. Subtracting \eqref{eq:wass_uniform_small_s3} from \eqref{eq:wass_opt_small_s3} gives $\rho/2+o(\rho)$ near zero, while \eqref{eq:wass_uniform_large_s3} and \eqref{eq:wass_opt_large_s3} give $R_{\LIN}=o(R_{\OPT})$ near $1/2$. Thus the continuous gap vanishes at both endpoints and attains its maximum in the interior. At any maximizer, equating $R_{\OPT}'=-1/\ln(w^*/u^*)$ from \eqref{eq:wass_opt_root} and $R_{\LIN}'=[\sqrt{2\rho}-\sqrt{(H^*)^2+2\rho}]/(H^*-L^*)$ from the envelope theorem yields \eqref{eq:wass_uniform_loss_stationarity}.
\Halmos\end{proof}

\begin{proof}{Proof of Remark~\ref{rem:wass_menu_cost}.}
Let $c=(\pi^*/2)\ln(w^*/u^*)$ and $d_n=\pi^*-R_n$. By Proposition~\ref{prop:wass_revenue_losses}(i), $d_n>0$ and $nd_n\to c$. Maximizing net revenue is equivalent to minimizing $d_n+hn$. The minimum exists since $hn\to\infty$ at fixed $h>0$. Taking the integer nearest $\sqrt{c/h}$ gives $d_{n_h}+hn_h\leq(2+o(1))\sqrt{ch}$, so $n_h\to\infty$ as $h\downarrow0$. For $x_h=n_h\sqrt{h/c}$, this bound becomes $x_h+(1+o(1))/x_h\leq2+o(1)$. Thus $x_h$ stays bounded away from zero and infinity, and every limit point satisfies $x+1/x\leq2$. The only such positive point is one, which gives the stated menu size and net revenue.
\Halmos\end{proof}

\begin{proof}{Proof of Theorem~\ref{thm:crossing}.}
Suppress the revenue functions' dependence on $\mu$. Substituting $p_1^*=R_n^{n/(n+1)}$ in Proposition~\ref{prop:mean_finite_benchmark} gives $f_n(R_n)=\mu$, where $f_n(x)=(n+1)x^{n/(n+1)}-nx$ and $f_n'(x)=n(x^{-1/(n+1)}-1)>0$ on $(0,1)$. For fixed $x\in(0,1)$, $f_n(x)/x-1$ is the secant slope of the strictly convex function $t\mapsto x^{-t}$ between $0$ and $1/(n+1)$, so $f_n(x)$ decreases strictly to $x(1-\ln x)$. This limit is continuous and strictly increasing with inverse $R_{\OPT}$, so $R_n(\mu)$ increases strictly to $R_{\OPT}(\mu)$ for each fixed $\mu\in(0,1)$.

For $c=1$, $m=\mu$, and $\phi(v)=v$, the cutoff $p_0$ in \eqref{eq:moment_cutoff} lies in $(0,1)$, so $\gamma=\ln(1/p_0)>0$. Theorem~\ref{thm:generalized_moment_lin}(i) therefore gives $R_{\LIN}<R_{\OPT}$.

Since $f_n$ is strictly increasing, $R_n\geq R_{\LIN}$ exactly when $f_n(R_{\LIN})\leq\mu$. Substituting the parameterization in Theorem~\ref{thm:mean_opt_maximin}, dividing by $R_{\LIN}>0$, and taking logarithms reduce this condition to $D_n(z)\geq0$, where
$D_n(z)=(n+1)\ln\{(3+2nz-z^2)/[2(n+1)z]\}-\ln[(1+z^2)/(2z^3)]$.  
Equality is preserved. Differentiating gives
\begin{equation}
D_n'(z)=\frac{(1-z)(z^2+3)((n+2)z-(n-2))}{z(1+z^2)(3+2nz-z^2)}.
\label{eq:Dprime}
\end{equation}
For $n=1,2$, this derivative is positive on $(0,1)$. Since $D_n(1)=0$, we obtain $R_1<R_2<R_{\LIN}<R_{\OPT}$.

For $n\geq3$, $D_n$ decreases strictly on $(0,(n-2)/(n+2))$ and increases strictly thereafter. Its limit at zero is $+\infty$, while $D_n(1)=0$. Thus its minimum is negative and it has a unique interior zero $z_n\in(0,(n-2)/(n+2))$, with $D_n>0$ below $z_n$ and $D_n<0$ above it. Because the mean increases strictly with $z$, the threshold $\mu_n=z_n^2(3-z_n^2)/(1+z_n^2)$ has the claimed crossing property.

At $\mu_n$, strict increase of finite-menu revenue gives $R_{n+1}(\mu_n)>R_n(\mu_n)=R_{\LIN}(\mu_n)$, so the crossing property implies $\mu_{n+1}>\mu_n$. For each fixed $\mu\in(0,1)$, $R_n(\mu)$ converges to $R_{\OPT}(\mu)>R_{\LIN}(\mu)$, so eventually $\mu<\mu_n$. Hence $\mu_n\uparrow1$.
\Halmos\end{proof}

\paragraph{Boundary revenue expansions.}
Fix $n\geq1$ and write $w=-\ln R_{\OPT}$. As $\mu\downarrow0$, Theorem~\ref{thm:mean_opt_maximin} gives $\mu=3z^2+O(z^4)$ and $R_{\LIN}=2\mu^{3/2}/(3\sqrt{3})+O(\mu^{5/2})$. By Proposition~\ref{prop:mean_finite_benchmark}, $\mu=(p_n^*)^n(n+1-np_n^*)$, so $p_n^*\leq\mu^{1/n}$ and $R_n=(p_n^*)^{n+1}=[\mu/(n+1)]^{1+1/n}[1+O(\mu^{1/n})]$. Hence $R_n/R_{\LIN}$ tends to $1/2$ for $n=2$ and to infinity for $n\geq3$. Since $\mu=(1+w)e^{-w}$, $R_{\OPT}\ln(1/\mu)/\mu=[w-\ln(1+w)]/(1+w)\to1$, so $R_n/R_{\OPT}$ and $R_{\LIN}/R_{\OPT}$ vanish.\looseness=-1

At the upper boundary, let $\delta=1-\mu\downarrow0$. Writing $p_n^*=1-u$ gives $\mu=(1-u)^n(1+nu)=1-n(n+1)u^2/2+O(u^3)$ and $R_n=1-\sqrt{2(n+1)\delta/n}+O(\delta)$. For LIN and OPT we retain the next term for use below. Set $y=(1-z^2)/(1+z^2)$. Expanding $\delta=2y^2/(1+y)=1-(1+w)e^{-w}$ gives $y=\sqrt{\delta/2}+\delta/4+O(\delta^{3/2})$ and $w=\sqrt{2\delta}+2\delta/3+O(\delta^{3/2})$. Thus $R_{\LIN}=(1-y)^2/\sqrt{1-y^2}=1-\sqrt{2\delta}+\delta/4+O(\delta^{3/2})$ and $R_{\OPT}=e^{-w}=1-\sqrt{2\delta}+\delta/3+O(\delta^{3/2})$. All revenue ratios tend to one, and $R_{\LIN}-R_n=\sqrt{2}(\sqrt{1+1/n}-1)\sqrt{\delta}+O(\delta)$.

\begin{proof}{Proof of Proposition~\ref{prop:mean_revenue_losses}.}
\emph{Part (i).}
Fix $\mu\in(0,1)$ and put $\theta=R_{\OPT}(\mu)$. Rounding OPT prices down to the left endpoints of $n$ equal subintervals of $[\theta,1]$ gives $\theta-R_n\leq(1-\theta)/n\leq1/n$ by \eqref{eq:price_rounding_s3}. The proof of Theorem~\ref{thm:crossing} gives $R_n<R_{n+1}\leq\theta$. For $f_n$ defined in that proof, $f_n(R_n)=\mu$ and a second-order expansion of $\theta^{-1/(n+1)}$ gives $n[f_n(\theta)-\mu]\to\theta(\ln\theta)^2/2$. Since $f_n'$ is decreasing and both $f_n'(R_n)$ and $f_n'(\theta)$ tend to $-\ln\theta>0$, the mean value theorem yields $n(\theta-R_n)\to-\theta\ln\theta/2=(\mu-\theta)/2$. The maintenance cost rate follows from the argument for Remark~\ref{rem:wass_menu_cost} with coefficient $(\mu-\theta)/2$.

\emph{Part (ii).}
Let $\Delta=\theta-R_{\LIN}$ and $w=-\ln\theta$, where $\theta(1+w)=\mu$. Theorem~\ref{thm:crossing} gives $\Delta>0$. The boundary expansions above give $\Delta=\mu[1+o(1)]/\ln(1/\mu)$ as $\mu\downarrow0$ and $\Delta=(1-\mu)/12+O((1-\mu)^{3/2})$ as $\mu\uparrow1$. Thus $\Delta$ and $\Delta/\mu$ extend continuously to zero at both endpoints and each attains a positive interior maximum.

Use $\mu=z^2(3-z^2)/(1+z^2)$ from Theorem~\ref{thm:mean_opt_maximin}. Differentiation with respect to $\mu$ gives $\theta'=1/w$, $R_{\LIN}'=z/(1-z^2)$, and $\mu R_{\LIN}'-R_{\LIN}=z^3/(1-z^2)$. Since $\mu\theta'-\theta=\theta/w$, the two stationarity equations are precisely \eqref{eq:mean_loss_stationarity}. For either loss, its derivative vanishes exactly when $w=q(z)$, or equivalently when $K_q(z)=\ln\mu-\ln(1+q(z))+q(z)=0$. For $\Delta$, take $q=(1-z^2)/z$. For $\Delta/\mu$, let $q>0$ solve $q(1+q)=A(z)$, where $A(z)=(3-z^2)(1-z^2)/[z(1+z^2)]$. Both choices have $K_q(1)=0$ by continuity. If $K_q'$ has at most one interior zero, Rolle's theorem precludes two distinct interior zeros of $K_q$, since $1$ is also a zero. The interior maximum then supplies the unique stationary point.

For the absolute loss, substitution of $q=(1-z^2)/z$ shows that $K_q'$ has the sign of $-(z^4-2z^3+2z^2-6z+3)$. The polynomial decreases strictly because its derivative is $(1+z^2)(4z-6)<0$. This gives the required root bound.

For the mean-normalized loss, primes in this paragraph denote derivatives in $z$. Differentiating $q(1+q)=A$ gives $(1+q)(1+2q)K_q'=B(q)$, where $B(v)=(1+v)(1+2v)\mu'/\mu+vA'$. To count possible zeros, multiply $B(q)$ by its value at the other quadratic root $-1-q$. Using $q(-1-q)=-A$ and putting $x=z/(1-z)>0$ gives
$x^5(1+x)(2x^2+2x+1)^5 B(q)B(-1-q)/[(2x+1)^2(2x^2+6x+3)^2]=8x^8+64x^7+232x^6+424x^5+418x^4+224x^3+56x^2-3$. 
The polynomial increases strictly for $x>0$, so $B(q)$, and hence $K_q'$, can vanish at most once.

The absolute loss increases before its unique stationary point and decreases thereafter. At the maximizer of $\Delta/\mu$, stationarity gives $\Delta'=\Delta/\mu>0$, so $\mu_{\mathrm{mean}}<\mu_{\mathrm{abs}}$. %Solving \eqref{eq:mean_loss_stationarity} gives maxima of about $0.0184$ at $\mu_{\mathrm{abs}}\approx0.471$ and $0.0923$ at $\mu_{\mathrm{mean}}\approx0.011$. Their ratio gives the mean at which the two bounds coincide, approximately $0.199$.
\Halmos\end{proof}

\subsection{Proofs for Section~\ref{subsec:menu_size_requirements}}
\label{ec:proofs_menu_size_requirements}

\begin{proof}{Proof of Proposition~\ref{prop:menu_size_requirements}.}
\emph{Part (i).}
Let $\rho\downarrow0$ with $n\rho^{2/3}\to\kappa\in(0,\infty)$. With $C,\Phi,z_n$ from the proof of Proposition~\ref{prop:wass_general_loss} at $\mathbb{G}=\mathbb{U}$, \eqref{eq:wass_menu_gap_identity} gives $0<\Phi(\pi^*)-\Phi(z_n)\leq z_nC(z_n)^2/(2n)$. Since $-\Phi'=C$ is positive and decreasing, $0<z_n-\pi^*\leq z_nC(z_n)/(2n)\leq C(\pi^*)/(2n)$.

The formula for $C$ in the proof of Proposition~\ref{prop:wass_revenue_losses}(i) and \eqref{eq:wass_opt_small_s3} give $C(\pi^*)/(3\rho)^{1/3}\to2$. Thus $z_n-\pi^*=O(\rho)=o(1/4-\pi^*)$ and $C(z_n)/C(\pi^*)\to1$. The mean value theorem gives $\Phi(\pi^*)-\Phi(z_n)=(z_n-\pi^*)C(z_n)[1+o(1)]$. Since $z_n\to1/4$, expanding \eqref{eq:wass_menu_gap_identity} and $R_n=z_n e^{-C(z_n)/n}$ gives $n(z_n-\pi^*)/C(z_n)\to1/8$ and $n(z_n-R_n)/C(z_n)\to1/4$, respectively. Rescaling the difference gives $n(\pi^*-R_n)/\rho^{1/3}\to3^{1/3}/4$.

Proposition~\ref{prop:wass_revenue_losses}(ii) gives $\pi^*-R_{\LIN}=\rho/2+o(\rho)$, so $(R_n-R_{\LIN})/\rho\to1/2-3^{1/3}/(4\kappa)$. Taking $n=\lceil\kappa\rho^{-2/3}\rceil$ with $\kappa$ on either side of $3^{1/3}/2$ and using monotonicity in $n$ yields $\rho^{2/3}n_0(\rho)\to3^{1/3}/2$.
By Theorem~\ref{thm:wass_uniform_crossing}, the thresholds $\rho_n$ decrease strictly to zero and $n_0(\rho_n)=n$ for every $n\geq3$. Setting $\rho=\rho_n$ gives $n\rho_n^{2/3}\to3^{1/3}/2$ and hence $n^{3/2}\rho_n\to\sqrt{3/8}$.

\emph{Part (ii).}
%For $0<\mu\leq\mu_3$, Theorem \ref{thm:crossing} gives $R_2(\mu)<R_{\LIN}(\mu)\leq R_3(\mu)$, so $n_0(\mu)=3$.
Let $z_n$ be the interior zero of $D_n$ from the proof of Theorem~\ref{thm:crossing}. For fixed $a>0$, \eqref{eq:Dprime} gives $n^2 D_n'(1-u/n)=u(4-u)+O(1/n)$ uniformly on $0\leq u\leq a$, since the denominator after division by $n$ stays bounded away from zero. Integrating from $1-a/n$ to $1$ and using $D_n(1)=0$ gives $n^3D_n(1-a/n)\to-\int_0^a u(4-u)\dd u=a^2(a-6)/3$. Taking $a=6\pm\eta$ for $0<\eta<2$ brackets $n(1-z_n)$ between $6-\eta$ and $6+\eta$ eventually. Hence $n(1-z_n)\to6$. Since $1-\mu=(1-z^2)^2/(1+z^2)$, it follows that $n^2(1-\mu_n)\to72$. 
By Theorem~\ref{thm:crossing}, $n=n_0(\mu)\to\infty$ as $\mu\uparrow1$, with $\mu_{n-1}<\mu\leq\mu_n$ for $n\geq4$. Multiplying $1-\mu_n\leq1-\mu<1-\mu_{n-1}$ by $n^2$ and using $n/(n-1)\to1$ gives $n_0(\mu)\sqrt{1-\mu}\to6\sqrt{2}$.

\emph{Part (iii).}
If $L^*=H^*$, the optimal LIN mechanism uses a single price. Otherwise, partition $[L^*, H^*]$ into $n$ equal subintervals and round a uniform draw down to its subinterval's left endpoint. The $n$ prices are equally likely and the mean displacement is $(H^*-L^*)/(2n)$, so \eqref{eq:price_rounding_s3} gives the claim. Taking $n=\max\{1,\lceil(H^*-L^*)/(2\varepsilon)\rceil\}$ gives the stated bound on $n_\varepsilon(\mathcal{F})$ for every $\varepsilon>0$.
\Halmos\end{proof}

\paragraph{Exact menu size under the Wasserstein ambiguity set.}
Fix $\mathbb{G}=\mathbb{U}$, $0<\rho<1/2$, and $\varepsilon\geq0$. Set $x=R_{\LIN}(\rho)-\varepsilon$. The minimum menu size in Section~\ref{subsec:menu_size_requirements} equals one if $x\leq R_1(\rho)$. Otherwise, let $z$ be the unique solution in $(1-2\sqrt{x},\sqrt{1-4x})$ to
\begin{equation}
\rho=\frac{z}{2}-
\left(\frac{1-z^2}{4}-x\right)
\frac{\ln((1+z)/(1-z))}{\ln((1-z^2)/(4x))}.
\label{eq:wass_tolerance_root_s3}
\end{equation}
Then $n_\varepsilon(\rho)=\left\lceil\ln[(1+z)/(1-z)]/\ln[(1-z^2)/(4x)]\right\rceil$.

\begin{proof}{Proof.}
For $R_1(\rho)<x\leq R_{\LIN}(\rho)$, Theorem~\ref{thm:wass_uniform_crossing} gives $x<R_{\OPT}(\rho)<1/4$. Denote the ratio inside the ceiling by $N_x(z)$ and the right-hand side of \eqref{eq:wass_tolerance_root_s3} by $D_x(z)$. On the stated interval, $N_x$ increases strictly from one to infinity because its positive numerator increases and its positive denominator decreases. Put $a=\ln[(1-z^2)/(4x)]>0$. Differentiation gives $D_x'(z)=(a-1+e^{-a})[1+zN_x(z)]/(2a)>0$ since $e^{-a}>1-a$. At the lower endpoint, $D_x=(1-2\sqrt{x})^2/2<\rho$ since $x>R_1(\rho)$. At the upper endpoint, $D_x$ tends to the left-hand side of \eqref{eq:wass_opt_root} evaluated at $x$, which exceeds $\rho$ because $x<R_{\OPT}(\rho)$ and that expression decreases with revenue. The claimed root therefore exists and is unique.

For each integer $n\geq1$, choose $z_n$ with $N_x(z_n)=n$, including the lower endpoint when $n=1$. Then $r=(1-z_n^2)/(4x)$ satisfies $r^n=(1+z_n)/(1-z_n)$ and $r^{n-1}/(1+r^n)^2=x$. By Theorem~\ref{thm:wass_uniform_finite}, the $n$-price menu earns $x$ at radius $D_x(z_n)$. Since $R_n$ decreases strictly with the radius, $R_n(\rho)\geq x$ exactly when $\rho\leq D_x(z_n)$, or equivalently when $N_x(z)\leq n$. Taking the smallest such integer gives the ceiling formula.
\Halmos\end{proof}

\paragraph{Exact menu size under the mean ambiguity set.}
Fix $\varepsilon\geq0$. The minimum menu size in Section~\ref{subsec:menu_size_requirements} satisfies $n_\varepsilon(0)=n_\varepsilon(1)=1$. For $0<\mu<1$, set $x=R_{\LIN}(\mu)-\varepsilon$ and, if $x>R_1(\mu)$, $b=-x\ln x/(\mu-x)$. Then
\begin{equation}
\begin{aligned}
n_\varepsilon(\mu)=
\begin{cases}
1, & \varepsilon\geq R_{\LIN}-R_1,\\[2mm]
\displaystyle\left\lceil\frac{-\ln x}{-W_{-1}(-be^{-b})-b}-1\right\rceil,
& \text{otherwise.}
\end{cases}
\end{aligned}
\label{eq:mean_tolerance_exact}
\end{equation}
Here $W_{-1}$ is the real branch of the Lambert function defined by $W(t)e^{W(t)}=t$ and $W_{-1}(t)<-1$ for $-1/e<t<0$.

In the second case, $R_1<x\leq R_{\LIN}<R_{\OPT}$ implies $x(1-\ln x)<\mu$, so $0<b<1$. With $f_n$ from the proof of Theorem~\ref{thm:crossing} and $u=-\ln x/(n+1)$, $R_n\geq x$ is equivalent to $f_n(x)\leq\mu$, or $b(e^u-1)\leq u$. Since $(e^u-1)/u$ increases strictly from one to infinity for $u>0$, this holds exactly when $u\leq u^*$, the positive root of $b(e^u-1)=u$.

At equality, $-(u+b)e^{-(u+b)}=-be^{-b}$. The principal branch gives $u=0$, whereas $W_{-1}$ gives $u^*=-W_{-1}(-be^{-b})-b$. Consequently $n\geq-\ln x/u^*-1$, whose ceiling gives \eqref{eq:mean_tolerance_exact} since $x>R_1$. Near the branch point $-1/e$, compute the smallest integer satisfying $f_n(x)\leq\mu$ and check $f_{n-1}(x)>\mu$ if $n>1$.

\subsection{Proofs for Section~\ref{sec:information}}
\label{ec:proofs_section5}

\begin{proof}{Proof of Proposition~\ref{prop:information_shape}.}
The right side of \eqref{eq:moment_cutoff} has derivative $\int_{p_0}^c\phi'(p)/p\dd p>0$ and tends to $\phi(c)$ as $p_0\uparrow c$. It tends to zero as $p_0\downarrow0$ by dominated convergence, since $(p_0/p)\mathbf{1}_{\{p\geq p_0\}}\phi'(p)\leq\phi'(p)$ and $\phi'$ is integrable. Thus the cutoff exists and is unique. The price density \eqref{eq:moment_shape_density} integrates to one and gives payment $t^*(v)=[\phi(v\wedge c)-\phi(p_0)]_+/\int_{p_0}^c\phi'(p)/p\dd p$. Taking expectations and using \eqref{eq:moment_cutoff} gives a guarantee of at least $p_0$.

The distribution $\mathbb{F}^*$ with density $p_0/v^2$ on $(p_0,c)$ and mass $p_0/c$ at $c$ has moment $\phi(p_0)+p_0\int_{p_0}^c\phi'(p)/p\dd p=m$. Its posted price revenue is at most $p_0$, with equality exactly on $[p_0,c]$. Thus $R_{\OPT}=p_0$, and any optimal rule has $q(1)=1$ and $\diff q$ supported on $[p_0,c]$.

For such a rule the infimum of $\mathbb{E}_{\mathbb{F}}[t(\tilde{v})]$ at a prescribed moment is convex by mixing distributions and finite on $[0,\phi(c)]$, since mixtures of $\delta_0$ and $\delta_c$ realize the whole interval. A supporting line at the interior moment $m$, evaluated at point masses, gives $t(v)\geq p_0+\beta[\phi(v\wedge c)-m]$. The two sides have equal expectations under $\mathbb{F}^*$, so equality holds $\mathbb{F}^*$-almost surely. The positive density of $\mathbb{F}^*$ on $(p_0,c)$ and the right continuity of $t$ extend equality to $[p_0,c)$, and the atom at $c$ gives equality there. For $v<p_0$, the support restriction gives $0=t(v)\geq p_0+\beta[\phi(v)-m]$. Letting $v\uparrow p_0$ and using continuity of $\phi$ and equality at $p_0$ gives $0\geq p_0+\beta[\phi(p_0)-m]=t(p_0)$. Thus $t(p_0)=0$, and equality at $c$ gives $t(c)=t(c^-)$. Neither endpoint carries a price atom. On $(p_0,c)$ the identity $v\dd q(v)=\diff t(v)=\beta\phi'(v)\dd v$ excludes a singular component. Normalizing $\diff q$ now gives precisely \eqref{eq:moment_shape_density}.
\Halmos\end{proof}

\begin{proof}{Proof of Theorem~\ref{thm:generalized_moment_lin}.}
\emph{Part (i).}
By attainment of the LIN optimum (Section~\ref{ec:fixed_mechanism_evaluation}) and uniqueness in Proposition~\ref{prop:information_shape}, $R_{\LIN}=R_{\OPT}$ exactly when $g^*$ is uniform on $[p_0,c]$. Then $M_{p_0,c}$ is the unique optimal LIN mechanism. By \eqref{eq:moment_shape_density}, uniformity means $\gamma=0$, or equivalently $\phi'(p)=2Kp$ on $[p_0,c]$ for some $K>0$. Integration gives $\phi(v)=K_0+Kv^2$ there.

As $m$ varies, \eqref{eq:moment_cutoff} makes $p_0$ range over $(0,c)$. Since all intervals $[p_0,c]$ contain $c$, optimality for every $m$ requires $\phi'(p)/p=\phi'(c)/c$ on $(0,c]$. Absolute continuity and $\phi(0)=0$ give $\phi(v)=Kv^2$ on $[0,c]$. Conversely, this form gives $\gamma=0$ for every $m$ and $m=K(2p_0c-p_0^2)$ by \eqref{eq:moment_cutoff}, hence $p_0=c-\sqrt{c^2-m/K}$.

\emph{Part (ii).}
If $\gamma=0$, both losses vanish by part~(i). Otherwise, under $\operatorname{Unif}[p_0,c]$ the density ratio $(c-p_0)g^*(p)$ has mean one and range $[a,ae^\gamma]$, where $a$ is its minimum. The total variation distance is the expectation of $(x-1)_+$ evaluated at this ratio. Bounding this function by its chord on $[a,ae^\gamma]$ gives an upper bound of $(1-a)(ae^\gamma-1)/[a(e^\gamma-1)]\leq\tanh(\gamma/4)$, since $ae^\gamma+1/a\geq2e^{\gamma/2}$. The payoff in \eqref{eq:random_price_payment} lies in $[0,c]$ on this support, so $t^*(v)-t_{p_0,c}(v)\leq c\tanh(\gamma/4)$ for every $v$. Also, $ae^\gamma\leq e^\gamma$ gives $t_{p_0,c}(v)\geq e^{-\gamma}t^*(v)$. Taking expectations and infima and using $R_{\OPT}=p_0$ proves both bounds for $M_{p_0,c}$ and hence \eqref{eq:near_quadratic_bound} for optimized LIN.
\Halmos\end{proof}

Conditional on $\tilde{v}=v$, the two expectations in the pilot experiment described in Section~\ref{subsec:additional_mean_information} reduce to $\int_0^{v\wedge c}\dd p=v\wedge c$ and $\int_0^{v\wedge c}2p\dd p=(v\wedge c)^2$ by independence and uniform pricing. Averaging over $v$ gives the identities.

\begin{proof}{Proof of Proposition~\ref{prop:joint_capped_moments}.}
\emph{Reduction to capped valuations.} Replacing $\tilde{v}$ by $\tilde{v}\wedge c$ preserves both moments and weakly lowers every nondecreasing payment. Every distribution on $[0,c]$ with the prescribed moments is feasible, so Nature may be restricted to this support. For OPT, moving any price above $c$ to $c$ then weakly increases revenue. On this support $0\leq\nu\leq c$ and $\nu^2\leq m\leq c\nu$. Every such pair is attained by mixing $\delta_\nu$ with $(1-\nu/c)\delta_0+(\nu/c)\delta_c$. Equality in Jensen's inequality forces the first distribution at $m=\nu^2$. At $m=c\nu$, $\mathbb{E}[\tilde{v}(c-\tilde{v})]=0$ forces the second. Posting $\nu$ or $c$, respectively, attains the mean $\nu$, the upper bound from individual rationality. Thus $R_n=R_{\LIN}=R_{\OPT}=\nu$ on the boundary for every $n\geq1$.

\emph{The unrestricted optimum at interior moments.} Rescaling $\tilde{v}$ by $c$ gives mean $\nu/c$ and variance $(m-\nu^2)/c^2$. By \citet[Theorem~EC.1 and Proposition~EC.1]{chen2024screening}, the optimal revenue $R$ and a worst-case distribution in original units satisfy $0<R\leq\ell<u\leq c$, $\nu=R[1+\ln(u/\ell)]$, and $m=R(2u-\ell)$. 
The distribution has mass $1-R/\ell$ at zero, density $R/v^2$ on $(\ell,u)$, and mass $R/u$ at $u$. A posted price earns at most $R$, with equality exactly on $[\ell,u]$.

On the curve $\nu=p_0[1+\ln(c/p_0)]$, the equal-revenue distribution $\mathbb{F}^*$ constructed after Proposition~\ref{prop:information_shape} has both prescribed moments, so $R\leq p_0$. Theorem~\ref{thm:generalized_moment_lin}(i) with $\phi(v)=v^2$ and Proposition~\ref{prop:information_shape} with $\phi(v)=v$ give the same guarantee $p_0$ under the capped second moment and capped mean, respectively. Thus $M_{p_0,c}$ and the optimal capped-mean rule both attain $R=p_0$ under the two moments together.

\emph{Strict suboptimality away from equality.} Off this curve, either $R<\ell$ or $u<c$. Otherwise $m=\ell(2c-\ell)$ would force $\ell=p_0$ and hence $\nu=p_0[1+\ln(c/p_0)]$. If a LIN interval $[L,H]$ attained $R$, its price distribution would be supported on $[\ell,u]$ by equality against the worst-case distribution. This includes $L=H$. Apply the supporting-line argument from the proof of Proposition~\ref{prop:information_shape} to the pair of moments. The value for the fixed payment $t=t_{L, H}$ is finite and convex on the feasible moment region, and $(\nu,m)$ is interior. Evaluating a supporting plane there at $(v,v^2)$ gives a polynomial $h$ of degree at most two with $h(v)\leq t(v)$ on $[0,c]$. Under the worst-case distribution, both $h$ and $t$ have expectation $R$, so $h=t$ almost surely. This distribution has positive density on $(\ell,u)$, and $t$ is continuous from the right, so $h=t$ throughout that interval.

If $L>\ell$, then $h=0$ on $(\ell,L)$ and hence identically, contradicting $R>0$. If $H<u$, then $h$ is a positive constant on $(H,u)$ and hence everywhere, contradicting $h(0)\leq t(0)=0$. Thus $[L,H]=[\ell,u]$, and agreement with the uniform payment on its interior determines $h(v)=(v^2-\ell^2)/[2(u-\ell)]$ everywhere. When $R<\ell$, the atom at zero requires $h(0)=t(0)$, but $h(0)<0$. When $u<c$, $h$ increases beyond $u$ while $t$ stays constant, violating $h\leq t$. Attainment in Section~\ref{ec:fixed_mechanism_evaluation} now gives $R_{\LIN}<R$.

Rounding the optimal price down to $\{0,c/n,\ldots,(n-1)c/n\}$ gives $R_n\geq R-c/n$ by \eqref{eq:price_rounding_s3}. Thus $R_n>R_{\LIN}$ for every integer $n>c/(R-R_{\LIN})$ off the compatibility curve.
\Halmos\end{proof}

\subsection{Proofs for Section~\ref{sec:realized}}
\label{ec:proofs_section6}

The following expansion applies to the evaluation distributions used for both ambiguity sets.

\begin{lemma}[Revenue at Low Concentration]
\label{lem:population_beta_small_kappa}
Fix $\mu\in(0,1)$, and let $\mathbb{Q}$ be a price distribution supported on a compact subinterval of $(0,1)$, with payment $t(v)=\int_{[0,v]}p\dd\mathbb{Q}(p)$. As $\kappa\downarrow0$,
\begin{equation}
\begin{aligned}
\mathbb{E}_{\mathbb{F}_{\mu,\kappa}}[t(\tilde{v})]=\mu t(1) +\kappa\mu(1-\mu)\int p\ln\frac{1-p}{p}\dd\mathbb{Q}(p)+O(\kappa^2).
\end{aligned}
\label{eq:population_beta_small_kappa_expansion}
\end{equation}
In particular, suppose a LIN mechanism with $H<1/10$ and a menu of three equiprobable prices both satisfy the support condition and have the same mean price $T>0$. If the highest menu price exceeds $5T/2$, the LIN mechanism earns strictly more for all sufficiently small positive $\kappa$.
\end{lemma}

\begin{proof}{Proof.}
Write $a=\kappa\mu$ and $b=\kappa(1-\mu)$. Subtracting $\mathbb{E}[\tilde{v}]=\mu$ from the sale probability gives $B(a,b)[\bar{\mathbb{F}}_{\mu,\kappa}(p)-\mu]=\int_p^1 v^{a-1}(1-v)^b\dd v-\int_0^p v^a(1-v)^{b-1}\dd v$. At $\kappa=0$ the difference of the integrals is $\ln[(1-p)/p]$. Their $\kappa$-derivatives have integrable logarithmic bounds uniform in $p$ on the support of $\mathbb{Q}$, so the error is $O(\kappa)$. Using $1/B(a,b)=\kappa\mu(1-\mu)[1+O(\kappa)]$ and integrating $p\bar{\mathbb{F}}_{\mu,\kappa}(p)$ against $\mathbb{Q}$ proves the expansion.

Write $\tilde{x}=\tilde{p}/T$ for the normalized price under either rule. By \eqref{eq:population_beta_small_kappa_expansion}, the coefficient of $\kappa$ for each rule is $T\mu(1-\mu)\{\mathbb{E}[\tilde{x}\ln(1-\tilde{p})]-\ln T-\mathbb{E}[\tilde{x}\ln \tilde{x}]\}$. Under LIN, $\tilde{x}$ is uniform on an interval centered at one inside $[0,2]$. Thus $\mathbb{E}[\tilde{x}\ln \tilde{x}]\leq\mathbb{E}[\tilde{x}(\tilde{x}-1)]=\operatorname{Var}(\tilde{x})\leq1/3$ and $\mathbb{E}[\tilde{x}\ln(1-\tilde{p})]>-1/9$. For menu prices $p_i$, let $r=\max_{1\leq i\leq3}(p_i/T)>5/2$. By convexity of $x\ln x$, ${\mathbb{E}[\tilde{x}\ln \tilde{x}]\geq h(r)=[r\ln r+(3-r)\ln((3-r)/2)]/3}$. Since $h(1)=h'(1)=0$ and $h''(r)=1/[r(3-r)]\geq4/9$, we have $h(r)\geq2(r-1)^2/9>1/2$. Also $\mathbb{E}[\tilde{x}\ln(1-\tilde{p})]<0$. The LIN coefficient therefore exceeds the menu coefficient by more than $T\mu(1-\mu)(1/2-1/3-1/9)=T\mu(1-\mu)/18$.
\Halmos\end{proof}

\begin{proof}{Proof of the Wasserstein Distance Formula and Its Properties.}
For $\kappa_2>\kappa_1>0$, the ratio of the symmetric Beta densities is proportional to $[v(1-v)]^{(\kappa_2-\kappa_1)/2}$ and increases strictly on $(0,1/2)$. Since both densities integrate to $1/2$ there, they cross once, giving $\mathbb{F}_{1/2, \kappa_2}(v)<\mathbb{F}_{1/2, \kappa_1}(v)$ throughout that interval. With $\mathbb{F}_{1/2, 2}(v)=v$, symmetry and integration by parts yield $D(\kappa)=2\bigl|\int_0^{1/2}(\mathbb{F}_{1/2,\kappa}(v)-v)\dd v\bigr|=\bigl|\mathbb{E}[|\tilde{v}-1/2|]-1/4\bigr|$ for $\tilde{v}$ drawn from $\mathbb{F}_{1/2,\kappa}$. This gives a strict decrease for $\kappa<2$ and strict increase for $\kappa>2$. Integrating the derivative of $[v(1-v)]^{\kappa/2}$ over $[0,1/2]$ gives $\mathbb{E}[|\tilde{v}-1/2|]=2^{1-\kappa}/[\kappa B(\kappa/2,\kappa/2)]$, proving the stated expression for $D(\kappa)$. As $\kappa\downarrow0$, $\mathbb{E}[\tilde{v}(1-\tilde{v})]\to0$, so symmetry forces every weak limit to equal $(\delta_0+\delta_1)/2$. As $\kappa\to\infty$, the variance tends to zero and $\tilde{v}\to1/2$ in probability. The bounded continuous function $|v-1/2|$ gives $D(\kappa)\to1/4$ at both boundaries.
\Halmos\end{proof}

\begin{proof}{Proof of Proposition~\ref{prop:population_concentrated_choice}.}
\emph{Part (i). Wasserstein ambiguity set.}

\emph{High concentration.} Put $\rho_0=(5-2\sqrt{5})/4$ and $\tau_n=t_n(1)=\sum_{i=0}^{n-1}r_n^i/[n(1+r_n^n)]$ by Theorem~\ref{thm:wass_uniform_finite}. To compare the three finite menus, we first show
\begin{align}
\tau_3&>\tau_2>\tau_1,\label{eq:population_wass_global_terminal_order}\\
\tau_n&=1/2-\sqrt{\rho/(2n)}+O(\rho)\quad(\rho\downarrow0).\label{eq:population_wass_terminal_small_radius}
\end{align}
Writing $h=r_n-1$ gives $\tau_n=1/2-h/4+O(h^2)$ and $\rho=nh^2/8+O(h^3)$ as in the proof of Theorem~\ref{thm:wass_uniform_crossing}. This gives \eqref{eq:population_wass_terminal_small_radius} and $\tau_3>\tau_2$ near zero. To exclude equality elsewhere, equate both mean prices and both expressions $[1+(n+1)r_n^n-nr_n^{n-1}]/(1+r_n^n)^2$ for $1/2-\rho$ at $n=2,3$. After clearing denominators and removing the factor $(r_3-1)^2(1+r_3^3)^4$, the resultant in $r_2$ is proportional to the polynomial with coefficients $162,1566,6093,14040,19821,17328,9109,2628,324$ in ascending powers of $r_3-1$. Positivity and continuity give $\tau_3>\tau_2$ throughout. Equation~\eqref{eq:wass_finite_root} gives $\tau_2-\tau_1=(r_2-1)(\sqrt{r_2^2+2r_2-1}-r_2)/[2(1+r_2^2)]>0$.

At high concentration $\tilde{v}\to1/2$ in probability, and symmetry gives a sale probability of $1/2$ at price $1/2$. All prices of $M_1,M_2$ are below $1/2$. Only the highest price $r_3^2/(1+r_3^3)$ of $M_3$ can reach $1/2$, at $r_3=(1+\sqrt{5})/2$ or $\rho=\rho_0$. Thus its limiting revenue is $1/[3(r_3^2-r_3+1)]$ below $\rho_0$, $1/4$ at $\rho_0$, and $\tau_3$ above it.

The mean prices for $n=2,3$ decrease strictly in $r_n>1$ by differentiation. If $r_3\leq4/3$, then $\rho\leq775/16562<17/338$, the radius at $r_2=3/2$, so $\tau_2>5/13>1/3$. If $r_3>4/3$ and $\rho\leq\rho_0$, then $\rho_0<7/50$, the radius at $r_2=2$, so $\tau_2>3/10$. The corresponding $M_3$ limits are at most $1/3$ in the first case and at most $\max\{3/13,1/4\}$ in the second. Thus $M_2$ is the best finite menu at high concentration up to and including $\rho_0$, and $M_3$ wins above $\rho_0$ by \eqref{eq:population_wass_global_terminal_order}.

We next compare LIN with the better of $M_2$ and $M_3$. Set $L=L^*(\rho)$, $H=H^*(\rho)$, $T=(L+H)/2$, and $\widetilde{T}=(1/4-L^2)/[2(H-L)]$. Since $L<1/2$, the continuous LIN payment gives high concentration limit $t_{\LIN}(1/2)=\min\{T,\widetilde{T}\}$. We use the LIN parameterization $(s,q,x,z)$ and polynomial $g$ from the proof of Theorem~\ref{thm:wass_uniform_crossing}. Write $\rho(z)$ for the inverse of the decreasing map $\rho\mapsto z$.

The sign of $1/4-\widetilde{T}$ is that of $q^2+2q-1+(1-q)[z-1/(2qz)]$ by substitution and $g=0$. Since $g(z,z-1)=2(z-1)^4(z+1)>0$, we have $q<z-1$. For $z\leq4/3$ the sign expression is below $-2/9+5/24<0$. For $z\geq3/2$, $g(3/2,3/7)=-9/49$ gives $q>3/7$, so both $q^2+2q-1$ and $2qz^2-1$ are positive.

The following endpoint comparisons are used below. At $z=4/3$, $r_3>21/10$. At $z=3/2$, $\rho>7/50$, $r_2<9/4$, and $T>1/3$. At $z=21/20$, $r_3>31/4$ and $T>4/81$. For each price ratio bound use \eqref{eq:wass_finite_root} to compare radii. Substituting $x, H,s$ as above and reducing the numerator over a positive denominator modulo $g$ gives a linear remainder $c_0+c_1q$. If $c_0c_1<0$, its sign is $-\operatorname{sgn}(c_1)\operatorname{sgn}(g(z,-c_0/c_1))$ since $g(z,0)<0$ and $q$ is the unique positive root. Otherwise its sign follows from $q>0$.

At ratios $21/10$ and $9/4$, the mean prices of $M_3$ and $M_2$ are respectively below and above $1/4$. Consequently $\widetilde{T}>1/4>\tau_3$ for $z\leq4/3$ and $\widetilde{T}<1/4<\tau_2<\tau_3$ for $z\geq3/2$. In particular $M_2$ outperforms $M_\LIN$ at high concentration for $\rho\leq\rho_0<7/50<\rho(3/2)$.

To determine when $t_{\LIN}(1/2)=\tau_3$, we show that $T-\tau_3$ and $\widetilde{T}-\tau_3$ each have exactly one zero.
For $Y=T,\widetilde{T}$, a solution of $Y=\tau_3$ requires $r=r_3>1$ to satisfy $3Y(1+r^3)-(1+r+r^2)=0$ and $(s^2-1)(1+r^3)^2+2(1+4r^3-3r^2)=0$, which are the mean-price and radius equations for $M_3$, respectively, with $s^2=2\rho$. Eliminating $r$ via the resultant of their left-hand sides with respect to $r$ gives a necessary condition for $Y=\tau_3$, since the resultant vanishes whenever both equations share a root $r$. Substituting the expressions for $x, H,L,s$ derived above and the definition of $Y$ yields a rational function of $z$ and $q$, which we reduce to lowest terms. Taking the resultant in $q$ of $g(z,q)$ and the reduced numerator gives a polynomial $P_Y(z)$ in $z$, normalized to have a positive leading coefficient. All calculations use exact rational arithmetic. Since the denominators are nonzero along the optimal LIN solution, every admissible solution of $Y=\tau_3$ satisfies $P_Y(z)=0$. We combine the root counts below with the sign comparisons to identify the actual crossings. The table gives the coefficient signs of $(1+y)^dP_Y((a+by)/(1+y))$ in ascending powers of $y$, where $d=\deg P_Y$. For $b=\infty$, use $P_Y(a+y)$. Superscripts indicate the number of consecutive coefficients with that sign.
\[
\begin{array}{cccl}
P_Y & d & (a,b) & \text{Coefficient signs} \\ \hline
P_T &42&(1,21/20)&0^2,\ {-}^{36},\ {+}^{5}\\
& &(21/20,3/2)&{+}^{28},\ {-}^{15}\\
& &(3/2,\infty)&{-}^{7},\ {+}^{36}\\
P_{\widetilde{T}}&78&(4/3,3/2)&{+}^{12},\ {-}^{67}
\end{array}
\]
For finite $b$ the coefficient of $y^k$ is $\sum_{j=0}^k\binom{d-j}{k-j}(b-a)^jP_Y^{(j)}(a)/j!$ and for $b=\infty$ it is $P_Y^{(k)}(a)/k!$.

Each row has one sign change and hence exactly one simple polynomial root by Descartes' rule. Every zero of $Y-\tau_3$ contributes at least its multiplicity to $P_Y$. Indeed, the inner resultant vanishes at $Y=\tau_3$ and is polynomial in $Y,s^2$. Along the positive root of $g$, $\tau_3$ is analytic because the radius derivative in \eqref{eq:wass_finite_root} is $6r_3(r_3-1)(2r_3^3-1)/(1+r_3^3)^3>0$. Thus the inner resultant has $Y-\tau_3$ as an analytic factor. The endpoint denominators are nonzero there, and the outer resultant multiplies the reduced numerator at both analytic roots of $g$ by a power of $1+2z^3$. Hence any actual crossing in a listed interval is simple.

The opposite signs of $\widetilde{T}-\tau_3$ at $4/3$ and $3/2$ identify the unique root in the last row as a crossing at radius $\underline{\rho}$. As $z\downarrow1$, \eqref{eq:wass_finite_root} gives $r_3^3(1/2-\rho)\to4$ and $r_3\tau_3\to1/3$, so $T\leq H\leq\sqrt{1-2\rho}=o(\tau_3)$. As $z\to\infty$, $(1-2T)/s=1/[z(1+q)]\to0$ while $(1-2\tau_3)/s\to1/\sqrt{3}$ by \eqref{eq:population_wass_terminal_small_radius}. Moreover $T>\tau_3$ at $21/20$, since the mean price at $r_3=31/4$ is below $4/81$, and at $3/2$, since $T>1/3=\tau_3(\rho_0)$. In each of the second and third rows the difference is positive at both ends, which excludes a single simple zero. Thus $T-\tau_3$ has a unique zero, with $1<z<21/20$ and radius $\overline{\rho}$. Since $\rho(z)$ decreases strictly, ${\rho_0<\rho(3/2)<\underline{\rho}<\overline{\rho}<1/2}$. Taking the minimum of $T-\tau_3$ and $\widetilde{T}-\tau_3$ now proves the high concentration rankings away from the ties.

We now resolve the two ties in limiting revenue. At $\underline{\rho}$, $\widetilde{T}=\tau_3<T$, so $L<1/2<H$ and the LIN payment equals $(v^2-L^2)/[2(H-L)]$ near $1/2$. The fourth central moment $3/[16(\kappa+1)(\kappa+3)]$ bounds the probability outside this neighborhood by $O(\kappa^{-2})$. With variance $1/[4(\kappa+1)]$, LIN revenue is $\tau_3+1/[8(H-L)(\kappa+1)]+O(\kappa^{-2})$, strictly above the upper bound $\tau_3$ for $M_3$ at large $\kappa$.

At $\overline{\rho}$, $T=\tau_3$ and $q<z-1<1/20$ gives $H<21/211<1/10$. Since $r_3>31/4$, the highest menu price satisfies $p_3^*/T=3r_3^2/(1+r_3+r_3^2)>5/2$. Thus $H<2T<p_3^*<1/2$. The shortfall from $T$ is at most $T\mathbb{F}_{1/2,\kappa}(H)$ for LIN and at least $p_3^*\mathbb{F}_{1/2,\kappa}(p_3^*)/3$ for $M_3$. For $H<c<p_3^*$ and $\kappa>2$, integrating the symmetric Beta density gives $\mathbb{F}_{1/2,\kappa}(H)/\mathbb{F}_{1/2,\kappa}(p_3^*)\leq[H/(p_3^*-c)][H(1-H)/(c(1-c))]^{\kappa/2-1}\to0$. Thus LIN wins at large $\kappa$.

\emph{Low concentration.} In both parts, all four price distributions have compact support in $(0,1)$ once the designs are fixed. Here Lemma~\ref{lem:population_beta_small_kappa} gives limiting revenues $t_j(1)/2$, so \eqref{eq:population_wass_global_terminal_order} and the sign of $T-\tau_3$ established above give the ranking for $\rho\ne\overline{\rho}$. At $\overline{\rho}$, the bounds $H<1/10$ and $p_3^*>5T/2$ imply that the lemma's first-order term favors LIN.

\emph{Part (ii). Mean ambiguity set.}
Let $x$ and $y$ denote the highest prices in $M_2$ and $M_3$, respectively. With $z$ as in Theorem~\ref{thm:mean_opt_maximin}, we have $\mu=x^2(3-2x)=y^3(4-3y)=z^2(3-z^2)/(1+z^2)$. The terminal payments of $M_1,M_2,M_3$, and $M_\LIN$ are $1-\sqrt{1-\mu}$, $(x+x^2)/2$, $(y+y^2+y^3)/3$, and $z$, respectively.

\emph{High concentration.} Let $C_j$ be the limiting revenue of $M_j$ as $\kappa\to\infty$ and $\mu_c=(1+\sqrt{13})/6$. For two independent unit-scale gamma draws of shapes $\kappa\mu$ and $\kappa(1-\mu)$, the first divided by their sum has the distribution of $\tilde{v}$. The central limit theorem and the delta method then give $\sqrt{\kappa}(\tilde{v}-\mu)\Rightarrow\mathcal{N}(0,\mu(1-\mu))$. Prices below, at, and above $\mu$ thus sell with limiting probabilities $1$, $1/2$, and $0$. Hence $C_1=t_1(1)$, and continuity gives $C_{\LIN}=t_{\LIN}(\mu)=z^3(9-z^2)/[4(1+z^2)]$. We first establish
\begin{equation}
C_{\LIN}<C_1<t_2(1)<t_3(1).
\label{eq:population_terminal_payment_order}
\end{equation}
Writing $\sqrt{1-\mu}=(1-z^2)\sqrt{1+z^2}/(1+z^2)$ and using $\sqrt{1+z^2}\leq1+z^2/2$ gives $C_1-C_{\LIN}\geq (1-z)z^2(6-3z-z^2)/[4(1+z^2)]>0$. Also $C_1=1-(1-x)\sqrt{1+2x}<1-(1-x)(1+x/2)=t_2(1)$.

For the last inequality, let $a=t_3(1)$ and choose $k\in(0,1)$ with $k+k^2=2a$. Then $k^2(3-2k)=10a-(4a+5)k$ and $10a>\mu$ since $a\geq y^3$ and $\mu<4y^3$. Direct expansion gives $(10a-\mu)^2+(10a-\mu)(4a+5)-2a(4a+5)^2=y^2(1-y)^2(180+148y+101y^2+6y^3+83y^4-32y^5)/27>0$. Since $u^2+u$ increases for $u\geq0$, this gives $(10a-\mu)/(4a+5)>k$. Hence $k^2(3-2k)>\mu=x^2(3-2x)$, so $k>x$ and $a>t_2(1)$.

The lowest price in each menu lies below $\mu$. The identities $\mu-x=x(1-x)(2x-1)$, $\mu-y^2=y^2(1-y)(3y-1)$, and $\mu-y=y(1-y)(3y^2-y-1)$ place the other prices relative to the mean. Their respective ties occur at $\mu=1/2,1/9,\mu_c$.

For $\mu\leq1/2$, $C_1/\mu=1/(1+\sqrt{1-\mu})>1/2$. The two-price menu earns $C_2=x^2/2<\mu/2$ below $1/2$ and $C_2=\mu/2$ at equality. If $\mu\leq1/9$, at most the lowest of the three prices sells with probability one, and only at $\mu=1/9$ does the middle price sell with probability one half. Thus $C_3<(1/3+1/6)\mu=\mu/2$. For $1/9<\mu\leq1/2$, $1/3<y<2/3$ and $C_3/\mu=(1+y)/[3y(4-3y)]<1/2$, since the convex quadratic $9y^2-10y+2$ is negative at both endpoints. Hence $M_1$ uniquely maximizes limiting revenue.

For $1/2<\mu\leq\mu_c$, $C_2=t_2(1)$ and $C_2/\mu=(1+x)/[2x(3-2x)]>2/3$ because $8x^2-9x+3>0$. For $1/2<\mu<\mu_c$, $C_3/\mu=(1+y)/[3y(4-3y)]<2/3$ because $(6y-1)(y-1)<0$ for $y>1/3$. At $\mu=\mu_c$, the highest price equals $y=\mu_c$ and $C_3/\mu_c=(\mu_c^2+\mu_c)/3+1/6<2/3$, since $3\mu_c^2=\mu_c+1$ and $\mu_c<7/8$. By \eqref{eq:population_terminal_payment_order}, $M_2$ wins throughout this range. For $\mu>\mu_c$, all finite prices are below $\mu$ and the same ordering gives $M_3$. All three limiting rankings are strict and persist for sufficiently large $\kappa$.

\emph{Low concentration.} Lemma~\ref{lem:population_beta_small_kappa} gives limiting revenues $\mu t_j(1)$. By \eqref{eq:population_terminal_payment_order}, it suffices to compare $a=t_3(1)$ and $z=t_{\LIN}(1)$. The map $u\mapsto u^2(3-u^2)/(1+u^2)$ increases strictly on $(0,1)$, and
\begin{equation}
a^2(3-a^2)-(1+a^2)\mu=-\frac{y^2(1-y)^2}{81}P(y),
\label{eq:population_small_kappa_polynomial}
\end{equation}
where $P(y)=y^8+6y^7-6y^6-20y^5-24y^4+42y^3+136y^2+216y-27$. Its derivative exceeds $216+40y+126y^2$ on $(0,1)$ since $96y^3+100y^4+36y^5<232y$. As $P(0)=-27$ and $P(1)=324$, it has a unique root $y_{\mathrm{s}}$. Since $y\mapsto y^3(4-3y)$ increases strictly, \eqref{eq:population_small_kappa_polynomial} implies that $t_{\LIN}(1)=t_3(1)$ holds at the unique mean $\bar{\mu}=y_{\mathrm{s}}^3(4-3y_{\mathrm{s}})$, with $a>z$ below $\bar{\mu}$ and $a<z$ above it.

At $\mu=\bar{\mu}$, $a=z$ and $P(3/25)>0$ gives $y<3/25$. Hence $H^*<2z<1/10$ and $y/z=3/(1+y+y^2)>5/2$. Lemma~\ref{lem:population_beta_small_kappa} with $T=z$ therefore gives LIN strictly higher revenue for all sufficiently small positive $\kappa$. Away from the tie, each strict limiting gap persists by convergence.
\Halmos\end{proof}

\subsection{Proofs for Section~\ref{subsec:revenue_stability}}
\label{ec:proofs_revenue_stability}

\begin{proof}{Proof of Proposition~\ref{prop:revenue_transport_sensitivity}.}
By \eqref{eq:wass_left_limit_s3}, at radius $\eta>0$ the worst-case revenue equals $\mathbb{E}_{\mathbb{F}_\eta}[t_-]$ for some feasible $\mathbb{F}_\eta$. As $\eta\downarrow0$, $\mathbb{F}_\eta$  converges in distribution to $ \mathbb{F}_0$. Lower semicontinuity of $t_-$ gives $\liminf_{\eta\downarrow0}\mathbb{E}_{\mathbb{F}_\eta}[t_-]\geq\mathbb{E}_{\mathbb{F}_0}[t_-]$, while feasibility of $\mathbb{F}_0$ gives the reverse upper bound. The limiting loss is $\mathbb{E}_{\mathbb{F}_0}[t-t_-]=\sum_i p_ix_i \Pr_{\mathbb{F}_0}(\tilde{v}=p_i)$, including any price at one.

Under the density assumptions, write $A=\sum_i f_0(p_i)(p_i x_i)^2>0$ and $D(\lambda)=\mathbb{E}_{\mathbb{F}_0}[t(\tilde{v})-h_{M,\lambda}(\tilde{v})]$. By \eqref{eq:wass_general_fixed_dual}, $\Delta_M(\mathbb{F}_0,\eta)=\inf_{\lambda\geq0}[\lambda\eta+D(\lambda)]$. For large $\lambda$, the intervals $[p_i,p_i+p_i x_i/\lambda]$ are disjoint, below one, and within the density neighborhoods. If there are at least two prices, choose $\lambda$ so that $\lambda$ times the smallest gap between consecutive prices exceeds $t(1)$. This rules out crossing multiple jumps. Thus \eqref{eq:wass_menu_envelope_s3} gives $D(\lambda)=\sum_i\int_0^{p_i x_i/\lambda}(p_i x_i-\lambda v)f_0(p_i+v)\dd v=A/(2\lambda)+O(\lambda^{-2})$ by local Lipschitz continuity.

Taking $\lambda=\sqrt{A/(2\eta)}$ bounds the loss above by $\sqrt{2A\eta}+O(\eta)$. The continuous dual objective tends to infinity as $\lambda\to\infty$ for fixed $\eta>0$. Since $D$ is nonincreasing and $D(\lambda)\geq A/(4\lambda)$ for large $\lambda$, every minimizer diverges as $\eta\downarrow0$ and the upper bound gives $\lambda^{-2}=O(\eta)$ at the minimum. The expansion and $\lambda\eta+A/(2\lambda)\geq\sqrt{2A\eta}$ now give \eqref{eq:revenue_transport_sqrt}.

For a $K$-Lipschitz payment, coupling gives $|\mathbb{E}_{\mathbb{F}}[t]-\mathbb{E}_{\mathbb{F}_0}[t]|\leq Kd(\mathbb{F},\mathbb{F}_0)$. Feasibility of $\mathbb{F}_0$ yields $0\leq\Delta_M\leq K\eta$. For price density $f$, $t'(v)=vf(v)$ almost everywhere. Substituting the respective densities gives the LIN constant $H/(H-L)$ and the OPT constants $1/\ln(1/\theta)$ and $1/\ln(w^*/u^*)$ under the mean and uniform-reference Wasserstein ambiguity sets, respectively.
\Halmos\end{proof}

\begin{proof}{Proof of Proposition~\ref{prop:mean_estimation_atoms}.}
\emph{Part (i).}
At design mean $u\in(0,1)$, differentiating the lowest price equation in Proposition~\ref{prop:mean_finite_benchmark} gives $\diff u/\diff p_1=(n+1)(1-p_1^{1/n})>0$. Thus each $p_i(u)=p_1(u)^{(n+1-i)/n}$ has a positive continuous derivative, bounded on every compact subinterval of $(0,1)$. As $u\uparrow\mu$, the purchase events decrease to $\{\tilde{v}\geq p_i(\mu)\}$. As $u\downarrow\mu$ from above, they increase to $\{\tilde{v}>p_i(\mu)\}$. Summing over prices gives the two one-sided limits.

\emph{Part (ii).}
By the strong law and (i), $\Rev_n(\widehat{\mu}_N)-\Rev_n(\mu)=-A_n(\mu)\mathbf{1}_{\{\widehat{\mu}_N>\mu\}}+o(1)$ almost surely. If the variance is positive, the central limit theorem gives $\Pr(\widehat{\mu}_N>\mu)\to1/2$. The stated mixture limit follows, and boundedness of the revenue error gives convergence of its expectation.

\emph{Part (iii).}
For each $v$, the LIN and OPT payments are bounded by one and continuous in the design mean at $\mu$, by continuity of the distinct LIN endpoints and of $t_{\OPT}(v)=(v-\theta(u))_+/\ln(1/\theta(u))$. The strong law and dominated convergence along almost every sample path give the result for both formats.

For a finite menu, $A_n(\mu)=0$ implies continuity of $\Rev_n$ at $\mu$ by (i), so the strong law gives almost sure revenue convergence. If the variance is zero, $\widehat{\mu}_N=\mu$ almost surely for every $N$, so $\Rev_n(\widehat{\mu}_N)=\Rev_n(\mu)$ almost surely. Conversely, if the variance is positive and $A_n(\mu)>0$, the nondegenerate limit in (ii) rules out convergence of the revenue error to zero in probability and hence almost surely.
\Halmos\end{proof}

\begin{proof}{Proof of Proposition~\ref{prop:mean_one_sided_buffer}.}
Hoeffding's inequality \citep{hoeffding1963probability} gives $\Pr(|\widehat{\mu}_N-\mu|>b_N)\leq 6\alpha/(\pi^2N^2)$. These bounds sum to $\alpha$. Hence $(\mu-2b_N)_+\leq\underline{\mu}_N\leq\mu$ simultaneously for all $N$ with probability at least $1-\alpha$ by the union bound, and eventually almost surely by Borel--Cantelli. Since $b_N\to0$, the latter and the left continuity in Proposition~\ref{prop:mean_estimation_atoms}(i) give almost sure revenue convergence.

For $u\leq\mu$, applying \eqref{eq:price_rounding_s3} to $p_i(u)\leq p_i(\mu)$ and averaging bounds the revenue shortfall by $\sum_i[p_i(\mu)-p_i(u)]/n$. On the simultaneous event, take $u=\underline{\mu}_N$ and use monotonicity of each $p_i$ to obtain the stated bound. Local boundedness of the price derivatives gives a bound of order $O(b_N)=O(\sqrt{\ln N/N})$ for fixed $n,\mu,\alpha$. The mean lower bound equivalence in Section~\ref{sec:mean} gives $\Rev_n(u)\geq R_n(u)$ for $0<u\leq\mu$. At $u=0$ both revenues vanish under the endpoint convention.
\Halmos\end{proof}

\section{Computational Methods and Additional Numerical and Empirical Results}
\label{ec:computational_methods}

\subsection{Evaluation of Fixed Mechanisms}
\label{ec:empirical_mechanism_evaluation}

In fold $f$, $\widehat{\mathbb{G}}=\widehat{\mathbb{G}}_{-f}=\sum_{i=1}^{n_{-f}}\omega_i\delta_{\hat{v}_i}$ assigns respondent frequency weights $\omega_i>0$ summing to one to the distinct normalized training bids $0\leq \hat{v}_1<\cdots<\hat{v}_{n_{-f}}\leq1$. We use unrounded prices, count sales at $\tilde{v}\geq \tilde{p}$, and multiply normalized revenues and absolute gaps by $\bar{v}$ to obtain GHS. 

For $\rho>0$ we evaluate finite menus, including LIN with $L=H$, by the transport LP in \eqref{eq:wass_menu_envelope_s3}--\eqref{eq:wass_menu_dual_s3}. At $0<p\leq\hat{v}_i$, the dual uses the limiting payment $t(p^-)$. Rejecting $p$ requires moving strictly below it at cost greater than $\hat{v}_i-p$, even when $\hat{v}_i=p$ and staying pays $t(p)$. For the interior OPT rule in Section~\ref{ec:continuous_price_optimization}, piecewise linearity makes it sufficient to check the payment breakpoints at or below $\hat{v}_i$ and the option to stay.

For $L<H$, the empirical dual in \eqref{eq:wass_general_uniform_value_s3} is concave and piecewise quadratic in $s=\lambda(H-L)\in[0,H]$. By \eqref{eq:wass_general_uniform_envelope_s3}, its breakpoints are among $0,L,H$, the bids in $(L,H]$, and one switch for each $\hat{v}_i>H$. For such a bid, compute $b_i=(H^2-L^2)/[2(\hat{v}_i-L)]$. Include $b_i$ if $b_i\leq L$ and $H^2/(\hat{v}_i+\sqrt{\hat{v}_i^2-H^2})$ otherwise. Checking these points and the stationary points within the pieces solves the dual. A dual value bounds the guarantee from below. For an upper bound, choose two maps among the envelope minimizers and the identity. If their costs satisfy $c_1>\rho\geq c_2$, choosing the first with probability $(\rho-c_2)/(c_1-c_2)$ and the second otherwise, independently of the bid, gives a feasible plan of cost $\rho$.

\subsection{Optimization over Continuous Prices}
\label{ec:continuous_price_optimization}

\paragraph{Finite menus.}
\label{subsec:empirical_menu_computation}
For $M_n$ ($n=2,3$) at $\rho>0$, we jointly optimize ordered prices $0\leq p_1\leq\cdots\leq p_n\leq1$ and weights $x_j$. Partition $[0,1]$ at the positive bids and at one into $\{0\}$ and cells $(a,b]$, so the cell containing $p_j$ determines which bids satisfy $p_j\leq \hat{v}_i$. The resulting problem maximizes $\sum_i\omega_i y_i-\lambda\rho$ subject to the probability simplex and the bounds
$0\leq y_i\leq\sum_{j:p_j\leq \hat{v}_i}p_jx_j$ and $y_i\leq\sum_{k<j}p_kx_k+\lambda(\hat{v}_i-p_j)$, 
where the second bound applies to each $0<p_j\leq \hat{v}_i$. At tied prices the first index gives the left limit. We impose $y_i\leq \hat{v}_i$ and $0\leq\lambda\leq\max_p p\widehat{\mathbb{G}}([p,1])/\rho$ since larger multipliers give negative objectives. Closing the cells and applying McCormick envelopes to $p_jx_j$ and $\lambda p_j$ give LP upper bounds. We branch on prices, weights, or the multiplier. We obtain candidate menus by continuous search and by solving LPs that optimize the weights for fixed prices. We reevaluate each candidate at its actual prices. For $M_1$, we check the continuous maximizers of the empirical transport regimes.

\paragraph{Uniform random pricing.}
\label{subsec:wass_endpoint_bounds_s3}
For $\rho>0$, let $m=\max_i \hat{v}_i$. The guarantee is zero if $\sum_i\omega_i(\hat{v}_i-L)_+\leq\rho$, in particular when $L\geq m$. Indeed, sending each $\hat{v}_i$ to $\min\{\hat{v}_i,L\}$ costs at most $\rho$ and gives zero payment for $L<H$. For $L=H$, the same map makes $t_-$ vanish, so \eqref{eq:wass_left_limit_s3} gives a zero infimum. Truncating transport destinations at $m$ weakly reduces both cost and payment. For $L<m<H$, replacing $H$ by $m$ multiplies payments on $[0,m]$ by $(H-L)/(m-L)>1$. Thus we may restrict the search to $H\leq m$. 
For any reference $\mathbb{G}$, write $J(L,H)$ for the guarantee of $M_{L,H}$ under $\mathcal{F}(\mathbb{G},\rho)$. In an endpoint rectangle $\mathcal{B}=[L_0,L_1]\times[H_0,H_1]$ intersecting $L\leq H$, set $H_b=\max\{H_0,L_0\}$ and let $u_b\geq J(L_0,H_b)$. Every feasible $(L,H)\in\mathcal{B}$ satisfies
\begin{equation}
J(L,H)\leq u_b+\frac{1}{2}(L_1-L_0+H_1-H_b).
\label{eq:wass_endpoint_box_s3}
\end{equation}
Couple the prices by the same uniform quantile. The draw on $[L_0,H_b]$ is weakly lower, so \eqref{eq:price_rounding_s3} bounds the expected payment gain at each valuation by $(L-L_0+H-H_b)/2$. Taking infima gives \eqref{eq:wass_endpoint_box_s3}. For $\widehat{\mathbb{G}}$ we initialize by continuous search, subdivide rectangles, and evaluate $u_b$ by the posted price method if $H_b=L_0$ and the fixed-interval method otherwise.

\paragraph{Optimal robust screening.}
Set $\hat{v}_0=0$, $S_i=\widehat{\mathbb{G}}([\hat{v}_i,1])$, and $\ell_i(\pi)=\max\{\hat{v}_{i-1},\pi/S_i\}$. For $0<\rho<\widehat{\mu}_{-f}$, Theorem~4 and Proposition~6 of \citet{chen2024screening} give $R_{\OPT}(\widehat{\mathbb{G}},\rho)=\pi^*$, the unique root between zero and the empirical monopoly revenue of 
$\rho=\sum_{i:\ell_i(\pi)<\hat{v}_i}[S_i(\hat{v}_i-\ell_i(\pi))-\pi\ln(\hat{v}_i/\ell_i(\pi))]$. 
For $0<\pi<\max_i S_i\hat{v}_i$, set $C(\pi)=\sum_{i:\ell_i(\pi)<\hat{v}_i}\ln(\hat{v}_i/\ell_i(\pi))>0$. The price density $1/[C(\pi)p]$ on the active intervals $[\ell_i(\pi),\hat{v}_i]$ yields the payment $t_\pi(v)=C(\pi)^{-1}\sum_i[\min\{v,\hat{v}_i\}-\ell_i(\pi)]_+$. At the root, $t_{\pi^*}=t_{\OPT}$. At each interior iterate $\pi$, the rule guarantees at least $\sum_i\omega_i t_\pi(\hat{v}_i)-\rho/C(\pi)$ because $t_\pi$ is $1/C(\pi)$-Lipschitz. The right endpoint of the bisection bracket bounds $R_{\OPT}(\widehat{\mathbb{G}},\rho)$ from above.

Both searches cap every region by the OPT upper bound and prune by value only when that bound is at most the best feasible value plus the tolerance. Regions with failed solves remain unresolved, and the global bound covers both active regions and those pruned within tolerance. Numerical tolerances and validation results are reported in Section~\ref{ec:ghana_results}.

\subsection{Population Revenue Gains Relative to LIN}
\label{ec:population_revenue_comparisons}

\begin{figure}[htbp]
  \vspace{-0.1in}
\FIGURE
{\begin{minipage}{\linewidth}
\centering
\figurepanel{~One Price Versus LIN}{fig:mean_gap_one_price}
{\includegraphics[width=0.32\linewidth]{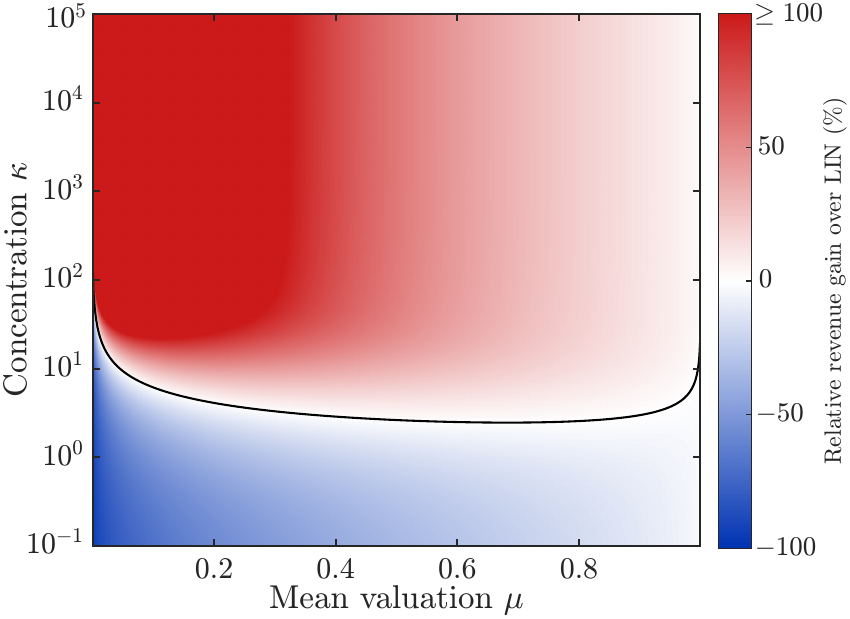}}\hfill
\figurepanel{~Two Prices Versus LIN}{fig:mean_gap_two_prices}
{\includegraphics[width=0.32\linewidth]{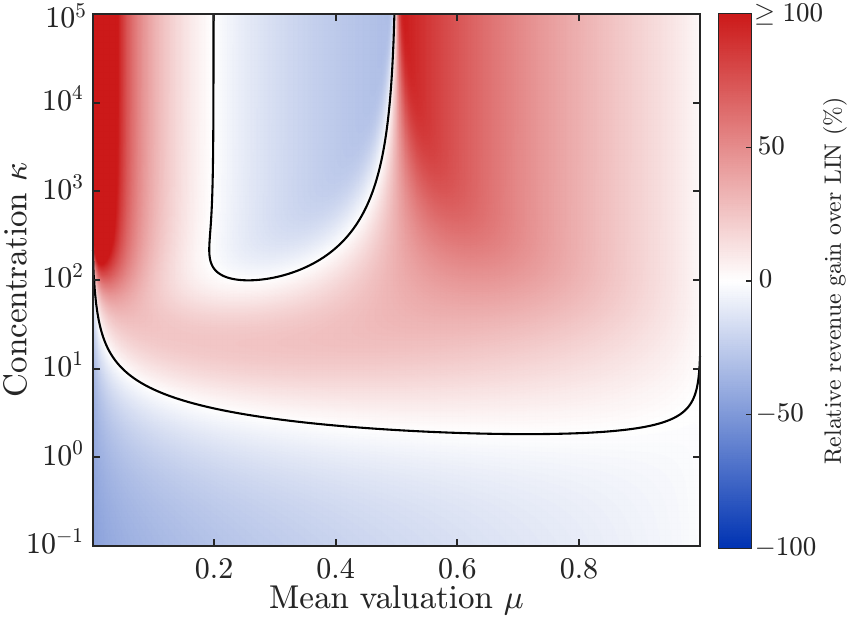}}\hfill
\figurepanel{~Three Prices Versus LIN}{fig:mean_gap_three_prices}
{\includegraphics[width=0.32\linewidth]{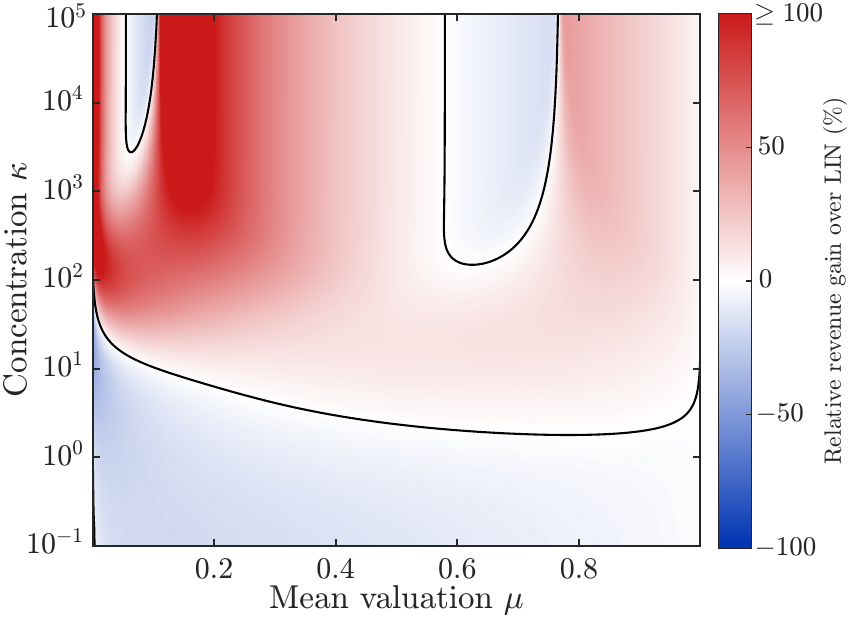}}
\end{minipage}}
{Population Revenue Gains over LIN under the Mean Ambiguity Set\label{fig:population_mean_gap}}
{Colors show percentage gains over LIN. Red favors the finite menu and blue favors LIN. Solid contours mark equal revenues. Gains of $100\%$ or more share the top color.}
\vspace{-0.1in}
\end{figure}

\begin{figure}[htbp]
  \vspace{-0.1in}
\FIGURE
{\begin{minipage}{\linewidth}
\centering
\figurepanel{~One Price Versus LIN}{fig:wass_gap_one_price}
{\includegraphics[width=0.32\linewidth]{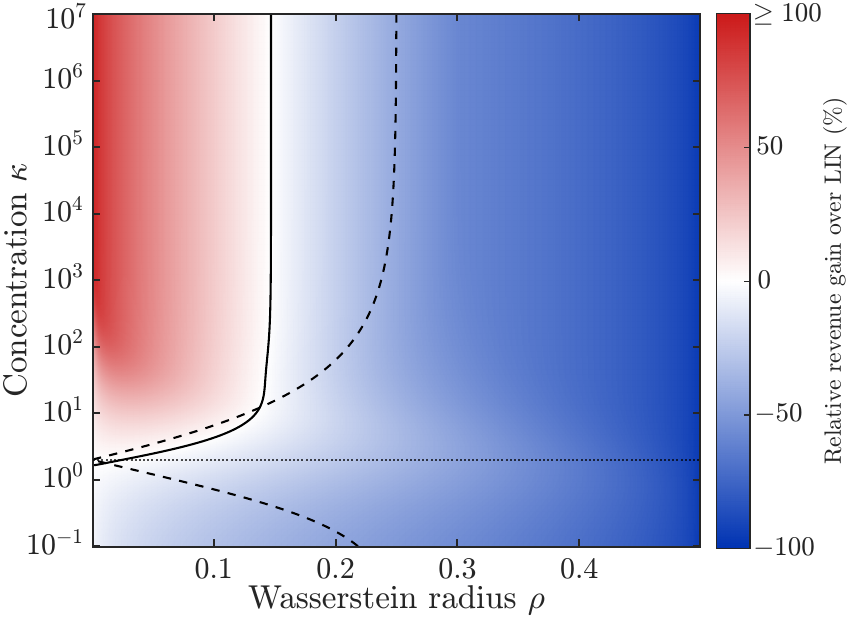}}\hfill
\figurepanel{~Two Prices Versus LIN}{fig:wass_gap_two_prices}
{\includegraphics[width=0.32\linewidth]{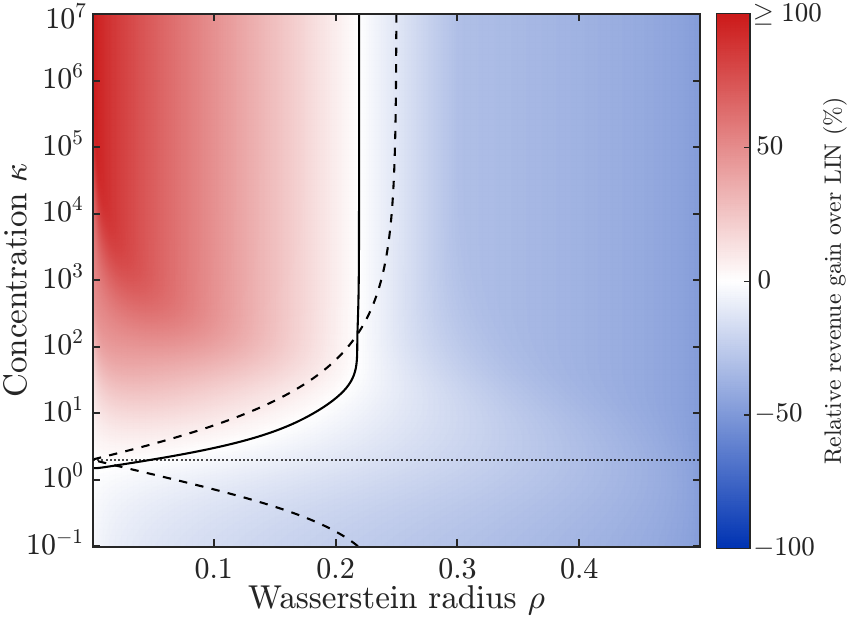}}\hfill
\figurepanel{~Three Prices Versus LIN}{fig:wass_gap_three_prices}
{\includegraphics[width=0.32\linewidth]{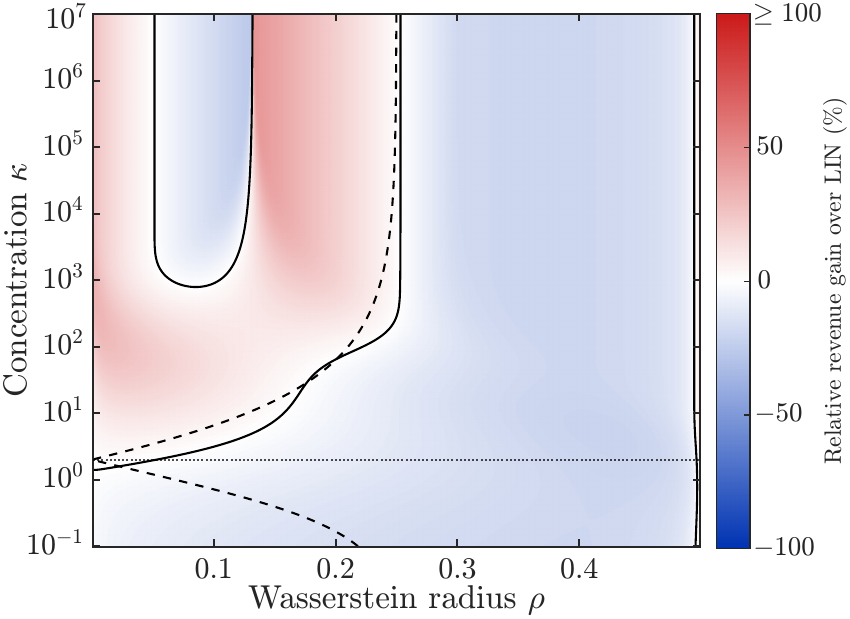}}
\end{minipage}}
{Population Revenue Gains over LIN under the Wasserstein Ambiguity Set\label{fig:population_wass_gap}}
{Colors and solid contours are as in Figure~\ref{fig:population_mean_gap}. Dashed curves mark $D(\kappa)=\rho$, with membership in the ambiguity set on or to their right. Dotted lines mark $\kappa=2$.}
\vspace{-0.2in}
\end{figure}

Figures~\ref{fig:population_mean_gap} and \ref{fig:population_wass_gap} supplement Figure~\ref{fig:population_format_choice} with the percentage gain in population revenue $100[\Rev(M_n,\mathbb{F})-\Rev(M_{\LIN},\mathbb{F})]/\Rev(M_{\LIN},\mathbb{F})$, $n=1,2,3$. Mechanisms remain fixed at each design mean or radius as the concentration of $\mathbb{F}$ varies.
 Near the upper radius boundary, the highest-revenue format can switch from $M_3$ to LIN and back as concentration rises (Figure~\ref{fig:population_format_choice}\subref{fig:population_choice_wass}). At $\rho=0.495$, all $\mathbb{F}_{1/2,\kappa}$ lie in the ambiguity set, and $M_3$'s gains over LIN are $1.24\%$, $-3.35\%$, and $1.53\%$ at $\kappa=0.01,2,1000$, respectively.

\subsection{Revenue Stability under Mean Estimation}
\label{ec:mean_estimation_experiments}

In Figure~\ref{fig:mean_buffer_comparison}\subref{fig:mean_buffer_continuous}, the adjusted and unadjusted menus share training samples drawn independently of those in Figure~\ref{fig:mean_stability_comparison}. Under $\mathbb{F}_{\mathrm{disc}}$, each draw is distributed as $1/10$ plus $2/5$ times a $\operatorname{Binomial}(2,1/2)$ variable. If $\tilde{k}$ is binomial with parameters $2N$ and $1/2$, then $\widehat{\mu}_N$ has the distribution of $1/2+2(\tilde{k}-N)/(5N)$, giving exact expectations and quartiles for Figure~\ref{fig:mean_buffer_comparison}\subref{fig:mean_buffer_discrete}. For each fitted rule we integrate its payment under $\mathbb{F}_{\mathrm{cont}}$ or sum over the three atoms of $\mathbb{F}_{\mathrm{disc}}$.

Under $\mathbb{F}_{\mathrm{disc}}$, the two equiprobable prices $1/4$ and $1/2$ each sell with probability $3/4$ at the true mean. The middle atom at the higher price gives $A_2(1/2)=(1/2)^3=1/8$. By Proposition~\ref{prop:mean_estimation_atoms}(i), $\lim_{u\uparrow1/2}\Rev_2(u)=\Rev_2(1/2)=9/32$ and $\lim_{u\downarrow1/2}\Rev_2(u)=5/32$. By binomial symmetry and $\Pr(\tilde{k}=N)=\binom{2N}{N}4^{-N}\to0$, the two limiting branches have equal probabilities, giving limiting expected revenue $7/32$. The price $1-1/\sqrt{2}$ of $M_1$ and the prices $(p_3^*)^3,(p_3^*)^2,p_3^*$ of $M_3$, with $3/5<p_3^*<7/10$, avoid all three atoms, so $A_1(1/2)=A_3(1/2)=0$. By Proposition~\ref{prop:mean_estimation_atoms}(iii), $M_2$ is the only one of the five formats for which revenue consistency fails. For LIN at mean $1/2$, Theorem~\ref{thm:mean_opt_maximin} gives $x=z^2=2/(5+\sqrt{17})\in(1/5,2/9)$ and $1/10<L^*<1/2<H^*<9/10$. Weighting the payments at the two upper atoms by $1/2$ and $1/4$ gives $32r=\sqrt{x}(13+6x)$, where $r=\Rev_{\LIN}(1/2)$. Since~$2x^2=5x-1$, $25<(32r)^2=766x-123<49$, hence $5/32<r<7/32$. By continuity of $\Rev_{\LIN}$, $\Rev_2(u)>\Rev_{\LIN}(u)$ for design means $u$ near $1/2$ exactly when $u\leq1/2$. Consistency of $\widehat{\mu}_N$ and binomial symmetry then give $\Pr(\Rev_2(\widehat{\mu}_N)>\Rev_{\LIN}(\widehat{\mu}_N))\to1/2$.

\subsection{Ghana Diagnostics and Sensitivity Analysis}
\label{ec:ghana_results}

Table~\ref{tab:ghana_fold_diagnostics} reports relative mean gaps of $6\%$--$14\%$. The tests do not reject equal training and test means in any fold at the $5\%$ level.

\begin{table}[!htb]
\TABLE
{Training and Test Bids by Fold\label{tab:ghana_fold_diagnostics}}
{%
\begin{tabular}{@{}ccccccccc@{}}
\hline\up
 & \multicolumn{2}{c}{Respondents} & \multicolumn{2}{c}{Mean bid} & & & & \down\\
\cline{2-3}\cline{4-5}\up
Fold & Train & Test & Train & Test & Relative gap (\%) & $p$-value & Distance & $\xi_f^c$ \down\\
\hline\up
1 & 489 & 118 & 3.122 & 2.757 & 12 & 0.149 & 0.416 & 0.133 \\
2 & 469 & 138 & 2.958 & 3.368 & 14 & 0.205 & 0.416 & 0.141 \\
3 & 504 & 103 & 2.999 & 3.306 & 10 & 0.372 & 0.336 & 0.112 \\
4 & 481 & 126 & 3.088 & 2.908 &  6 & 0.551 & 0.312 & 0.101 \\
5 & 485 & 122 & 3.087 & 2.909 &  6 & 0.550 & 0.231 & 0.075 \down\\
\hline
\end{tabular}%
}
{Note. Mean bids and Wasserstein distances are in GHS. For normalized test bids in fold $f$, let $\widehat{\mu}_f$ and $\widehat{\mathbb{G}}_f$ denote the mean and empirical distribution. Relative gaps are $100|\widehat{\mu}_f-\widehat{\mu}_{-f}|/\widehat{\mu}_{-f}$, rounded to integers. For each fold, we regress bids on an intercept and an indicator for membership in the test fold. We report the two-sided $p$-value for the null hypothesis that the indicator's coefficient is zero, using standard errors clustered by compound. Distance is $\bar{v}\,d(\widehat{\mathbb{G}}_f,\widehat{\mathbb{G}}_{-f})$, and $\xi_f^c=d(\widehat{\mathbb{G}}_f,\widehat{\mathbb{G}}_{-f})/\widehat{\mu}_{-f}$.}
\end{table}

Table~\ref{tab:ghana_support_sensitivity} varies $\bar{v}$, holding raw bids and folds fixed and refitting each rule to the renormalized training mean. The two drops in $M_2$'s cross-fitted OOS revenue estimate occur as its higher price rises above GHS~5, losing bids of 5. This happens in three folds as $\bar{v}$ rises from 20 to 20.5 and in the other two from 21 to 21.5.

\begin{table}[!htb]
\TABLE
{Sensitivity of Cross-Fitted OOS Revenue Estimates to the Upper Support Bound under the Mean Ambiguity Set\label{tab:ghana_support_sensitivity}}
{%
\begin{tabular}{@{}c@{\qquad}c@{\qquad}c@{\qquad}c@{\qquad}c@{\qquad}c@{}}
\hline\up
$\bar{v}$ & $M_1$ & $M_2$ & $M_3$ & LIN & OPT \down\\
\hline\up
19.0 & 1.169 & 0.946 & 0.798 & 0.753 & 0.717 \\
19.5 & 1.167 & 0.951 & 0.801 & 0.745 & 0.711 \\
20.0 & 1.166 & 0.955 & 0.803 & 0.738 & 0.705 \\
20.5 & 1.165 & 0.847 & 0.806 & 0.732 & 0.700 \\
21.0 & 1.164 & 0.850 & 0.809 & 0.725 & 0.695 \\
21.5 & 1.163 & 0.762 & 0.812 & 0.719 & 0.690 \\
22.0 & 1.161 & 0.764 & 0.810 & 0.713 & 0.686 \down\\
\hline
\end{tabular}%
}
{Note. The upper support bound is in GHS, and revenues are in GHS per respondent.}
\end{table}

For Table~\ref{tab:ghana_oos_mean_revenue}, we follow the within-split resampling idea of \citet{cattaneo2022average}. Each of 2,000 bootstrap replications resamples the original number of compounds with replacement within each fixed fold, retaining all respondents per draw. On the same resample for all formats, we refit rules to the training means and compute the cross-fitted OOS revenue estimate as in Section~\ref{subsec:empirical_oos_data}, replacing $N$ with the replication's total respondent count. The reported standard deviations and quantiles describe variability conditional on the fixed folds and do not establish confidence interval coverage for refitted rules.

\paragraph{Numerical accuracy and validation.}
For each returned rule $\widehat{M}$ in class $j$, the bounding constructions yield $\ell\leq\inf_{\mathbb{F}\in\mathcal{F}}\Rev(\widehat{M},\mathbb{F})\leq R_j(\mathcal{F})\leq u$ in exact arithmetic. We require the absolute gap in GHS to satisfy $\bar{v}(u-\ell)\leq0.001$ and, when $\ell>0$, the relative gap to satisfy $(u-\ell)/\ell\leq0.05$. We correct LP upper bounds for dual residuals over bounded variables, add numerical allowances, and check bound consistency using floating point arithmetic. % without verified interval arithmetic.

All five formats meet both tolerances in all 45 fold--radius combinations in Figure~\ref{fig:s7_ghana_relative_radius}. Independent evaluations using the transport LP for $M_2,M_3$ and the fixed-interval method for nondegenerate LIN (Section~\ref{ec:empirical_mechanism_evaluation}) give fixed-rule evaluation widths below GHS~$1.15\times10^{-10}$. At every radius, after weighting by $|\mathcal{I}_f|/N$, LIN's lower bound exceeds the upper bounds for $M_1,M_2,M_3$. Panel~\subref{fig:ghana_radius_oos} evaluates the selected rules because training optimality bounds do not control OOS revenue differences among nearly optimal rules under discrete references.

\section{Pricing on a Common Price Grid}
\label{ec:common_price_grid}

\subsection{Grid Mechanisms and Approximation Bounds}
\label{ec:grid_mechanisms_bounds}

 On $\mathcal{G}=\{0=p_0<\cdots<p_K=1\}$, $\mathcal{M}_{n,\mathcal{G}}$ allows arbitrary weights on at most $n$ prices and $\mathcal{M}_{\OPT,\mathcal{G}}$ allows any grid distribution. Unlike LIN with $L<H$, $\mathcal{M}_{\UNIF,\mathcal{G}}$ draws uniformly from a consecutive grid block, possibly a singleton. Nature may move bids anywhere in $[0,1]$ within budget.

Let $h$ be the maximum spacing of $\mathcal{G}$, and let $M_h$ round every price of $M$ down to the largest grid price not exceeding it. By \eqref{eq:price_rounding_s3}, for any nonempty ambiguity set $\mathcal{F}$ on $[0,1]$,
\begin{equation}
\inf_{\mathbb{F}\in\mathcal{F}}\Rev(M_h,\mathbb{F})\geq\inf_{\mathbb{F}\in\mathcal{F}}\Rev(M,\mathbb{F})-h.
\label{eq:implemented_price_rounding}
\end{equation}
 Rounding cannot increase menu size,
so finite menus and OPT lose at most $h$ in guarantee, even with atoms. \citet[Proposition~6]{chen2026menu} establishes the same bound for finite menus under Wasserstein ambiguity sets.

 For the next two propositions, take $\mathbb{G}=\mathbb{U}$ and $0<\rho<1/2$. Let $R_{n,\mathcal{G}}$ denote the maximum guarantee in $\mathcal{M}_{n,\mathcal{G}}$.

\begin{proposition}[Menu Size for a Common Revenue Guarantee]
\label{prop:wass_grid_target_counts}
Fix $0<x<R_{\OPT}$, and let $n$ be the smallest integer with $R_n\geq x$. The grid minimum is the smallest $k\geq1$ for which there exist prices $0<s_1<\cdots<s_k\leq1$ in $\mathcal{G}$ satisfying
\begin{equation}
\sum_{i=1}^k\int_{s_i}^{s_{i+1}}\left(1-v-\frac{x}{s_i}\right)_+\dd v\geq\rho,
\label{eq:wass_grid_target}
\end{equation}
where $s_{k+1}=1$. If no such prices exist, the grid cannot guarantee $x$.

If $x<R_n$ and $h\leq R_n-x$, the grid minimum is $n$. If $x=R_n$ and $h\leq R_{n+1}-R_n$, it is $n$ when the grid contains all $n$ optimal prices from Theorem~\ref{thm:wass_uniform_finite}, and $n+1$ otherwise.
\end{proposition}

With a uniform reference distribution, the grid feasibility criterion in \citet[Proposition~1 and Section~5.2]{chen2026menu} reduces to \eqref{eq:wass_grid_target}. For $x=R_{\LIN}(\rho)-\varepsilon>0$, the unrestricted minimum is $n_\varepsilon(\rho)$ from Section~\ref{subsec:menu_size_requirements}.

\begin{proof}{Proof.}
Fix positive grid prices $s_1<\cdots<s_k$, with $s_{k+1}=1$. For lengths $0\leq d_i\leq s_{i+1}-s_i$, not all zero, set $\lambda=(\sum_i d_i/s_i)^{-1}$ and assign probability $\lambda d_i/s_i$ to each price $s_i$ with $d_i>0$. By the construction following \eqref{eq:wass_menu_segments_s3}, the dual evaluated at this $\lambda$ gives the lower bound $\lambda[\sum_{i=1}^k\int_{s_i}^{s_i+d_i}(1-v)\dd v-\rho]$ on the menu's worst-case revenue.
If \eqref{eq:wass_grid_target} holds, choose $d_i=\min\{s_{i+1}-s_i,(1-s_i-x/s_i)_+\}$. The lengths are not all zero since $\rho>0$. The sum of the integrals of $1-v-x/s_i$ over these segments equals the left side of \eqref{eq:wass_grid_target}, so $\lambda\sum_i d_i/s_i=1$ makes the lower bound at least $x$.

If \eqref{eq:wass_grid_target} fails, continuity in the target gives $0<y<x$ for which it still fails. Take the CDF equal to $v$ below $s_1$, to $\max\{v,1-y/s_i\}$ on $[s_i,s_{i+1})$, and to one at $1$. This is a valid CDF since the thresholds $1-y/s_i$ increase with $i$. Its Wasserstein distance from $\mathbb{U}$ equals the left side of \eqref{eq:wass_grid_target} at $y$ and is strictly below $\rho$. Shift valuations down by a positive amount smaller than the remaining transport budget, truncating at zero. The shifted distribution remains feasible. A purchase at $s_i$ now requires an original valuation strictly above $s_i$, whose probability is at most $y/s_i$. Every mixture on these prices therefore earns at most $y<x$. Any menu guaranteeing $x>0$ uses a positive price. Moving any mass at zero to that price neither lowers payments nor increases menu size. This proves the criterion.

Proposition~\ref{prop:wass_revenue_losses}(i) ensures that $n$ is finite. By \eqref{eq:implemented_price_rounding}, rounding an optimal $j$-price menu down to $\mathcal{G}$ gives $R_{j,\mathcal{G}}\geq R_j-h$. Taking $j=n$ or $j=n+1$ gives the stated upper counts, and class inclusion excludes fewer than $n$ prices. At $x=R_n$, uniqueness in Theorem~\ref{thm:wass_uniform_finite} implies that $n$ grid prices attain the target exactly when the grid contains all its optimal prices.
\Halmos\end{proof}

\begin{proposition}[Revenue Loss at a Fixed Menu Size]
\label{prop:wass_grid_fixed_size_loss}
For fixed $n$ and $\rho$, $R_n-R_{n,\mathcal{G}}=O(h^2)$ as $h\downarrow0$, with an implied constant that may depend on $n,\rho$. For $n=1$, every grid $\mathcal{G}$ satisfies
$R_1-R_{1,\mathcal{G}}=\min_{p\in\mathcal{G}}(p-p_1^*)^2$, where $p_1^*=(1-\sqrt{2\rho})/2$.
\end{proposition}

\begin{proof}{Proof.}
For a single price $p>0$, \eqref{eq:wass_grid_target} gives the guarantee $p(1-p-\sqrt{2\rho})_+=[(p_1^*)^2-(p-p_1^*)^2]_+$, which also holds at $p=0$. Since $0\in\mathcal{G}$, $\min_{p\in\mathcal{G}}(p-p_1^*)^2\leq(p_1^*)^2=R_1$, giving the stated loss.

Let $p_1^*<\cdots<p_n^*$ be the optimal prices from Theorem~\ref{thm:wass_uniform_finite} and fix $b=1-p_1^*>p_n^*$. For nearby ordered prices $0<s_1<\cdots<s_n<b$, use $d_i=s_{i+1}-s_i$ for $i<n$ and $d_n=b-s_n$ in the preceding construction. The resulting menu guarantees
$[\int_{s_1}^b(1-v)\dd v-\rho]/[\sum_{i=1}^{n-1}(s_{i+1}/s_i-1)+b/s_n-1]$. 
At the optimal prices the denominator is $n(r_n-1)$, and the expression equals $R_n$ by Theorem~\ref{thm:wass_uniform_finite}. This smooth lower bound cannot exceed $R_n$, so its gradient vanishes at this interior maximizer. For sufficiently small $h$, the nearest grid prices remain positive, distinct, and below $b$, and each differs from its optimum by at most $h/2$. Taylor's theorem then gives $R_{n,\mathcal{G}}\geq R_n-O(h^2)$, while class inclusion gives $R_{n,\mathcal{G}}\leq R_n$.
\Halmos\end{proof}

\subsection{Optimization Models and Computation}
\label{ec:grid_optimization_computation}

For fold $f$ and radius $\rho=\rho_{-f}(\xi)=\xi\widehat{\mu}_{-f}$, write $\mathcal{F}$ for the training ambiguity set $\mathcal{F}(\widehat{\mathbb{G}}_{-f},\rho)$. The maximum guarantee in grid class $j$ is
\[
R_{j,\mathcal{G}}^{(-f)}(\xi)
=\max_{M\in\mathcal{M}_{j,\mathcal{G}}}\inf_{\mathbb{F}\in\mathcal{F}}\Rev(M,\mathbb{F}).
\]
Given a common revenue floor $\underline{R}\geq0$, the training revenue problem is
\[
\max_{M\in\mathcal{M}_{j,\mathcal{G}}}\Rev(M,\widehat{\mathbb{G}}_{-f})
\quad\mathrm{s.t.}\quad
\inf_{\mathbb{F}\in\mathcal{F}}\Rev(M,\mathbb{F})\geq\underline{R}.
\]
The baseline floor $\underline{R}=R_{1,\mathcal{G}}^{(-f)}(\xi)$ is feasible for every format because each permits all single-price rules on the grid.
With $x_k$ denoting the probability of posting $p_k$, the expected payment from a buyer with valuation $v$ is $t_x(v)=\sum_{k:p_k\leq v}p_kx_k$. At any positive grid price $p_k$, its left limit is $t_x(p_k^-)=\sum_{\ell=0}^{k-1}p_\ell x_\ell$.

\begin{proposition}[Exact Grid Formulations]
For $\rho>0$, the full grid guarantee $R_{\OPT,\mathcal{G}}^{(-f)}(\xi)$ is given by
\label{prop:grid_common_floor}
\begin{equation}
\begin{aligned}
\max_{x,\lambda,y}\quad &\sum_i\omega_i y_i-\lambda\rho\\
\mathrm{s.t.}\quad
 &x\geq0,\ \sum_k x_k=1,\ 0\leq\lambda\leq1/\rho,\\
 &0\leq y_i\leq t_x(\hat{v}_i)\quad\text{for every }i,\\
 &y_i\leq t_x(p_k^-)+\lambda(\hat{v}_i-p_k)\quad\text{for }0<p_k\leq\hat{v}_i.
\end{aligned}
\label{eq:s7_grid_primary}
\end{equation}
Over the same constraints, maximum training revenue subject to the floor is given by
\begin{equation}
\max_{x,\lambda,y}\ \sum_i\omega_i t_x(\hat{v}_i)
\quad\mathrm{s.t.}\quad
\sum_i\omega_i y_i-\lambda\rho\geq\underline{R}.
\label{eq:s7_grid_secondary}
\end{equation}
For $\mathcal{M}_{n,\mathcal{G}}$ add $x_k\leq z_k$, $z_k\in\{0,1\}$, and $\sum_k z_k\leq n$. For $\mathcal{M}_{\UNIF,\mathcal{G}}$ enumerate consecutive blocks with equal weights. Each class attains its maximum guarantee. A floor is feasible exactly when $\underline{R}\leq R_{j,\mathcal{G}}^{(-f)}(\xi)$, and the training maximum is then attained.
\end{proposition}

\begin{proof}{Proof.}
For fixed $x,\lambda$, the tightest bound on $y_i$ is the envelope in \eqref{eq:wass_menu_envelope_s3}, including the left limit at a bid equal to a grid price. Zero-weight prices add only redundant bounds. Since $\omega_i>0$, \eqref{eq:s7_grid_primary} selects these minima. Dual attainment in \eqref{eq:wass_menu_dual_s3} also makes the floor equivalent to feasibility of $(\lambda,y)$ in \eqref{eq:s7_grid_secondary}. The indicators allow at most $n$ positive weights, including any at zero. The LP domain is compact, the support restriction selects a finite union of closed faces of the simplex, and there are finitely many uniform blocks. Continuity gives attainment for both objectives whenever feasible and hence the floor criterion.
\Halmos\end{proof}

\paragraph{Selection and validation.}
We enumerate single prices and consecutive uniform blocks. For the full grid LP and multi-price MILPs, we tighten the floor slightly for selection and relax it for upper bounds, using the solver's global bound for each MILP. We test the rules selected by \eqref{eq:s7_grid_secondary} on held-out bids. Across the nine radii at the baseline floor and the two additional floor levels at $\xi=0.2$, training objective gaps are below GHS~$4.9\times10^{-6}$ and fixed-rule evaluation widths below GHS~$1.1\times10^{-10}$. We independently check the transport LPs using the lower convex hull of the cost--payment pairs for each training bid. Treating stored coordinates and radii as exact, we verify each floor in rational arithmetic with respondent frequency weights and exactly renormalized price probabilities. In Table~\ref{tab:s7_common_grid_selection}, we classify a pricing format as infeasible in a given fold if the numerical upper bound on its guarantee falls below that fold's revenue floor.

\subsection{Ghana Experiments and Revenue Floor Sensitivity}
\label{ec:s7_common_grid_experiments}

\begin{figure}[htbp]
  \vspace{-0.1in}
\FIGURE
{\begin{minipage}{\linewidth}
\centering
\figurepanel{~In-Sample Worst-Case Revenue}{fig:grid_guarantees}
{\includegraphics[width=0.45\linewidth]{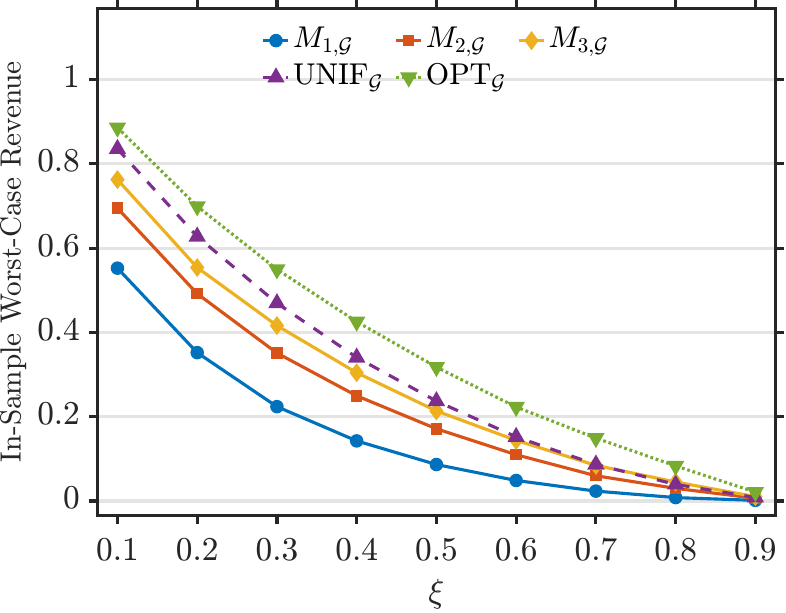}}\hfill
\figurepanel{~Cross-Fitted OOS Revenue Estimate}{fig:grid_floor_oos}
{\includegraphics[width=0.45\linewidth]{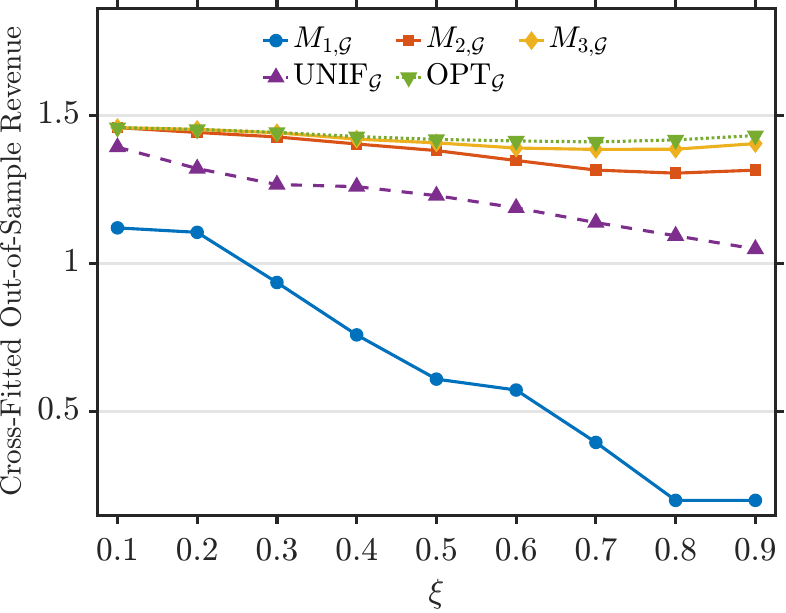}}
\end{minipage}}
{Revenue Comparisons on the Common Price Grid\label{fig:s7_common_grid_radius}}
{Panel~\subref{fig:grid_guarantees} reports the maximum training guarantee in each pricing class. Panel~\subref{fig:grid_floor_oos} reports cross-fitted OOS revenue estimates. In each fold, we select the rules on the training bids subject to the baseline floor and evaluate them on the test bids. Values are in GHS per respondent, with fold weights $|\mathcal{I}_f|/N$.}
\vspace{-0.2in}
\end{figure}

 With the folds in Section~\ref{subsec:empirical_oos_data} and $\mathcal{G}=\{0,0.01,\ldots,1\}$, we denote the grid formats by $M_{n,\mathcal{G}}$, $\UNIF_{\mathcal{G}}$, and $\OPT_{\mathcal{G}}$.
In Figure~\ref{fig:s7_common_grid_radius}\subref{fig:grid_guarantees}, $M_{3,\mathcal{G}}$ guarantees less on average than $\UNIF_{\mathcal{G}}$ at $\xi=0.1,\ldots,0.7$ and more at $\xi=0.8,0.9$. At the baseline floor, $M_{2,\mathcal{G}}$ and $M_{3,\mathcal{G}}$ outperform $\UNIF_{\mathcal{G}}$ at all nine radii in both average training revenue and cross-fitted OOS revenue estimates. Panel~\subref{fig:grid_floor_oos} shows the latter.

At $\xi=0.2$, a price of GHS~2 maximizes training revenue and meets half the baseline floor in every fold. All formats select it, giving fold-averaged training revenue and a cross-fitted OOS revenue estimate both equal to $1.466$ after rounding. At the baseline floor, at most three prices match the general grid class's optimal training revenue within numerical bounds in every fold (Table~\ref{tab:s7_common_grid_selection}). At $1.5$ times the baseline, each selected general grid rule uses five prices and earns more on the training bids than the numerical upper bound for the three-price format.

\begin{table}[htbp]
\TABLE
{Revenue by Pricing Format and Minimum Guarantee at $\xi=0.2$\label{tab:s7_common_grid_selection}}
{%
\begin{tabular*}{\linewidth}{@{\extracolsep{\fill}}lcccccc@{}}
\hline\up
& & \multicolumn{3}{c}{Baseline floor} & \multicolumn{2}{c}{$1.5\times$ baseline floor} \down\\
\cline{3-5}\cline{6-7}\up
Format & \shortstack{Maximum\\guarantee} & \shortstack{Achieved\up \\guarantee} & Training & OOS & Training & OOS \down\\
\hline\up
$M_{1,\mathcal{G}}$         & 0.352 & 0.352 & 1.105 & 1.105 & \multicolumn{2}{c}{Infeasible in all five folds} \\
$M_{2,\mathcal{G}}$         & 0.492 & 0.352 & 1.442 & 1.443 & \multicolumn{2}{c}{Infeasible in all five folds} \\
$M_{3,\mathcal{G}}$         & 0.554 & 0.352 & 1.453 & 1.453 & 1.326 & 1.326 \\
$\UNIF_{\mathcal{G}}$ & 0.628 & 0.377 & 1.320 & 1.320 & 1.260 & 1.259 \\
$\OPT_{\mathcal{G}}$        & 0.699 & 0.352 & 1.453 & 1.453 & 1.379 & 1.375 \down\\
\hline
\end{tabular*}%
}
{Note. Revenues are in GHS per respondent, averaged with weights $|\mathcal{I}_f|/N$. OOS columns report cross-fitted OOS revenue estimates on the test bids. The multipliers apply to each fold's single-price guarantee. The average floors at $0.5$, $1$, and $1.5$ times the baseline are $0.176$, $0.352$, and $0.528$, respectively.}
\end{table}

\end{document}